\documentclass[aps,pr
,preprint
,showpacs
,groupedaddress
,superscriptaddress
,nobibnotes
]
{revtex4-2}
\usepackage{amsmath,amsthm,amssymb}
\usepackage{array}
\usepackage{subfigure}
\usepackage{graphicx}
\usepackage{fancyhdr}
\usepackage{color}
\usepackage{extarrows}
\usepackage{enumerate}
\usepackage{epstopdf}
\usepackage{bm}
\usepackage[colorlinks,
          linkcolor=black,
            citecolor=black,
            urlcolor=blue
           ]{hyperref}
\usepackage{natbib}
\usepackage{comment}
\usepackage{mathrsfs}

\usepackage[left,displaymath, mathlines]{lineno}
\usepackage{xr}
\usepackage{comment}

\begin{document}
\title{Radiative Exchange between Conduction and Core Electrons of Heavy Element: A Paring Source for Cuprate Superconductivity}

\author{Yong-Cong Chen}
\email{chenyongcong@shu.edu.cn}
\affiliation{Shanghai Center for Quantitative Life Sciences \& Physics Department, Shanghai University, Shanghai 200444, China}
\affiliation{Shenzhen International Quantum Academy (IQASZ), Shenzhen 518048, China}
\author{\fbox{Anthony J. Leggett}}
\thanks{Deceased. This project was conceived 
		and developed in collaboration with A.J.L. beginning in 2018; he remained 
		actively involved through the latest major revision in 2024.}
\affiliation{Department of Physics, University of Illinois at Urbana-Champaign, Urbana, IL 61801, USA}
\author{Bo Song}
\affiliation{Shanghai Key Laboratory of Modern Optical System, School of
Optical-Electrical Computer Engineering, University of Shanghai for Science and Technology, Shanghai 200093, China}
\author{Xiaomei Zhu}
\affiliation{Shenzhen International Quantum Academy (IQASZ), Shenzhen 518048, China}
\author{Ping Ao}
\affiliation{Colloge of Biomedical Engineering, Sichuan University, Chengdu 610065, China}
\begin{abstract}
Radiative exchange between outer electrons of a heavy element and their inner-shell counterpart is investigated for the origin of pairing force in cuprate superconductivity (CS). One-photon exchange gives rise to spin-orbit coupling with an inverse sign. Two-photon process that involves two atoms at a distance induces current-current attraction when a pair of conduction electrons exchange their states with respect to their local nuclei. In CS materials, the effects can exert on the in-plane itinerant electrons (holes) from the heavy-element ions atop of the O$^{2-}$ squares. The self-interaction of the one-particle term explains a novel spin-momentum locking property, while the two-body attraction, mediated by relativistic core electrons, provides the paring source for Cooper pairs. Our analyses lead to a variety of CS properties, across a range of spectra, and explicit BCS-like wavefunction and gap equation for the strong correlated system. On the level of atomic physics, the calculations point to new mechanism of attraction between two close-shell atoms/icons and new channel of resonance energy transfer over long distance. Their verification may reaffirm this seemly ``exotic'' origin of superconductivity.
\end{abstract}


\maketitle

\renewcommand{\vec}[1]{\mathbf{#1}}
\newcommand{\bvec}[1]{\boldsymbol{#1}}
\newcommand{\cmmnt}[1]{\ignorespaces}
\newcommand*{\bigs}[1]{\vcenter{\hbox{\scalebox{1.5}{\ensuremath#1}}}}

\section{Introduction}

Decades have passed since the discovery of the high temperature superconductivity (HTS) in cuprate and later in iron-based materials decades ago \cite{Bednorz1986,doi:10.1021/ja063355c}, and there has yet been a general consensus on the underlying mechanism. A persuasive theory ought to identify an unambiguous origin of cuprate superconductivity (CS) and help achieving higher superconducting (SC) transition temperature ($T_{c}$). On the experimental front, massive evidences point to the critical roles of the two-dimensional cuprate layers and the formation of $d$-wave Cooper pairs that are solely of electronic origin (cf. e.g. Chap. 7 of \cite{book:501605}). Given that the undoped parent materials of CS all display strong anti-ferromagnetic (AF) correlations \cite{Wesche2017}, spin-wave mediated theory or the like has naturally been a popular approach in various studies (e.g. \cite{Sachdev_2012,PhysRevResearch.2.023398} and references therein). Nevertheless, if one examines carefully at the very fundamental level, the anticipated energy saving from the SC condensation, formed at the cost of pattern distortion of the spin dynamics are, in fact, two aspects of the same origin. Namely, they both arise from the {\em repulsive, long-range} Coulomb repulsion between electrons.

To address the concern, an analysis by \href{http://people.physics.illinois.edu/Leggett/FCEP.pdf}{Leggett} \cite{LEGGETT19981729} found that the most probable contribution to the SC energy saving ought to arise from the long-wavelength regime of the charge-charge correlations. If true then  many theories based on  the $t$-$J$ model \cite{PhysRevB.37.3759} or a similar framework are auto-disqualified as the segment has been explicitly omitted with keeping only the on-site Hubbard $U$-term. Though the conjecture somewhat contradicts with the compactness of Cooper pairs in CS, as the latter would limit the range of the interaction. When attempting to resolve the conceptual challenge experimentally, the preliminary result came back as inconclusive. On the other hand, the challenge may manifest the inadequacy of the {\em non-relativistic} \href{https://phys.org/news/2016-08-superconductive-phenomenon.html}{Coulomb force} for a complete account of CS \cite{PhysRevX.6.031027}.

This work aims to search for an alternative, a solely electronic orign of interaction that has {\em yet been included} in the conventional Coulomb potential. For that we set sight on to the ``featureless'' layer(s) in cuprate materials known as the charge reservoir in the literature. Are charges the only feature it offers with regard to CS? Among the layer's constituents there is almost always a heavy element(s) with large atomic radius. Imagine classically what happens when an electron sweeps across a core part of the heavy atom with a velocity near the speed of light? A drawing given in the \href{https://www.feynmanlectures.caltech.edu/II_26.html}{Feynmann's lectures} (Chap 26 of \cite{feynman2011feynman}) presents us the visual instinct: The electric field around the electron become distorted. It is apparently weakened ahead and behind the movement but strengthened on the sides. Such distortion, due to time retardation by the speed of light, might push a side electron(s) away and attracts another electron to follow the same path, leading to somehow effective ``attraction'' between the electrons.

How does such ``naive'' classical picture get translated in quantum electro dynamics (QED)? The time retardation is recuperated in QED via virtual photon exchange which results, to a leading order, in the so-called ``Breit'' Hamiltonian \cite{book:61030}. Though the correction is often needed for counting relativistic contribution to the total energy of an atom \cite{PhysRevA.22.348}, our motivation here is different. We are interested in the effects  on the outer (conduction) electrons by the virtual exchange with the rigid, inner-shell electrons.  We look to extract effective one-body and two-body additions of Hamiltonian for the outer ones as the consequences. They are termed as ``relativistic'' in our work for their magnitude is much enhanced by the relativistic nature of the core electrons in a heavy element, a point which will later on become self-transparent.

Under QED, we calculate the scattering S-matrix of an outer electron(s) from an atomic orbital $|i\rangle$ to a final state $|f\rangle$ in the Coulomb gauge via standard practice. The outcome of the scattering processes, as seen in Figs.~\ref{M1}, \ref{M2} and later in Sect. \ref{TwoP}, can be translated to terms in the many-particle Hamiltonian of the conduction electrons. Part of the one-body addition, a result of one-photon exchange, resembles a spin-orbit (SO) coupling with an inverse sign. Whereas for two electrons next to two atoms (ions) at a distance, the exchange can involve two virtual photons between the atoms. The processes provide two-body ``attractive'' interaction under certain circumstances. It happens when the initial and final states match each other's states, i.e. $|i\rangle$ = $|f'\rangle$ (atom 2) and $|i'\rangle$ = $|f\rangle$ (atom 1). In other words, the matrix element is negative when the two electrons exchange their apparent positions with respect to their own atoms. It is essentially a two-body current-current attraction between electrons. The order of magnitude is estimated to be $\sim 0.5$ eV for the one-body, and some $\sim 10^{-2}$ eV for the two-body terms. The latter is sufficient for the observed $\sim 10^{-4}$ eV condensation energy per unit cell (of the cuprate plane).

A typical heavy element often quoted below is Barium (atomic number $Z=56$) as in YBCO \cite{Wesche2017}. It is one of those with largest atomic radius and has the most frequent appearance in CS. The role of Barium is so prominent that it prompted some researchers \cite{doi:10.1142/S0217979207043968}, en passant, to suggest (but little received) the Ba-O plane being the SC layer instead. For a Barium ion in a cuprate crystal, the conduction electron is above the $4d$-shell, with most of its core electrons deep under the $3d$-shell with $\sim 780$ eV ionization energy \cite{SINHAROY1980369}.  That energy scale translates to 16 \AA\; of X-ray wavelength. We shall see that this value is relevant to the range of the two-body interaction.

Barium or its substitute mostly appears on the layer where apical oxygens of perovskite reside. How do the relativistic effects then turn up on the cuprate plane which is universally believed to bear the HTS? To answer the question let us revisit an earlier work \cite{PhysRevB.37.3759} that derived an equivalent one-band $t$-$J$ model from a two-band (three-orbital) Hubbard model \cite{Jose_Gonzalez}. On a realistic tight-binding consideration, a doped hole below half-filling of the Cu-band actually goes to the O$^{2-}$ $p$-orbitals, cf. e.g. \cite{PhysRevB.39.9028}. But take YBCO as an example, Ba$^{2+}$ is sitting atop of the in-plane O$^{2-}$ square. When a hole tunnels from one O$^{2-}$ to another, it will incur changes to the electronic states of Ba$^{2+}$ due to hybrid of atomic orbitals, allowing the aforementioned effects come into play. The process is illustrated in Fig.~\ref{Overlap} and later in Sect. \ref{sect_HTS_A}.

\begin{widetext}
\begin{figure}[!ht]
\centering
\begin{tabular}{c}
\includegraphics[width=0.88\textwidth]{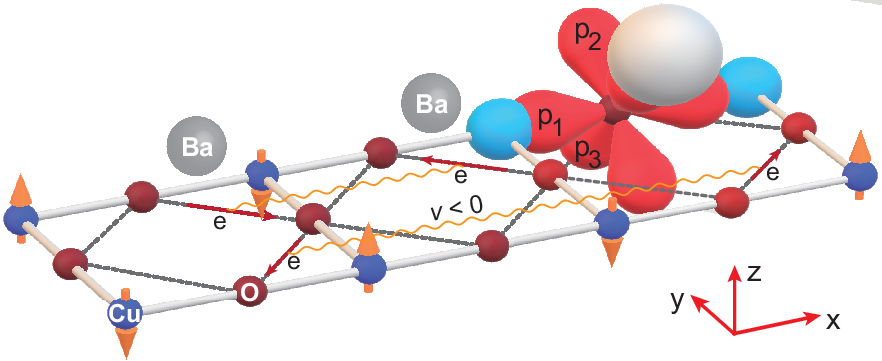}
\end{tabular}
\protect\caption{The origin of the proposed paring force on a cuprate plane. Electrons (holes) moving from one O$^{2-}$ to another O$^{2-}$ site incur changes of states on Ba$^{2+}$ via hybrid of orbitals  (cf. top-right corner, also Fig~\ref{Overlap}). The pairing is mediated by exchange of virtual photons with core electrons of Ba$^{2+}$'s. The interaction $v$, represented by wavy lines,  is attractive when two electrons move in opposite directions, i.e. an exchange of positions with respect to their own Ba$^{2+}$ atop. AF correlated spins, on the other hand, remain largely on singly-occupied Cu$^{2+}$ sites.}
\label{Fig1}
\end{figure}
\end{widetext}

Fig.~\ref{Fig1} illustrates the essence of the proposed pairing mechanism for CS. For clearness we keep the oxidation states of elements throughout this work to indicate their (default) electronic configurations. The spins on Cu$^{2+}$ give  rise to the AF correlations while the holes at O$^{2-}$ (becoming O$^{1-}$) are responsible for the transport properties. Such a picture follows from a two-band Hurbbard model with realistic on-site Coulomb repulsion and tunneling elements, cf. Appendix \ref{SHub} for elaborate justification. Relativistic effects can affect the normal states via the one-body SO coupling, causing bias on the spin of an electron by its moving direction, see Fig.~\ref{locking} in Sect. \ref{sect_HTS_B}.  This explains the novel spin-momentum locking found in \cite{Gotlieb1271} (which was interpreted as a Rashba effect in unusually large inter-layer electric field).

Attraction between electrons is known to destabilize a Fermi surface in favor of Cooper paring.  But the situation gets blurred on strongly correlated system where the Fermi surface itself becomes a question. We demonstrate that the strong correlations may in fact be an enhancer to CS for allowing pairing which largely avoids $\vec{k}$-space occupation redistribution. Further investigation reveals BCS-like Cooper pairs between wave packets of itinerant holes on the cuprate plane. The nature of the paring favors spin singlet with non-uniform orbital variations. Much of the algebraic details are presented in Appendices \ref{SRA} to \ref{SWavepacket}.

Many apparent difficult questions for the theories of CS \cite{RevModPhys.77.721} can be seamlessly resolved within the proposed framework. We will proceed first with careful yet somehow tedious QED calculations in the next three sections. What the results imply to HTS is explored in depth in Sect. \ref{sect_HTS}, followed by concluding remarks and some perspective in the final section. HTS is primarily referred to as CS in this work. On another side note, our work reveals a new relativistic attraction between two close-shell atoms or ions of a heavy element(s), as well as a new channel of relativistic resonance energy transfer (RET) over a long distance. Both can be tested experimentally. Any affirmative outcome will lend strong support to the present proposal.

\section{QED in the Coulomb Gauge}

We start with standard QED in the Coulomb gauge, a thorough discussion in regard to atoms and photons can be found in \cite{10.1002/9783527618422}. For $N$ electrons subject to the external field $\phi_{ext}(\vec{r})$ around a nucleus of charge $Z$, the total Hamiltonian can be split into several parts,
\begin{equation}\label{H0}
 \hat{\mathcal{H}} =  \hat{\mathcal{H}}_{0} + \hat{\mathcal{H}}_{I} \equiv \{\hat{\mathcal{H}}_{P} + \hat{\mathcal{H}}_{R}\} + \hat{\mathcal{H}}_{I}.
\end{equation}

In terms of the standard four-component Dirac field operator for electrons $\hat{\Psi}(\vec{r})$ and $\hat{\Psi}^{\dag}(\vec{r})$, the particle Hamiltonian $\hat{\mathcal{H}}_{P}$, the radiation field Hamiltonian $\hat{\mathcal{H}}_{R}$ and the interaction  $\hat{\mathcal{H}}_{I}$ between them are
\begin{eqnarray}
\nonumber \hat{\mathcal{H}}_{P} & = & \int \text{d}^3 r
\hat{\Psi}^{\dag}(\vec{r})\left[\beta m c^2 - e\phi_{ext}(\vec{r}) + \frac{\hbar c}{i}\bvec{\alpha}\cdot\nabla\right] \hat{\Psi}(\vec{r})\\
& & +e^2\int\int \text{d}^3 r \text{d}^3 r'\frac{\hat{\Psi}^{\dag}(\vec{r})\hat{\Psi}(\vec{r})\hat{\Psi}^{\dag}(\vec{r}')\hat{\Psi}(\vec{r}')}{8\pi\epsilon_0|\vec{r}-\vec{r}'|}, \\
\label{H_R}
\hat{\mathcal{H}}_{R} & = & \int \text{d}^3 k \sum_{\lambda=1,2}\hbar\omega_{\vec{k}}\left[\hat{a}^{\dag}_{\vec{k}\lambda}\hat{a}_{\vec{k}\lambda} + 1/2\right], \\
\hat{\mathcal{H}}_{I} & = & ec\int \text{d}^3 r \hat{\Psi}^{\dag}(\vec{r})\bvec{\alpha}\cdot\hat{\vec{A}}_{\perp}(\vec{r})\hat{\Psi}(\vec{r}).
\end{eqnarray}
In terms of the $2\times 2$ vector $\bvec{\sigma}$ of Pauli matrices, $\bvec{\alpha}$ and $\beta$ are the $4\times 4$ Dirac matrices in the form
\begin{equation}
  \begin{array}{ccc}
    \bvec{\alpha} = \left(
        \begin{array}{cc}
            0               & \bvec{\sigma} \\
            \bvec{\sigma}   & 0
        \end{array}
    \right),
    &\text{   } &
    \beta =  \left(
        \begin{array}{cc}
        \vec{I} & 0  \\
        0       & -\vec{I}
        \end{array}
    \right)
\end{array}.
\end{equation}
The vector potential $\hat{\vec{A}}_{\perp}(\vec{r})$ only has the transverse electromagnetic (EM) field,
\begin{eqnarray}\label{A_r}
\nonumber
\hat{\vec{A}}_{\perp}(\vec{r}) & = & \int \text{d}^3 k \sum_{\lambda=1,2}\sqrt{\frac{\hbar}{2\epsilon_0\omega_{\vec{k}}(2\pi)^3}}\times\\
& &
\left[\hat{a}_{\vec{k}\lambda}\bvec{\varepsilon}_{\vec{k}\lambda}\exp(i\vec{k}\cdot\vec{r}) + \hat{a}^{\dag}_{\vec{k}\lambda}\bvec{\varepsilon}_{\vec{k}\lambda}\exp(-i\vec{k}\cdot\vec{r})\right],
\end{eqnarray}
where $\omega_{\vec{k}} =  |\vec{k}|c = \omega_{k}$ and $\bvec{\varepsilon}_{\vec{k}\lambda}$'s are the two polarization vectors with $|\bvec{\varepsilon}_{\vec{k}\lambda}|=1$, $\bvec{\varepsilon}_{\vec{k}\lambda}\cdot\vec{k}=0$.

It is customary in atomic physics to employ a no-pair approximation which ignores virtual electron-positron pairs due to their high energy cost \cite{PhysRevA.22.348,PhysRevA.24.1167,Peter_Schwerdtfeger}. In addition, one can incorporate the Coulomb interaction into the external potential via a Hartree-Fock approximation on the $N$-electron system. The set of four-component single-electron eigenstates and eigenvalues $\{|\Phi_{n}(\vec{r})\rangle, E_n>0\}$ so obtained will be used in our analysis.

In terms of second quantization operators $\{\hat{c}^{\dag}_n, \hat{c}_n\}$ for the eigenstates, the particle Hamiltonian can be approximated by,
\begin{equation} \label{Phi_n}
 \hat{\mathcal{H}}_{P} = \sum_n E_n\hat{c}^{\dag}_n\hat{c}_n,
\end{equation}
and the interaction Hamiltonian becomes
\begin{equation}
 \hat{\mathcal{H}}_{I} = ec\sum_{n, m}\int\text{d}^3 r\,\hat{V}_{nm}(\vec{r})\hat{c}^{\dag}_n\hat{c}_m,
\end{equation}
where
\begin{eqnarray}
\label{coupling}
\nonumber
 \hat{V}_{nm}(\vec{r}) & = & \Phi^{\dag}_n(\vec{r}) \bvec{\alpha}\cdot\hat{\vec{A}}_{\perp}(\vec{r})\Phi_m(\vec{r}) \\
 & \equiv & \sum_{p}\left[V_{nm}(\vec{r}, p)\,\hat{a}_{p} + V^{\ast}_{mn}(\vec{r}, p)\,\hat{a}^{\dag}_{p}\right]
\end{eqnarray}
is an operator on the Hilbert space of the radiation field. In the second step, it is further decomposed into individual photon modes, denoted by $p$ [cf. Eq.~(\ref{angular2})].


\section{Relativistic One-Photon Correction}
\label{OneP}


\subsection{Augular Momentum Represenation}

To evaluate the photon exchange between an outer electron and the inner ones, we can cast the radiation field in angular momentum by a set of three orthonormal spherical harmonic vectors. Let $\bvec{\rho} = \vec{r}/r$, $\nabla_{\vec{r}} = \bvec{\rho}\,\partial_{r} + (1/r)\nabla_{\bvec{\rho}}$, then $\vec{L}=-i\hbar\, \vec{r}\times \nabla_{\vec{r}}\equiv-i\hbar\bvec{\rho}\times \nabla_{\bvec{\rho}}$ is the angular momentum operator with a set of quantum numbers $\{l, m\}$ and eigenstates of spherical harmonic functions $Y_{lm}(\bvec{\rho})\equiv (-1)^{l}Y_{lm}(-\bvec{\rho})$. The three bases are (cf. Sect. B$_I$.3 of \cite{10.1002/9783527618422})
\begin{equation}
\vec{N}_{lm}(\bvec{\rho})= \bvec{\rho}\,Y_{lm}(\bvec{\rho}),
\end{equation}
\begin{equation}
\vec{X}_{lm}(\bvec{\rho})= \frac{i}{\hbar\sqrt{l(l+1)}}\vec{L}\, Y_{lm}(\bvec{\rho}),
\end{equation}
\begin{equation}
\vec{Z}_{lm}(\bvec{\rho})= -\bvec{\rho} \times \vec{X}_{lm}(\bvec{\rho}) = \frac{1}{\sqrt{l(l+1)}}\nabla_{\bvec{\rho}}\, Y_{lm}(\bvec{\rho}).
\end{equation}
Refer again to Eqs.~(53) and (62), Sect. B$_I$.4 of \cite{10.1002/9783527618422}, the two transverse eigenstates for the radiation field on a given $l,m$ are
\begin{eqnarray}
\label{IX}
\nonumber
\vec{I}_{k_0lmX}(\vec{r}) & = & \frac{4\pi}{(2\pi)^{3/2}}k_0(i)^{l}j_l(k_0r)\vec{X}_{lm}(\bvec{\rho}) \\
& \equiv & (i)^{l}k_{0}A_l(k_0r) \vec{X}_{lm}(\bvec{\rho}),
\end{eqnarray}
\begin{eqnarray}
\label{IZ}
\nonumber
\vec{I}_{k_0lmZ}(\vec{r}) & = & \frac{4\pi(i)^{l-1}}{(2\pi)^{3/2}r}\left\{
\sqrt{l(l+1)}j_l(k_0r)\vec{N}_{lm}(\bvec{\rho}) \right.\\
\nonumber
& & + \left.\frac{\text{d}}{\text{d}(k_0r)}[k_0rj_l(k_0r)]\vec{Z}_{lm}(\bvec{\rho})\right\} \\
\nonumber
& \equiv & (i)^{l-1}k_{0}\bigs{\{}B_l(k_0r) \vec{N}_{lm}(\bvec{\rho})
+ C_l(k_0r) \vec{Z}_{lm}(\bvec{\rho})\bigs{\}}.
\\
\end{eqnarray}
In the above, we have introduced a further set of radial functions $A_{l}(x), B_{l}(x), C_{l}(x)$ which are related to $j_l(x)$, the spherical Bessel function of order $l$. These will appear in the radial integrals below.  Under the two sets of eigenstates $\lambda = M, Z$, operators for the radiation field become
\begin{eqnarray}\label{angular1}
\nonumber
\hat{\mathcal{H}}_{R} & = & \int_{0}^{\infty} \text{d}k_0\sum_{l=1}^{\infty}\sum_{m=-l}^{l}\hbar \omega_{k_0}
\sum_{\lambda}\left[\hat{a}^{\dag}_{k_0lm\lambda}\hat{a}_{k_0lm\lambda} + \frac{1}{2}\right], \\
\\
\label{angular2}
\nonumber
\hat{\vec{A}}_{\perp}(\vec{r}) & = & \int_{0}^{\infty} \text{d}k_0 \sum_{l=1}^{\infty}\sum_{m=-l}^{l} \\
& & \times \sqrt{\frac{\hbar}{2\epsilon_0\omega_{k_0}}}
\sum_{\lambda}\bigs{[}\hat{a}_{k_0lm\lambda} \vec{I}_{k_0lm\lambda}(\vec{r}) + \text{h.c.}\bigs{]}.
\end{eqnarray}
The two sets of EM operators commute, and within a set they follow the usual commutation relationship,
\begin{equation}
[\hat{a}_{k_0lm\lambda}, \hat{a}^{\dag}_{k'_0l'm'\lambda'}] = \delta(k_0 - k'_0)\delta_{ll'}\delta_{mm'}
\delta_{\lambda\lambda'}.
\end{equation}

\subsection{Solutions of Dirac Equation}

To calculate the matrix element ${V}_{si}(\vec{r}, p)$ in Eq.~(\ref{amplitude}) below, we employ the explicit form of four-component Dirac wavefunction under an effective centripetal potential $U(r)$. They are usually expressed in terms of spin one-half spherical spinors \cite{Szmytkowski2007} $\Omega_{\kappa\mu}(\bvec{\rho})$ defined as
\begin{equation}
\Omega_{\kappa\mu}(\bvec{\rho}) =
\left(
  \begin{array}{c}
    \text{sgn}(-\kappa)\sqrt{\frac{\kappa+1/2 - \mu}{2\kappa+1}}Y_{l,\mu-1/2}(\bvec{\rho}) \\
    \sqrt{\frac{\kappa+ 1/2 + \mu}{2\kappa+1}}Y_{l,\mu+1/2}(\bvec{\rho}) \\
  \end{array}
\right),
\end{equation}
where $\kappa\in\{\pm 1, \pm2, \ldots\}$, $\mu\in \{-|\kappa|+1/2, -|\kappa|+3/2, \ldots, |\kappa|-1/2\}$ and
\begin{equation}\label{l_kappa}
l =|\kappa+ \frac{1}{2}| - \frac{1}{2} = \left\{\begin{array}{ccc}
\kappa & \text{for }\kappa > 0 & j = l - 1/2\\
-\kappa - 1 & \text{for }\kappa < 0 & j = l + 1/2 \\
\end{array}
\right..
\end{equation}
The total angular momentum number is $j = |\kappa| - 1/2$ or $\kappa = (l-j)(2j + 1)$, $j = l \pm 1/2$. The spinors are orthonormal eigenstates of the matrix-differential operator $K$ with eigenvalue $\kappa$,
\begin{eqnarray}
K = -1 - \bvec{\sigma}\cdot\vec{L}/\hbar & \;\;\text{  or  }\;\; & \bvec{\sigma}\cdot\vec{L}/\hbar = - (1 + K).
\end{eqnarray}

The set of eigenstates $\{\Phi_{n}(\vec{r})\}$ used in Eq.~(\ref{Phi_n}) can obtained from the solutions of the Dirac equation. Besides the spinors, they are classified by a principal quantum number $n$ characterizing the radial wavefunctions (cf. \cite{JOHNSON2004120}),
\begin{equation}
\phi_{n\kappa\mu}(\vec{r}) =
\frac{1}{r}\left(
\begin{array}{ccc}
    iP_{n\kappa}(r) &\times&\Omega_{\kappa,\mu}(\bvec{\rho})\\
    Q_{n\kappa}(r) &\times& \Omega_{-\kappa,\mu}(\bvec{\rho}) \\
  \end{array}
\right),
\end{equation}
\begin{equation}
\int_{0}^{\infty}\text{d}r\left[P_{n\kappa}^2(r) + Q_{n\kappa}^2(r)\right] = 1.
\end{equation}
With the help of the identity
\begin{equation}
\bvec{\sigma}\cdot\nabla F(r)\Omega_{\kappa\mu}(\bvec{\rho}) = -\left(\frac{\partial}{\partial r} + \frac{\kappa + 1}{r}\right)F(r)\Omega_{-\kappa\mu}(\bvec{\rho}),
\end{equation}
the two radial functions $P_{n\kappa}(r)$ and $Q_{n\kappa}(r)$, the major and the small components, can be shown to satisfy the coupled equations for the energy eigenvalue $E_{n\kappa}$,
\begin{eqnarray}
\nonumber
\left[U(r) + mc^2\right] P_{n\kappa}(r) +\hbar c\left[\frac{\text{d}}{\text{d}r} -\frac{\kappa}{r}\right]Q_{n\kappa}(r)
& = & E_{n\kappa}P_{n\kappa}, \\
\\
\nonumber
-\hbar c\left[\frac{\text{d}}{\text{d}r} + \frac{\kappa}{r}\right]P_{n\kappa}(r) + \left[U(r) - mc^2\right] Q_{n\kappa}(r)
& = & E_{n\kappa}Q_{n\kappa}.
\\
\end{eqnarray}
The equations are analytically soluble for a Coulomb potential. Given an $n>0$, there are $(2n-1)$ positive energy solutions ranging from $\kappa = -n$ to $\kappa = n-1$ except $\kappa = 0$.

We keep only electronic states by $E_{n\kappa}>0$. The ratio of the small to the major component scales as $Q_{n\kappa}/P_{n\kappa}\sim Z\alpha $ with $Z$ and $\alpha$ being, respectively, the atomic number and the fine structure constant (cf. below).  Finally, to evaluate the matrix elements in Eq.~(\ref{amplitude}) below, we utilize the following properties of $\Omega_{\kappa \mu}(\bvec{\rho})$,
\begin{eqnarray}
\bvec{\sigma}\cdot\bvec{\rho}\, \Omega_{\kappa \mu}(\bvec{\rho}) & = &  - \Omega_{-\kappa \mu}(\bvec{\rho}), \\
\bvec{\sigma}\cdot\vec{L}\, \Omega_{\kappa \mu}(\bvec{\rho}) & = &  - (1+\kappa) \Omega_{\kappa \mu}(\bvec{\rho}), \\
\bvec{\sigma}\cdot\nabla_{\bvec{\rho}}\, \Omega_{\kappa \mu}(\bvec{\rho}) & = &  - (1+\kappa)\Omega_{-\kappa \mu}(\bvec{\rho})
\end{eqnarray}
from Eqs.~(3.1.3), (3.2.3) and (3.3.5) of \cite{Szmytkowski2007}.

\subsection{One-Photon Scattering Amplitude}

\begin{figure}[!ht]
\includegraphics[width=0.48\textwidth]{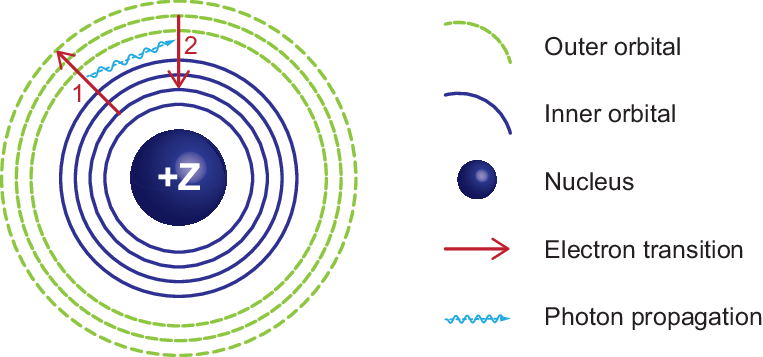}
\protect\caption{One-photon exchange scattering process. 1. An inner-shell electron $|s\rangle$ jumps out to a final state $|f\rangle$ and emits a virtual photon.   2. An electron in the ``inital'' state $|i\rangle$ absorbs the photon and falls back to the vacated $|s\rangle$.}\label{M1}
\end{figure}

Consider now the problem where a conduction electron moves on the outer shell of a heavy atom and interacts with the core ones on  closed (filled) shells. To the leading order, the scattering $S$-matrix involves the following one-photon exchange process:
1) An inner-shell electron jumps out to an unoccupied conduction (final) state while spontaneously emits a virtual photon; 2) A second (conduction) electron on the initial state absorbs the photon and falls into the vacated state. Let the final and the initial states be respectively $|F> = \hat{c}^{\dag}_f|cs\rangle$ and $|I> = \hat{c}^{\dag}_i|cs\rangle$, with $|cs\rangle$ being the reference state filled with core electrons $|cs\rangle = \prod_{s}\hat{c}^{\dag}_{s}|0\rangle$. Here the subscript ``$s$'' indicates the inner ``shell'' and $|0\rangle$ is the vacuum state.  The entire process is illustrated in Fig.~\ref{M1}. We aim to calculate the scattering amplitude $\mathcal{M}$, which relates to the scattering $S$-matrix by $S - 1= 2\pi\delta(E_F-E_I)\mathcal{M}$. Knowledge of $\mathcal{M}$ allows us to construct an effective term in the   Hamiltonian to reproduce the same amplitude.

With the zeroth order Hamiltonian $\hat{\mathcal{H}}_0 = \hat{\mathcal{H}}_P + \hat{\mathcal{H}}_R$ from Eq.~(\ref{H0}), the perturbation of $\hat{\mathcal{H}}_{I}$ gives,  from \href{https://pages.uoregon.edu/soper/QuantumMechanics2006/Smatrix.pdf}{standard text book}),
\begin{equation}
\mathcal{M} = \sum_{n=1}^{\infty}\langle F|(-i\hat{\mathcal{H}}_I)\frac{i}{E_I-\hat{\mathcal{H}}_0 + i\epsilon}(-i\hat{\mathcal{H}}_I)\cdots(-i\hat{\mathcal{H}}_I)|I\rangle
\end{equation}
with $\epsilon\rightarrow 0^{+}$ from the adiabatic switch on. To the leading order we have
\begin{eqnarray}\label{amplitude}
\nonumber
 \mathcal{M}^{(1)} & = & (-i)(ec)^2\sum_s\int\text{d}^3 r \text{d}^3 r'\,\langle F|\hat{c}^{\dag}_{s}\hat{V}_{si}(\vec{r})\hat{c}_{i} \times \\
\nonumber & &
\frac{1}{E_I - \hat{\mathcal{H}}_{0} + i\epsilon}\hat{c}^{\dag}_{f} \hat{V}_{fs}(\vec{r'})\hat{c}_{s}|I\rangle \\
& = & (-i)(ec)^2\sum_{s, p}\int\text{d}^3 r \text{d}^3 r'\,
\frac{{V}_{si}(\vec{r}, p)V_{sf}^{\ast}(\vec{r'}, p)}{\hbar\omega_{p} + E_{fs} - i\epsilon},\;\;\;\;\;\;
 \end{eqnarray}
where the superscript ``(1)'' on $\mathcal{M}$ indicate ``one-atom'' or ``one-photon'' scattering (to distinguish from the two-atom ones below). In the second step, $p$ denotes the  mode of an exchange photon with energy $\hbar\omega_p$ and $E_{fs}$ is the single-electron energy difference between the core state $s$ and the final state $f (\neq i)$. The summation over $p$'s covers all the EM modes. We have omitted the process that $i$ jumps to $f$ directly:  It would have led to a similar expression but would involve a diagonal matrix element ${V}_{ss}(\vec{r}, p)\equiv 0$ as seen in Eqs.~(\ref{DX}) and (\ref{DZ}). Finally, a sign factor in Eq.~(\ref{amplitude}) arises from the exchange of fermions.

We next calculate the matrix element $\int \text{d}^3 r\, V_{si}(\vec{r}, p)$ for a given $p$ state, $\hat{a}^{\dag}_{k_0lm\lambda}|0\rangle$. The outcome can be written as
\begin{multline}
\int \text{d}^3 r\, V_{si}(\vec{r}, p) = \\ \sqrt{\frac{\hbar}{2\epsilon_0\omega_{k_0}}}k_0\bigs{[}D_{k_0lm\lambda}(n_s,\kappa_s,\mu_s; n_i,\kappa_i,\mu_i)\bigs{]},
\end{multline}
where the dimensionless coefficient $D_{k_0lm\lambda}$ 
is the result of the integration over $\vec{r}$,
\begin{multline}
D_{k_0lm\lambda}(n_s,\kappa_s,\mu_s; n_i,\kappa_i,\mu_i) = \\ \frac{1}{k_0}\int \text{d}^3 r\,
\phi_{n_s\kappa_s\mu_s}^{\dag}(\vec{r})\bvec{\alpha}\cdot \vec{I}_{k_0lm\lambda}(\vec{r}) \phi_{n_i\kappa_i\mu_i}(\vec{r}).
\end{multline}
Similarly,
\begin{multline}
\int \text{d}^3 r\, V^{\ast}_{sf}(\vec{r}, p) = \\ \sqrt{\frac{\hbar}{2\epsilon_0\omega_{k_0}}}k_0\bigs{[} D^{\ast}_{k_0lm\lambda}( n_s,\kappa_s,\mu_s;n_f,\kappa_f,\mu_f)\bigs{]}.
\end{multline}
One can continue to evaluate the expression for each set of the field modes by separating the radial from the angular parts. Define three radial integrals as
\begin{eqnarray}
\nonumber
    X_{k_0l}(n_s,\kappa_s;n_i,\kappa_i) & = & \int_0^{\infty}\text{d}r\, A_l(k_0r)P_{n_s\kappa_s}(r)Q_{n_i\kappa_i}(r), \\
\\
\nonumber
    N_{k_0l}(n_s,\kappa_s;n_i,\kappa_i) & = & \int_0^{\infty}\text{d}r\, B_l(k_0r)P_{n_s\kappa_i}(r)Q_{n_i\kappa_i}(r), \\
\\
\nonumber
    Z_{k_0l}(n_s,\kappa_s;n_i,\kappa_i) & = & \int_0^{\infty}\text{d}r\, C_l(k_0r)P_{n_s\kappa_i}(r)Q_{n_i\kappa_i}(r),
\\
\end{eqnarray}
where $A_{l}(x), B_{l}(x), C_{l}(x)$ are taken from Eqs.~(\ref{IX}) and (\ref{IZ}). Now for $\lambda = X$, the coefficient becomes
\begin{widetext}
\begin{eqnarray}
\label{DX}
\nonumber
D_{k_0lmX}(s, i) &  \equiv & D_{k_0lmX}(n_s,\kappa_s,\mu_s; n_i,\kappa_i,\mu_i) \\
\nonumber & = & -(i)^{l+1}\int \text{d}^2\, {\rho}\bigs{\{}
X_{k_0l}(n_s,\kappa_s;n_i,\kappa_i) \Omega_{\kappa_s\mu_s}^{\dag}(\bvec{\rho})\left[\bvec{\sigma}\cdot \vec{X}_{lm}(\bvec{\rho})\right]\Omega_{-\kappa_i\mu_i}(\bvec{\rho})\\
\nonumber & & -
X_{k_0l}(n_i,\kappa_i;n_s,\kappa_s)\Omega_{-\kappa_s\mu_s}^{\dag}(\bvec{\rho})\left[\bvec{\sigma}\cdot \vec{X}_{lm}(\bvec{\rho})\right]\Omega_{\kappa_i\mu_i}(\bvec{\rho})\bigs{\}}\\
\nonumber
& = & (i)^{l}\left\{\int \text{d}^2 {\rho}\, \Omega_{\kappa_s\mu_s}^{\dag}(\bvec{\rho})Y_{lm}(\bvec{\rho})\Omega_{-\kappa_i\mu_i}(\bvec{\rho})\right\}\times \frac{1}{\sqrt{l(l+1)}} \times\\
\nonumber & &
\bigs{\{}(\kappa_i-\kappa_s - 2)X_{k_0l}(n_s,\kappa_s;n_i,\kappa_i)
+
(\kappa_i-\kappa_s + 2)X_{k_0l}(n_i,\kappa_i;n_s,\kappa_s)\bigs{\}} \\
\nonumber & = & (i)^{l}\;\frac{F_{lm}(\kappa_s,\mu_s;-\kappa_i,\mu_i)}{\sqrt{l(l+1)}}\times\\
& & \bigs{\{}(\kappa_i-\kappa_s - 2)X_{k_0l}(n_s,\kappa_s;n_i,\kappa_i)
+
(\kappa_i-\kappa_s + 2)X_{k_0l}(n_i,\kappa_i;n_s,\kappa_s)\bigs{\}}.
\end{eqnarray}
And for $\lambda = Z$, it takes the form
\begin{eqnarray}
\label{DZ}
\nonumber
D_{k_0lmZ}(s,i) & \equiv & D_{k_0lmZ}(n_s,\kappa_s,\mu_s; n_i,\kappa_i,\mu_i) \\
\nonumber & = &  -(i)^{l}\int \text{d}^2 {\rho}\,\bigs{\{}
N_{k_0l}(n_s,\kappa_s;n_i,\kappa_i)\Omega_{\kappa_s\mu_s}^{\dag}(\bvec{\rho})\left[\bvec{\sigma}\cdot \vec{N}_{lm}(\bvec{\rho})\right]\Omega_{-\kappa_i\mu_i}(\bvec{\rho})\\
\nonumber & &
-N_{k_0l}(n_i,\kappa_i;n_s,\kappa_s)\Omega_{-\kappa_s\mu_s}^{\dag}(\bvec{\rho})\left[\bvec{\sigma}\cdot \vec{N}_{lm}(\bvec{\rho})\right]\Omega_{\kappa_i\mu_i}(\bvec{\rho}) \\
\nonumber & &+
Z_{k_0l}(n_s,\kappa_s;n_i,\kappa_i)\Omega_{\kappa_s\mu_s}^{\dag}(\bvec{\rho})\left[\bvec{\sigma}\cdot \vec{Z}_{lm}(\bvec{\rho})\right]\Omega_{-\kappa_i\mu_i}(\bvec{\rho})\\
\nonumber & &
-Z_{k_0l}(n_i,\kappa_i;n_s,\kappa_s)\Omega_{-\kappa_s\mu_s}^{\dag}(\bvec{\rho})\left[\bvec{\sigma}\cdot \vec{Z}_{lm}(\bvec{\rho})\right]\Omega_{\kappa_i\mu_i}(\bvec{\rho})
\bigs{\}}\\
\nonumber & = &
(i)^{l}\int \text{d}^2 {\rho}\, \Omega_{\kappa_s\mu_s}^{\dag}(\bvec{\rho})Y_{lm}(\bvec{\rho})\Omega_{\kappa_i\mu_i}(\bvec{\rho})
\bigs{\{}
\left[N_{k_0l}(n_s,\kappa_s;n_i,\kappa_i) - N_{k_0l}(n_i,\kappa_i;n_s,\kappa_s)\right] \\
\nonumber & &
+\left[(\kappa_s - \kappa_i + 2)Z_{k_0l}(n_s,\kappa_s;n_i,\kappa_i) +
(\kappa_s - \kappa_i - 2)Z_{k_0l}(n_i,\kappa_i;n_s,\kappa_s)\right]
\bigs{\}} \\
\nonumber & = & (i)^{l}\;F_{lm}(\kappa_s,\mu_s;\kappa_i,\mu_i)\times
\bigs{\{}
\left[N_{k_0l}(n_s,\kappa_s;n_i,\kappa_i) - N_{k_0l}(n_i,\kappa_i;n_s,\kappa_s)\right] \\
& &
+\left[(\kappa_s - \kappa_i + 2)Z_{k_0l}(n_s,\kappa_s;n_i,\kappa_i) +
(\kappa_s - \kappa_i - 2)Z_{k_0l}(n_i,\kappa_i;n_s,\kappa_s)\right]
\bigs{\}}.
\end{eqnarray}
\end{widetext}
In the above, $F_{lm}(\kappa,\mu;\kappa',\mu')$ has been introduced to take care of the angular integral over $\bvec{\rho}$. It can be carried out and expressed in terms of  \href{https://www.wolframalpha.com/input/?i=Clebsch-Gordan+calculator}{Clebsch-Gordan coefficients}
\cite{9780691025896}, $\langle l_1m_1l_2m_2|LM\rangle$. \href{https://en.wikipedia.org/wiki/Clebsch-Gordan_coefficients}{Using the expansion}
\begin{multline}
Y_{l_1m_1}(\bvec{\rho})Y_{l_2m_2}(\bvec{\rho}) = \\ \sum_{L,M}\left\{K(l_{1},l_{2};L)\,\langle l_1m_1l_2m_2|LM\rangle \right\}Y_{LM}(\bvec{\rho})
\end{multline}
with
\begin{equation}
K(l_{1},l_{2};L) = \sqrt{\frac{(2l_1+1)(2l_2+1)}{4\pi(2L+1)}}\langle l_10l_20|L0\rangle,
\end{equation}
we then have
\begin{multline}
\label{SR1}
F_{lm}(\kappa,\mu;\kappa',\mu') = \int \text{d}^2 {\rho}\, \Omega_{\kappa\mu}^{\dag}(\bvec{\rho})Y_{lm}(\bvec{\rho})\Omega_{\kappa'\mu'}(\bvec{\rho})\\
 = \bigs{\{}F^{(+)}_{l}(\kappa,\mu;\kappa',\mu')
    \langle l,m, l_{\kappa'},\mu'-\frac{1}{2}|l_{\kappa},\mu-\frac{1}{2}\rangle +\;\;\; \\
    F^{(-)}_{l}(\kappa,\mu;\kappa',\mu')
    \langle l,m, l_{\kappa'},\mu'+\frac{1}{2}|l_{\kappa},\mu+\frac{1}{2}\rangle\bigs{\}},
\end{multline}
where $l_{\kappa} = |\kappa + 1/2| - 1/2$ as in Eq.~(\ref{l_kappa}),
\begin{multline}
\label{SR2}
F^{(\pm)}_{l}(\kappa,\mu;\kappa',\mu') =
K(l,l_{\kappa'};l_{\kappa}) \times f^{(\mp)}(\kappa\kappa')\times\\
 \sqrt{f^{(-)}(\kappa\kappa')(\kappa+\frac{1}{2} \mp \mu)(\kappa'+\frac{1}{2} \mp \mu')},
\end{multline}
and $f^{(-)}(x) = \text{sgn}(x)$, $f^{(+)}(x) = 1$. Going back to Eq.~(\ref{amplitude}) we get
\begin{multline}\label{amplitude1}
 \mathcal{M}^{(1)} =  (-i)(ec)^{2}\int_{0}^{\infty}\text{d}k_0\sum_{l=1}^{\infty}\sum_{m=-l}^{l}\\
 \sum_{\lambda,s}\frac{\hbar k_0^2}{2\epsilon_0\omega_{k_0}}
\left\{
\frac{D_{k_0lm\lambda}(s,i)\, D^{\ast}_{k_0lm\lambda}(s, f)}{\hbar\omega_{k_0} + E_{fs}}
\right\}.
 \end{multline}

Carrying out the summation will give us the relativistic one-particle correction to the conduction electron from the deep inner shell electrons. Significant terms come from having photonic wavefunctions varying on the scale of the electronic ones, i.e. $1/k_0\sim$ the atomic length $a_0 = 4\pi\epsilon_0\hbar^2/(me^2)$. This usually corresponds to the limit $\hbar\omega_{k_0} \gg E_{fs}$ hence the latter can be ignored from the denominator. In unit of the atomic energy $E_h = \alpha^2 mc^2\approx 27$ eV, the fine-structure constant $\alpha=e^2/(4\pi\epsilon_0\hbar c)$, and with $k_0$ scaled by $1/a_0$ to become dimensionless,  we eventually get
\begin{multline}\label{amplitude11}
\frac{\mathcal{M}^{(1)}}{E_h} \approx  (-i)(2\pi)\int_{0}^{\infty}\text{d}k_0\sum_{l=1}^{\infty}\sum_{m=-l}^{l}\\
\sum_{\lambda,s}\bigs{\{} D_{k_0lm\lambda}(s,i)\,D^{\ast}_{k_0lm\lambda}( s,f)
\bigs{\}}.
\end{multline}
The coefficients may be further approximately by setting the small components $Q_{n_i\kappa_i}(r) = Q_{n_f\kappa_f}(r) = 0$ on the outer shell.  Whereas on the inner shells, they are in the order of $\alpha$ to $Z\alpha$ compared to $P_{n_s\kappa_s}$. This extra factor $\sim Z$ may well offset the reduction of wavefunction overlaps between outer and inner shells on a large element. It is precisely why we persistently refer the radiative effect as "relativistic" throughout the work. Finally, the ultra-lengthy algebra allows numerical estimates of the effects should a reliable set of Dirac wavefunctions become available.

The scatting process conserves the magnetic number of the states, i.e. $\mu_f = \mu_i$. Though it does not seem to conserve the total angular momentum of the single particle states.  The amplitudes for $|\kappa_{i}|\neq |\kappa_{f}|$ can be quite literally nonzero,  cf. the selection rules in Eqs.~(\ref{SR1}) and (\ref{SR2}). For instance, an electron can jump from $j=l+1/2$ to $l-1/2$ with a spin flip, cf. the relationship in Eq.~(\ref{l_kappa}). This happens as we actually deal with a many-body problem and the recoil of the nucleus has not been taken into account.

In fact, the same problem can be considered in the non-relativistic limit. This is done in Appendix \ref{SAP} where  all possible interaction terms are classified. It offers a useful guide on what to expect in practice. Each inner-shell state $(\kappa_s,\mu_s)$ can contribute roughly a term of the order of $\alpha^2$. Hence the magnitude of the one-body correction has an order of $\sim (2\pi)Z\alpha^2E_h \approx 5\times 10^{-1}$ eV on a Barium atom, for a ballpark estimate. 

How is our calculation related to the Breit interaction \cite{PhysRevA.22.348}, understood as a relativistic one-photon correction to the Coulomb potential?  To make the connection,  let $(\kappa_i,\mu_i) = (\kappa_f,\mu_f)$ and summarize over all the (unoccupied) states. This gives a {\em positive} (one-photon) Breit correction to the self-energy on the entire atom. The sign is in agreement with those in the literature, and the energy correction scales up quickly with $Z$ \cite{Walker_1971}.


\section{Virtual Exchange over a Distance}\label{TwoP}

The energy denominator in the one-photon case is rather trivial. Both steps, an inner-shell electron jumping out with the emission of a companion photon, are energy costing ones hence the whole process is not energetically favored. The magnitude relies on the vast volume of high-frequency spectrum of radiation. In contrast, quasi resonance exchange of virtual photons between two atoms (or ions) presents an alternative scenario where the major contributor is the long-wavelength segment of the EM field.

One such process, which shall be named ``Class A'' involves the following steps: 1) On atom 1, an (intermediate) inner-shell electron at $|s\rangle$ jumps out to an empty outer state $|f\rangle$ and emits a virtual photon; 2) An inner electron at $|s'\rangle$ of atom 2 captures the photon and rises to $|f'\rangle$. 3) An outer electron falls into a vacated inner state at the same atom and emits a second photon, i.e. $|i\rangle \rightarrow |s\rangle$ or $|i'\rangle \rightarrow |s'\rangle$. 4) The remaining inner state is filled by the other outer electron and annihilates the photon.

\begin{figure}[!ht]
\centering
\begin{tabular}{c}
(a) Class-A process\\
\includegraphics[width=0.35\textwidth]{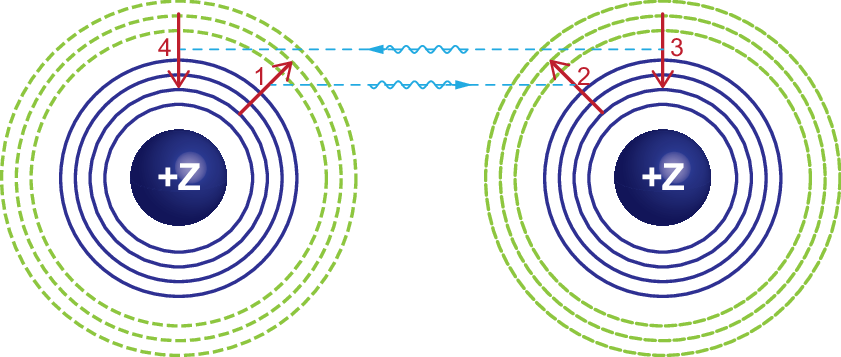} \\
(b) Class-B process\\
\includegraphics[width=0.35\textwidth]{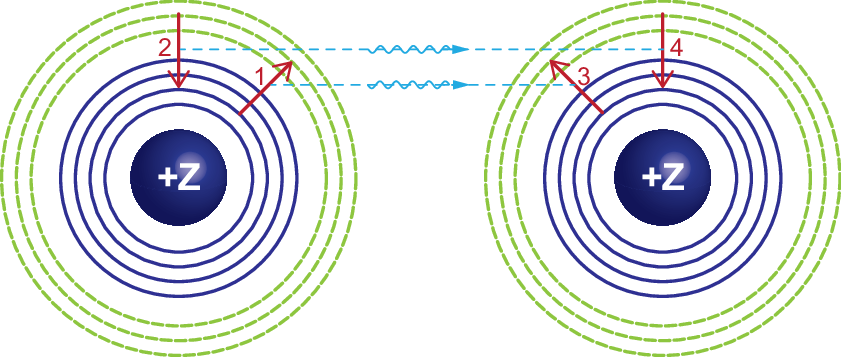} \\
(c) Class-C process \\
\includegraphics[width=0.35\textwidth]{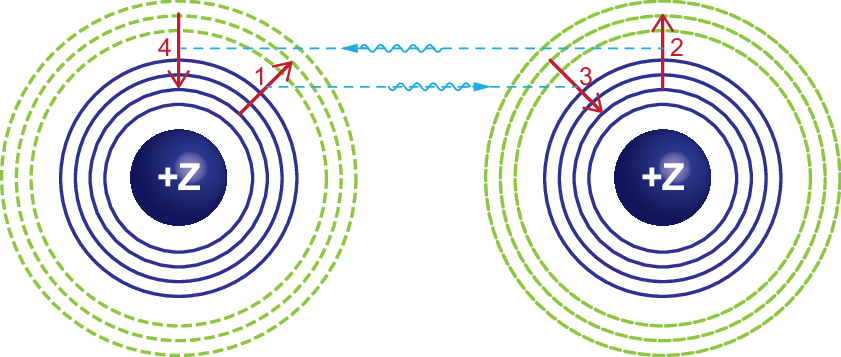} \\
\end{tabular}
\protect\caption{Classes of two-photon exchange, same legends as in Fig.~\ref{M1}. (a) The first photon from atom 1 kicks off an inner-shell electron at atom 2. Then an outer electron fills a vacancy while emits the second photon. Only one photon and one elevated electron at a time. The process dominates the amplitude at short to mediate distance. (b) The vacated inner state at atom 1 is first filled by the outer electron at the same atom, resulting in two photons but no elevated electron in the bridge. It favors long-range correlations with potential of RET from one atom to another. (c) Two photons and two elevated electrons in between the steps 2 and 3. This class loses the characteristic of quasi resonance and will be ignored in our analysis.}
\label{M2}
\end{figure}

Though step 1) and step 4) are similar to the one-photon process, the crucial difference lies in the two middle steps. They correspond to quasi resonance exchange of a virtual photon where the magnitude of the denominator is kept to the energy difference between inner and outer shells (or just the ionization energy). The correlation range ought to match roughly the (X-ray) wavelength of a photon at the same energy. Class A dominates the interaction between the conduction electrons for the CS problem (cf. below).

Another class that dominates the long distance segment of interaction between two atoms, which shall be named Class B involves different middle steps: Step 2) The outer electron $|i\rangle$  falls into the vacated inner state $|s\rangle$ and emits a second photon. As a consequence there are two photons ``in the air''. 3) One of the photons hits an inner electron at $|s'\rangle$ and kicks it out to an outer orbit $|f'\rangle$. The last step is the same as in Class A. Finally, there is also a Class C that has in Step 2) an inner electron at $|s'\rangle$ jumps out to an outer state $|f'\rangle$ and emits a second photon, having two excited photons and two electrons at its peak.

The weight to the scattering amplitude scales inversely with the magnitude of the energy denominator in each virtual step.  Class A minimizes the number of virtual photons  while Class B minimizes the number of elevated electrons. As the result and by dimensional analysis, Class A dominates the short-range interaction. It decays as $1/R^2$ within a range of X-ray wavelengths matching the inner-shell ionization energies,  then as $1/R^4$ at larger distance. For Class B there exists a contribution to the amplitude from the low-energy segment of the radiation up to the X-ray range. The interaction decays slower over medium and longer distance, at $1/R$ and $1/R^3$ respectively.  Hence it dominates the long-range effects outside the X-ray wavelengths.  As the photon energies can be arbitrarily small, RET between two atoms can take place. The process that one atom drops from an excited state and transfers the energy to the second one incurs a divergent pole in the intermediate propagator. Class C involves high intermediate virtual energies and does neither of the above. It will therefore be ignored in this work. The overall pictures are outlined in Fig.~\ref{M2}.

\subsection{Attraction in Class-A Scattering}
\label{Class_A}

We now calculate the scattering amplitude for Class-A process. Consider the second atom located at a displacement $\vec{R}$ from the first. The two are well separated so that the electrons at each atom are localized to their own nucleus which can be described by their respective second quantization operators $\hat{c}_n(0)$ and $\hat{c}_n(\vec{R})$ respectively. There is only one set of radiation field (in plane waves) but we can introduce $\hat{a}_p(\vec{R})$ with a translation factor on $\hat{a}_p$, cf. Eq.~(\ref{A_r}).  The scattering amplitude from the process is, with the superscript ``(2)'' indicating two-photon (or two-atom) process and $i\neq f$, $i'\neq f'$,
\begin{widetext}
\begin{eqnarray}\label{amplitude21}
\nonumber
 \mathcal{M}^{(2)}_{A} & = & (-i) (ec)^4\sum_{s, s'}\int\text{d}^3 r_1 \text{d}^3 r_2 \text{d}^3 r_3 \text{d}^3 r_4\;\times \\
\nonumber & & \langle F|\left\{\hat{c}^{\dag}_{s}(0)\hat{V}_{si}(\vec{r}_4)\hat{c}_{i}(0)
\frac{1}{E_I - \hat{\mathcal{H}}_{0} + i\epsilon}
\hat{c}^{\dag}_{s'}(\vec{R})\hat{V}_{s'i'}(\vec{r}_3-\vec{R})\hat{c}_{i'}(\vec{R}) + \right.\\
\nonumber & &
\left.\hat{c}^{\dag}_{s'}(\vec{R})\hat{V}_{s'i'}(\vec{r}_4-\vec{R})\hat{c}_{i'}(\vec{R})
\frac{1}{E_I - \hat{\mathcal{H}}_{0} + i\epsilon}
\hat{c}^{\dag}_{s}(0)\hat{V}_{si}(\vec{r}_3)\hat{c}_{i}(0) \right\}\\
\nonumber & & \times \frac{1}{E_I - \hat{\mathcal{H}}_{0} + i\epsilon} \times \\
\nonumber & & \left\{
\hat{c}^{\dag}_{f'}(\vec{R})\hat{V}_{f's'}(\vec{r}_2-\vec{R})\hat{c}_{s'}(\vec{R})
\frac{1}{E_I - \hat{\mathcal{H}}_{0} + i\epsilon}\hat{c}^{\dag}_{f}(0) \hat{V}_{fs}(\vec{r}_1)\hat{c}_{s}(0)\right. + \\
\nonumber & &
\left.
\hat{c}^{\dag}_{f}(0)\hat{V}_{fs}(\vec{r}_2)\hat{c}_{s}(0)
\frac{1}{E_I - \hat{\mathcal{H}}_{0} + i\epsilon}\hat{c}^{\dag}_{f'}(\vec{R}) \hat{V}_{f's'}(\vec{r}_1-\vec{R})\hat{c}_{s'}(\vec{R})\right\}|I\rangle \\
\nonumber
\nonumber & = & (i)(ec)^4\sum_{s, s', p, p'}\int\text{d}^3 r_1 \text{d}^3 r_2 \text{d}^3 r_3 \text{d}^3 r_4\;\times \\
\nonumber & & \langle F|\left\{
\frac{\hat{c}^{\dag}_{s}(0)V_{si}(\vec{r}_4, p')\hat{a}_{p'}(0)\hat{c}_{i}(0)\,
\hat{c}^{\dag}_{s'}(\vec{R})V_{i's'}^{\ast}(\vec{r}_3-\vec{R}, p')\hat{a}^{\dag}_{p'}(\vec{R})\hat{c}_{i'}(\vec{R})}
{E_{fs} + \hbar\omega_{p'} - i\epsilon}
 +\right. \\
\nonumber & & \left.
\frac{\hat{c}^{\dag}_{s'}(\vec{R})V_{s'i'}(\vec{r}_4-\vec{R}, p')\hat{a}_{p'}(\vec{R})\hat{c}_{i'}(\vec{R})\,
\hat{c}^{\dag}_{s}(0)V_{is}^{\ast}(\vec{r}_3, p)\hat{a}^{\dag}_{p'}(0)\hat{c}_{i}(0)}
{E_{f's'} + \hbar\omega_{p'} - i\epsilon}
 \right\}\\
\nonumber & &
\times \,\frac{1}{E_{f's'} + E_{fs} - i\epsilon} \times \\
\nonumber & & \left\{\frac{\hat{c}^{\dag}_{f'}(\vec{R})V_{f's'}(\vec{r}_2-\vec{R}, p)\hat{a}_{p}(\vec{R})\hat{c}_{s'}(\vec{R})
\,\hat{c}^{\dag}_{f}(0) V^{\ast}_{sf}(\vec{r}_1, p)\hat{a}^{\dag}_p\hat{c}_{s}(0)}{E_{fs} + \hbar\omega_p - i\epsilon}\right.\\
& & \left. + \frac{\hat{c}^{\dag}_{f}(0)V_{fs}(\vec{r}_2, p)\hat{a}_{p}(0)\hat{c}_{s}(0)
\,\hat{c}^{\dag}_{f'}(\vec{R}) V^{\ast}_{s'f'}(\vec{r}_1-\vec{R}, p)\hat{a}^{\dag}_p(\vec{R})\hat{c}_{s'}(\vec{R})}{E_{f's'} + \hbar\omega_p - i\epsilon}\right\}|I\rangle.
\end{eqnarray}
\end{widetext}
In the first step above, we have not included terms that will appear in Class B below [cf. Eq.~(\ref{amplitude24})],  whereas in the second step we have dropped terms of Class C. Namely, only terms that fit the Class-A criteria are retained.

In contrast to the one-photon case, dominant contributions are from the low-frequency spectrum of the EM modes, around the energy difference between the inner and the outer shells. It goes up to some cutoff wavelength $\sim a_0$ beyond which EM waves oscillate heavily over the atomic radius. We therefore focus on the long-wavelength limit, i.e. ignore the variation of EM field over the atomic scale.

In the plane wave representation, $p$ corresponds to the photon state $\hat{a}^{\dag}_{\vec{k}\lambda}|0\rangle$, and $\hat{a}_{\vec{k}\lambda}(\vec{R}) = \exp(i\vec{k}\cdot\vec{R})\hat{a}_{\vec{k}\lambda}$. Let
\begin{equation}
    R(n_s,\kappa_s;n_i,\kappa_i) = \int_0^{\infty}\text{d}r\, P_{n_s\kappa_s}(r)Q_{n_i\kappa_i}(r)
\end{equation}
be the radial overlap between the major-to-small components of two eigenstates. The integral over the matrix element ${V}_{si}(\vec{r}, p)$ becomes,
\begin{eqnarray}
\int \text{d}^3 r\, {V}_{si}(\vec{r}, p) & \approx & (-i)\sqrt{\frac{\hbar}{2\epsilon_0\omega_{\vec{k}}(2\pi)^3}}V(s, i; \bvec{\varepsilon}_{\vec{k}\lambda}),
\end{eqnarray}
where the dimensionless factor is
\begin{widetext}
\begin{eqnarray}
\nonumber
V(s, i; \bvec{\varepsilon}_{\vec{k}\lambda}) & \equiv & V (n_s\kappa_s\mu_s,n_i\kappa_i\mu_i;\bvec{\varepsilon}_{\vec{k}\lambda}) \\
\nonumber & = &
(i)\int \text{d}^3 r\, \phi^{\dag}_{n_s\kappa_s\mu_s}(\vec{r})(\bvec{\alpha}\cdot\bvec{\varepsilon}_{\vec{k}\lambda})\phi_{n_i\kappa_i\mu_i}(\vec{r})\\
\nonumber
& = & \int  \text{d}^2 {\rho}\,\bigs{\{}R(n_s,\kappa_s;n_i,\kappa_i)\Omega_{\kappa_s\mu_s}^{\dag}(\bvec{\rho})(\bvec{\sigma}\cdot\bvec{\varepsilon}_{\vec{k}\lambda})\Omega_{-\kappa_i\mu_i}(\bvec{\rho})\\
& & - R(n_i,\kappa_i;n_s,\kappa_s)\Omega_{-\kappa_s\mu_s}^{\dag}(\bvec{\rho})(\bvec{\sigma}\cdot\bvec{\varepsilon}_{\vec{k}\lambda})\Omega_{\kappa_i\mu_i}(\bvec{\rho})\bigs{\}}.
\end{eqnarray}

Further integration over the solid angle can be done with the spinor recurrence properties, cf. Eqs.~(3.1.4) and (3.1.5) in \cite{Szmytkowski2007}. Let $\vec{e}_x, \vec{e}_y, \vec{e}_z$ be the unit vectors of a right-handed Cartesian coordinate system, and $\vec{e}_{\pm} = \mp(\vec{e}_x\pm i\vec{e}_y)/\sqrt{2}$, then
\begin{eqnarray}
\vec{e}_z\cdot\bvec{\sigma}\Omega_{\kappa\mu}(\bvec{\rho}) & = & -\frac{2\mu}{2\kappa+1}\Omega_{\kappa\mu} (\bvec{\rho})
-2\frac{\sqrt{(\kappa+1/2)^2-\mu^2}}{\text{sgn}(\kappa)(2\kappa + 1)}\Omega_{-\kappa-1,\mu}(\bvec{\rho}),
\end{eqnarray}
\begin{eqnarray}
\nonumber
\vec{e}_{\pm}\cdot\bvec{\sigma}\Omega_{\kappa\mu}(\bvec{\rho}) & = &
\pm\sqrt{2}\frac{\sqrt{\kappa^2-(\mu\pm1/2)^2}}{2\kappa+1}\Omega_{\kappa,\mu\pm 1} (\bvec{\rho})\\
& & -\sqrt{2}\frac{\sqrt{(\kappa\pm\mu+1/2)(\kappa\pm\mu+3/2)}}{2\kappa + 1}\Omega_{-\kappa-1,\mu\pm 1}(\bvec{\rho}).
\end{eqnarray}
It shows that $V(n_s\kappa_s,n_i\kappa_i;\bvec{\varepsilon})$ can have nonzero values between states of $\kappa$ and $-\kappa$ or $\kappa\pm 1$, which implies $j\leftrightarrow j\pm 1$ as expected for  plane-wave radiation. We can further introduce a dimensionless function
\begin{eqnarray}\label{amplitude22}
\nonumber
G_A(f',s'; f,s; \vec{R}) & \equiv & G_A(n_{f'}\kappa_{f'}\mu_{f'},n_{s'}\kappa_{s'}\mu_{s'};n_{f}\kappa_{f}\mu_{f},n_{s}\kappa_{s}\mu_{s};\vec{R}) \\
\nonumber
& = & \int\frac{\text{d}^3 k}{(2\pi)^3}\,\frac{1}{k}\sum_{\lambda=1,2} \left\{
\frac{V(f',s';\bvec{\varepsilon}_{\vec{k}\lambda})\,
V^{\ast}(s,f;\bvec{\varepsilon}_{\vec{k}\lambda})}
{ E_{fs} + k - i\epsilon}\exp(i\vec{k}\cdot\vec{R})
\right. \\
\nonumber
& & \left.
+\frac{V(f,s;\bvec{\varepsilon}_{\vec{k}\lambda})\,
V^{\ast}(s',f';\bvec{\varepsilon}_{\vec{k}\lambda})}
{ E_{f's'} + k - i\epsilon}\exp(-i\vec{k}\cdot\vec{R}) \right\},\\
& &
\end{eqnarray}
where the electronic energies are taken in unit of $\hbar c/a_{0}$, the wave number $k$ in unit of $1/a_{0}$ (with the Bohr radius $a_{0}$). $G_{A}(f',s'; f,s; \vec{R}) \sim \alpha^2$ at $\vec{R} \sim 0$ and by dimensional analysis it decays as $1/R$ for short distance, up to some characteristic length $\sim a_0/\alpha$ (matching some inner-shell ionization energies). Then it likely decays in $1/R^2$ over long distance. For $E_{is}\cong E_{fs}$ and $E_{i's'}\cong E_{f's'}$, Eq.~(\ref{amplitude21}) evaluates to
\begin{eqnarray}\label{amplitude23}
 \frac{\mathcal{M}^{(2)}_{A}}{E_h} & \approx & (i)(2\pi)^2\alpha \sum_{s, s'}\;\left\{\frac{G_A^{\ast}(i',s'; i, s; \vec{R})\,G_A(f',s'; f,s; \vec{R})}{(E_{fs} + E_{f's'})}\right\},
\end{eqnarray}
where the denominator is in the range of $(1\sim Z)\alpha$, depending on the shells. Finally, there are two photons involved in the entire process, the pair of states $|i\rangle$ and $|f\rangle$, or $|i'\rangle$ and $|f'\rangle$ can thus differ by up to two angular momentum quanta.
\end{widetext}

At this point, we may gain qualitative characteristics of $\mathcal{M}^{(2)}_{A}$. Consider the case of quasi-diagonal exchange where the final states $f \rightarrow i'$ and $f'\rightarrow i$, i.e. $(n_f\kappa_f\mu_f) = (n_{i'}\kappa_{i'}\mu_{i'})$, $(n_{f'}\kappa_{f'}\mu_{f'}) = (n_i\kappa_i\mu_i)$ in quantum numbers.  The effective two-body interaction is ``attractive'' in the sense $i \mathcal{M}^{(2)}_{A} < 0$. Take a look at Eq.~(\ref{amplitude23}) for $s=s'$ and $\vec{R}=0$. Since $V^{\ast}(s,f;\bvec{\varepsilon}_{\vec{k}\lambda}) = V(f,s;\bvec{\varepsilon}_{\vec{k}\lambda})$ and $G_A(f',s'; f,s; 0) = G_A(f,s; f',s'; 0)$, the right-hand side goes as $\sim i\,|G_A(f,s; i, s; 0)|^{2}$.  For the general case of $s \neq  s'$, if we ignore the various messy factors involved, e.g. the dependence of $\vec{k}$, $E_{fs}$ etc. between them, $\mathcal{M}^{(2)}_{A}$ reduces to $i\,\sum_{s,s'}[V(f,s')V(s',i)]^{\ast}\,[V(f,s)V(s,i)]\sim i\, |\sum_{s}[V(f,s)V(s,i)]|^{2}$, which again has the same sign.

By dimensional analysis, the amplitude decays as $1/R^2$ over a short distance and $1/R^4$ afterwards. As the number of inner-shell states goes with $Z$,  $\mathcal{M}^{(2)}_A$ scales to $\sim (2\pi)^{2}Z^{2}\alpha^4\times E_h  \approx  10^{-2} $ eV, which can be surprisingly large. For an indirect comparison, it may be sufficient for the observed condensation energy per site ($\sim 10^{-4}$ eV) in CS. The latter is  itself several orders of magnitude larger than that per electron ($\sim 10^{-8}$ eV) in classical superconductivity (cf. Chap 2.3 of \cite{book:911358}). This estimate serves as a ballpark figure only as internal phase cancellations, but also enhanced $Q_{n\kappa}$ on lower $n$'s are not accurately counted.

Again, the analytic presentation above allows full numerical estimate should relativistic atomic wavefunctions become available.
Note that $\mathcal{M}^{(2)}_A$ is one less power in $\alpha$ compared to $\mathcal{M}^{(2)}_B$ below. It is due to that the bridging factor $1/(E_{fs} + E_{f's'})$ is a fraction of $1/\alpha$. This remarkable $1\sim 2$ orders of enhancement can let $\mathcal{M}^{(2)}_A$ dominate the pairing source of HTS in the present context.

Finally and similar to the one-photon case, we can take for the moment $f=i$ and $f'=i'$ then summarize over $i$, $i'$. The result gives, by standard perturbation, the correlation energy under two-photon exchange. It predicts a relativistic attraction between two close-shell atoms/ions of a heavy element over a distance. Barring a fundamental flaw in our analysis, to our knowledge this is the first time that such an attraction is raised. We will return to this later in this work.

\subsection{RET via Virtual Photons} \label{RET}

We can likewise apply the analysis to Class B illustrated in Fig.~\ref{M2}(b). Consider the "forward propagation" where two photons originate at atom 1 and annihilate at atom 2. It yields,
\begin{widetext}
\begin{eqnarray}\label{amplitude24}
\nonumber
 \mathcal{M}^{(2)}_{B,1\rightarrow 2} & = & (-i) (ec)^4\sum_{s, s'}\int\text{d}^3 r_1 \text{d}^3 r_2 \text{d}^3 r_3 \text{d}^3 r_4\;\times \\
\nonumber & & \langle F|\hat{c}^{\dag}_{s'}(\vec{R})\hat{V}_{s'i'}(\vec{r}_4-\vec{R})\hat{c}_{i'}(\vec{R})
\frac{1}{E_I - \hat{\mathcal{H}}_{0} + i\epsilon}
\hat{c}^{\dag}_{f'}(\vec{R})\hat{V}_{f's'}(\vec{r}_3-\vec{R})\hat{c}_{s'}(\vec{R})\times\\
\nonumber & &
\frac{1}{E_I - \hat{\mathcal{H}}_{0} + i\epsilon} \hat{c}^{\dag}_{s}(0)\hat{V}_{si}(\vec{r}_2)\hat{c}_{i}(0)
\frac{1}{E_I - \hat{\mathcal{H}}_{0} + i\epsilon}\hat{c}^{\dag}_{f}(0) \hat{V}_{fs}(\vec{r}_1)\hat{c}_{s}(0)|I\rangle \\
\nonumber & = & (i)(ec)^4\sum_{s, s', p, p'}\int\text{d}^3 r_1 \text{d}^3 r_2 \text{d}^3 r_3 \text{d}^3 r_4\;\times \\
\nonumber & & \langle F|\left\{
\frac{\hat{c}^{\dag}_{s'}(\vec{R})V_{s'i'}(\vec{r}_4, p)\hat{a}_p(\vec{R})\hat{c}_{i'}(\vec{R})\,
\hat{c}^{\dag}_{f'}(\vec{R})V_{f's'}(\vec{r}_3, p')\hat{a}_{p'}(\vec{R})\hat{c}_{s'}(\vec{R})}
{E_{fi} + E_{f's'} + \hbar\omega_p - i\epsilon}
 +\right. \\
\nonumber & & \left.
\frac{\hat{c}^{\dag}_{s'}(\vec{R})V_{s'i'}(\vec{r}_4-\vec{R}, p')\hat{a}_{p'}(\vec{R})\hat{c}_{i'}(\vec{R})\,
\hat{c}^{\dag}_{f'}(\vec{R})V_{f's'}(\vec{r}_3-\vec{R}, p)\hat{a}_{p}(\vec{R})\hat{c}_{s'}(\vec{R})}
{E_{fi} + E_{f's'} + \hbar\omega_{p'} - i\epsilon}
 \right\}\\
\nonumber & &
\times \,\frac{1}{E_{fi} + \hbar\omega_p + \hbar\omega_{p'}- i\epsilon}\times\\
& & \frac{1}{2}\left\{\frac{\hat{c}^{\dag}_{s}(0)V^{\ast}_{is}(\vec{r}_2, p')\hat{a}^{\dag}_{p'}(0)\hat{c}_{i}(0)
\,\hat{c}^{\dag}_{f}(0) V^{\ast}_{sf}(\vec{r}_1, p)\hat{a}^{\dag}_p(0)\hat{c}_{s}(0)}{E_{fs} + \hbar\omega_p - i\epsilon}+ (p\leftrightarrow p')\right\}|I\rangle.
\end{eqnarray}
Taking $E_{fi}\cong 0$, Eq.~(\ref{amplitude24}) can be written as
\begin{eqnarray}\label{amplitude25}
\nonumber
 \mathcal{M}^{(2)}_{B,1\rightarrow 2} & \approx & (i)\frac{(ec)^4}{2}\left(\frac{\hbar}{2\epsilon_0}\right)^2 \sum_{\lambda, \lambda'}\int\frac{\text{d}^3 k}{(2\pi)^3} \frac{\text{d}^3 k'}{(2\pi)^{3}} \frac{\exp[i(\vec{k}+\vec{k}')\cdot\vec{R}]}{\omega_{\vec{k}'}\omega_{\vec{k}'}}\;\times \\
\nonumber & & \sum_{s'}\left\{
\frac{V(s',i',\bvec{\varepsilon}_{\vec{k}\lambda})\,
V(f',s',\bvec{\varepsilon}_{\vec{k}'\lambda'})}
{ E_{f's'} + \hbar\omega_{\vec{k}} - i\epsilon}
 +
\frac{V(s',i',\bvec{\varepsilon}_{\vec{k}'\lambda'})\,
V(f',s',\bvec{\varepsilon}_{\vec{k}\lambda})}
{ E_{f's'} + \hbar\omega_{\vec{k}'} - i\epsilon} \right\}\\
\nonumber & &
\times \,\frac{1}{E_{fi} + \hbar\omega_{\vec{k}} + \hbar\omega_{\vec{k}'}- i\epsilon} \times \\
 & & \sum_{s}\left\{\frac{V^{\ast}(i,s,\bvec{\varepsilon}_{\vec{k}'\lambda'})\,
V^{\ast}(s,f,\bvec{\varepsilon}_{\vec{k}\lambda})}{E_{fs} + \hbar\omega_{\vec{k}} - i\epsilon}
+
\frac{V^{\ast}(i,s,\bvec{\varepsilon}_{\vec{k}\lambda})\,
V^{\ast}(s,f,\bvec{\varepsilon}_{\vec{k}'\lambda'})}{E_{fs} + \hbar\omega_{\vec{k}'} - i\epsilon}\right\}.
\end{eqnarray}
Compared to the expression in Class A, the current one involves different scaling factors in $k$. At the higher end of the spectrum, the integrand scales as $1/k^5$, with an extra $1/k$, while at the lower end, the bridging factor $1/(E_{fi} + \hbar\omega_{\vec{k}} + \hbar\omega_{\vec{k}'} - i\epsilon) \approx 1/(\hbar\omega_{\vec{k}} + \hbar\omega_{\vec{k}'})$ dominates the weight. The latter justifies our emphasis on its long-range characteristic. Note that $E_{fi}$ is retained in the expression in Eq.~(\ref{amplitude25}) because the denominator there can vanish (cf. below).

Again let electronic energies in unit of $\hbar c/a_{0}$, the wave number $k$ in unit of $1/a_{0}$, we have the dimensionless form
\begin{eqnarray}\label{amplitude26}
\nonumber
 \frac{\mathcal{M}^{(2)}_{B,1\rightarrow 2}}{E_h} & \approx & (i)(2\pi)^2\frac{\alpha}{2} \sum_{\lambda, \lambda'}\int\frac{\text{d}^3 k}{(2\pi)^3} \frac{\text{d}^3 k'}{(2\pi)^{3}} \;\times \\
& & \frac{G_B^{\ast}(f, i;\vec{k}\lambda,\vec{k}'\lambda')\,G_B(i', f';\vec{k}\lambda,\vec{k}'\lambda')}{kk'\,[E_{fi} + k + k' - i\epsilon ]}\exp[i(\vec{k}+\vec{k}')\cdot\vec{R}],
\end{eqnarray}
where the ``form factor'' is a summation over the inner shell states
\begin{eqnarray}\label{amplitude27}
\nonumber
G_B(i, f;\vec{k}\lambda,\vec{k}'\lambda') & \equiv & G_B(n_{i}\kappa_{i}\mu_{i},n_{f}\kappa_{f}\mu_{f};k,k',\bvec{\varepsilon}_{\vec{k}\lambda},\bvec{\varepsilon}_{\vec{k}'\lambda'}) \\
& = & \sum_{s}\left\{
\frac{V(s,i,\bvec{\varepsilon}_{\vec{k}\lambda})\,
V(f,s,\bvec{\varepsilon}_{\vec{k}'\lambda'})}{ E_{fs} + k - i\epsilon}
+
\frac{V(s,i,\bvec{\varepsilon}_{\vec{k}'\lambda'})\,
V(f,s,\bvec{\varepsilon}_{\vec{k}\lambda})}{ E_{fs} + k' - i\epsilon} \right\}.
\end{eqnarray}
The backward process where two virtual photons originate in the second atom can be added via substitutes $\mathcal{M}^{(2)}_{B,2\rightarrow 1} = \{\mathcal{M}^{(2)}_{B,1\rightarrow 2}:\vec{R} \rightarrow -\vec{R}; i', f' \leftrightarrow i, f\}$. Putting them together we arrive at
\begin{eqnarray}\label{amplitude28}
\nonumber
 \frac{\mathcal{M}^{(2)}_{B}}{E_h} & = & \frac{\mathcal{M}^{(2)}_{B,1\rightarrow 2}}{E_h} + \frac{\mathcal{M}^{(2)}_{B,2\rightarrow 1}}{E_h} \\
\nonumber
&  \approx & (i)(2\pi)^2\frac{\alpha}{2} \sum_{\lambda, \lambda'}\int\frac{\text{d}^3 k}{(2\pi)^3} \frac{\text{d}^3 k'}{(2\pi)^{3}} \;\times \frac{1}{kk'}\\
\nonumber
& & \left\{\frac{G_B^{\ast}(f, i;\vec{k}\lambda,\vec{k}'\lambda')\,G_B(i', f';\vec{k}\lambda,\vec{k}'\lambda')\exp{[i(\vec{k}+\vec{k}')\cdot\vec{R}]}}{E_{fi} + k + k' - i\epsilon} + \right.\\
& &
\left.\;\frac{G_B^{\ast}(f', i';\vec{k}\lambda,\vec{k}'\lambda')\,G_B(i, f;\vec{k}\lambda,\vec{k}'\lambda')\exp{[-i(\vec{k}+\vec{k}')\cdot\vec{R}]}}{E_{f'i'} + k + k' - i\epsilon}\right\}.
\end{eqnarray}
\end{widetext}

For a qualitative comparison of $\mathcal{M}^{(2)}_{B}$ to $\mathcal{M}^{(2)}_{A}$, there are similarities and differences. On the quasi-diagonal exchange $f \rightarrow i'$ and $f'\rightarrow i$, the effective interaction is again attractive.  For an estimate on the order of magnitude, $G_B$ scales as $Z\alpha$ for small $k$ (taking into account that $E_{fs}\sim \alpha$) but reduces to $Z\alpha^2$ in majority of the $k$ space. The integral over $k$ can be split into two parts, first up to a cutoff $\sim \alpha$, then to a second (upper) cutoff $\sim 1$. Apart from the Fourier exponent, the integrand scales as $1/k^{3}$ in the first, but as $1/k^5$ in the second region. By dimensional analysis, $\mathcal{M}^{(2)}_{B}$ delays as $1/R$ at short range and $1/R^{3}$ over longer distance. The strength of interaction scales to $\sim (2\pi)^{2}Z^{2}\alpha^5\times E_h \approx 7\times 10^{-5}$ eV.  This is roughly the order of Zeeman split under 1 Tesla of magnetic field, less than that from Class A.

The most distinct feature of Class B is embedded in the bridging factor
\begin{equation}
\frac{1}{E_{fi} + k + k' - i\epsilon} = \mathcal{P}\frac{1}{k + k' - E_{if}} +
i\pi\delta(k + k' - E_{if}).
\end{equation}
It reveals a ``relativistic'' RET via virtual photons when $E_{if} > 0$. Namely, an excited atom 1 can transfer the energy to atom 2 over a distance. The $\delta$-function in the above sets the $\vec{R}$-dependence of the transfer rate. Take a smooth variation of $G_{B}$ on $\vec{k}, \vec{k'}$, the dependence on $\vec{R}$ is given by
\begin{equation}
\int\frac{\text{d}^3 K}{(2\pi)^3}\frac{\text{d}^3 q}{(2\pi)^3}\frac{\delta(|\vec{q} - \frac{\vec{K}}{2}| + |\vec{q} + \frac{\vec{K}}{2}|-E_{if})\cos[\vec{K}\cdot\vec{R}]}{|\vec{q} - \frac{\vec{K}}{2}||\vec{q} + \frac{\vec{K}}{2}|}.
\end{equation}
On further inspection, the singularity causes the transfer range to scale with the wavelength $\lambda$ of the resonance energy itself, with the decay rate $\sim (2\pi)^{2}Z^{2}\alpha^3\times (E_h/\hbar) \times (a_{0}/\lambda)^{3}$. Thus it can facilitate long-range transfer of energy, albeit at an increasingly slower rate as $\lambda$ gets longer. Such a prediction may be used to interpret certain unusually high rate of RET involving heavy elements.

We can try to get an impression of the effect before leaving the topic. Take a visible light with $\lambda \sim 10^{4} a_{0}$. This gives the transfer rate $\sim 1/$sec. For a medium of ``atom 2'' at a density $(10\,\AA)^{-3}$, the decay time of an excited ``atom 1'', which need not be the same element as atom 2, falls in the nanosecond range, same order as the spontaneous emission rate! A possible exemplary instance will be mentioned in Sect. \ref{sect_CON}.


\section{Application to Cuprate Superconductivity}


We have explained to an extent in the introduction why theories based on non-relativistic Coulomb interaction, which includes versions of spin-wave based approach, may fail to capture the essence of HTS. We are now in a position to explore what our radiative one-atom and two-atom calculation may imply in the context. Whether there exists a unified framework that can be adopted  for the vast properties from decades of extensive researches? We will use YBCO as an exemplary material to present our theory, and will refer to other systems to cover more grounds. For the sake of clearness of presentation, we focus in this section on the physical concepts, origins, and processes identified in the theory, leaving the tedious algebraic works to the appendices.

\label{sect_HTS}
\subsection{How Relativity enters a Cuprate Plane}
\label{sect_HTS_A}

In this work, we take the view that the Barium element in the plane containing the apical oxygens, or a similar heavy element(s) in traditionally the charge reservoir layer(s) play a pivot role in CS. We first illustrate a pathway how relativistic effects originated from Ba$^{2+}$ exert over the cuprate plane(s), with the latter turning SC upon doping. To establish the connection, we need some details of the relevant electronic configuration. At half filling, the cuprate plane is an AF Mott insulator where an electron, or an equivalent hole within a set of electronic orbitals, sits on each Cu$^{2+}$. But where are holes physically located when new ones are doped into the cuprate plane? Band calculations and analysis \cite{PhysRevB.39.9028} of the on-site Coulomb repulsion indicate that they should stay on O$^{2-}$, turning the latter into O$^{1-}$. Though popular one-band Hubbard model or the related $t$-$J$ model argues that two holes, one on Cu$^{2+}$ and one on O$^{1-}$, prefer to bind into a deep spin-singlet pair.

\begin{figure}[!ht]
\centering
\begin{tabular}{c}
\includegraphics[width=0.48\textwidth]{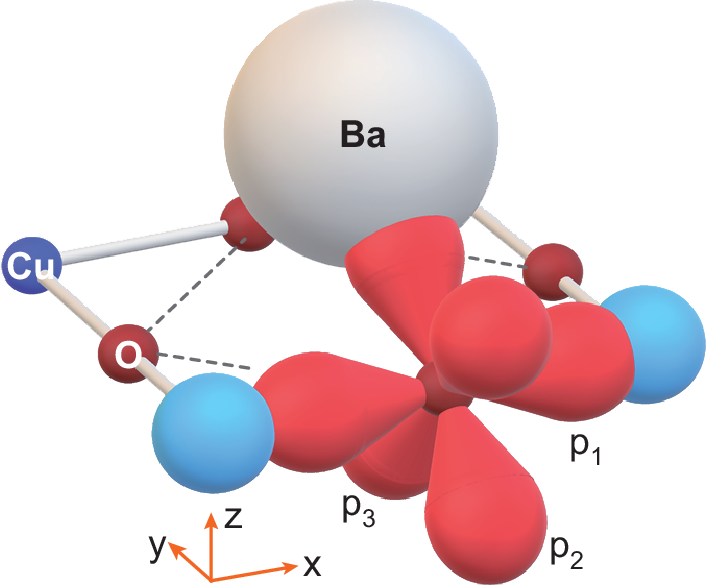}
\end{tabular}
\protect\caption{Schematic orbital overlap between the in-plane O$^{2-}$, Cu$^{2+}$ and the apical Ba$^{2+}$.  At the center of interest is the electronic $2p$-orbitals on O$^{2-}$. For the selected O$^{2-}$, the $p_{2}$-orbital  significantly overlap with that of Ba$^{2+}$, while the $p_{1}$-orbital bonds with $3d$-orbitals of Cu$ ^{2+}$ as usual.}
\label{Overlap}
\end{figure}

The one-band truncation may miss out crucial itinerancy-related properties of the carriers. Majority of Appendix \ref{SHub} is devoted to address the question. On small doping from the half filling, we use a two-band, three-orbital Hubbard model as the framework for our analyses. An set of effective Hamiltonians that ought to better describe the problem are derived. In a revised picture, the AF spins on Cu$^{2+}$ remain largely in position, most likely in resonant valence bond (RVB) states. The latter are found  exceptionally close to true ground state at half filling \cite{CHEN1993373,PhysRevB.53.289}. The itinerancy comes from hopping of holes on the square sub lattice of O$^{2-}$, between the $p_x$ and $p_y$ orbitals. Then there are ions of {\em very large and heavy} element, e.g. Ba$^{2+}$ in YBCO, that sit atop of the O$^{2-}$ squares. This leads to the overlap of the $p$-orbitals of O$^{2-}$ with the $s$-, $p$-, and (perhaps mostly) $d$-orbitals of Ba$^{2+}$. From the Ba$^{2+}$ perspective, the hopping is precisely the type of scattering process that has been investigated over the last three sections.  These key points are illustrated in Fig.~\ref{Overlap}.

\subsection{Spin-Momentum Locking Explained}
\label{sect_HTS_B}

Having established the connection, we first look to identify some \textcolor{blue}{signature relativistic effects} on the electronic properties. The one-photon exchange has been re-examined in Appendix \ref{SAP} in the non-relativistic limit of Pauli approximation. One of the terms resembles a familiar SO interaction except for an inverse sign compared to a conventional one under strong electric field from nucleus. A standard term $-g\vec{L}\cdot\vec{S}$ with $g \sim 0.1$ eV$/\hbar^{2} >0$ may be used to (partially) describe the radiative effect. The new sign, cf. Eq.~(\ref{SH31}) of Appendix \ref{SAP}, matches the experimental observation discussed below.

\begin{figure}[!ht]
\includegraphics[width=0.48\textwidth]{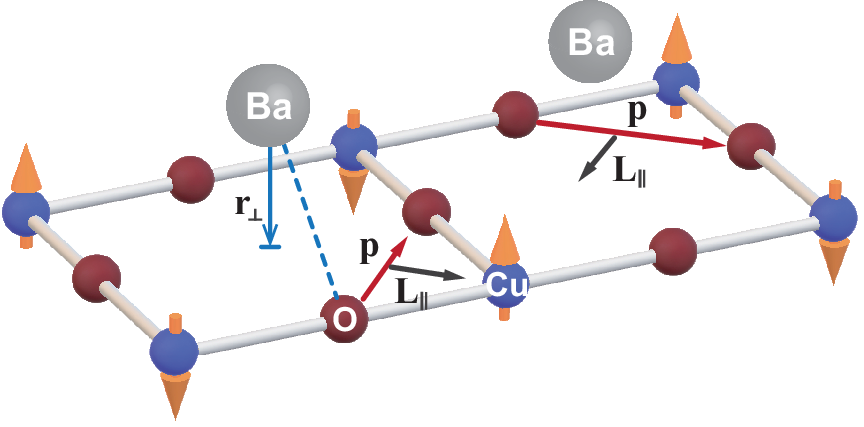}
\protect\caption{In-plane angular momentum $\vec{L_{\parallel}}$ generated by the nonzero $\vec{r}_{\perp}$ from the apical Ba$^{2+}$.  For an electron moving across the O$^{2-}$ sites, it always points to the right-hand side of the momentum, locking the electron spin with it under the radiative SO coupling.
}   \label{locking}
\end{figure}

Recall that the angular momentum $\vec{L} = \vec{r}\times \vec{p}$. Starting from a Ba$^{2+}$ position atop of a cuprate layer, we have the component $\vec{r}_{\perp}\neq 0$ going downward from Ba$^{2+}$, cf. Fig.~\ref{locking}. The associated angular momentum then has an in-plane component  $\vec{L_{\parallel}} = \vec{r_{\perp}}\times \vec{p}$ which points to the right-hand side of the momentum vector. Therefore the one-body interaction would attempt to lock the electron's spin to the same direction. The out-of-plane one, on the other hand, would point upward or download, depending on which side of the O$^{2-}$ square the electron travels relative to the Ba$^{2+}$ ion.  It leads to zero average. The whole situation is illustrated in Fig.~\ref{locking}. The same argument applies to the opposite cuprate layer with Ba$^{2+}$ beneath the plane, except then the spin textual would rotate on the reverse direction.

This novel hidden spin symmetry has been clearly demonstrated in Bi2212 (with Sr$^{2+}$ replacing Ba$^{2+}$). The spin textual turns clockwise on the upper cuprate plane while anti-clockwise on the lower one, cf. Fig. 5 of \cite{Gotlieb1271}. Further analysis is presented in Appendix \ref{SRA}, with more drawing of spin textures presented in Fig.~\ref{FigS5}. Our theoretical analysis avoids a Rashba-effect explanation. The latter would require two Bloch bands and would rely on the presence of strong inter-layer electric field. Moreover, the proposed fields would point to the positively-charged Ca$^{+2}$ layer (cf. \cite{Gotlieb1271}), in apparent violation of elementary physics.

\subsection{Pairing Source for Superconductivity}
\label{sect_HTS_C}

We now turn to the attractive two-body interaction offered by the relativistic two-photon exchanges. As indicated by the calculation, the interaction takes place over distance of some equivalent X-ray wavelength matching ionization energy of core electrons. For Barium ($Z=56$) as in YBCO, many of the electrons are in the $3d$-shell with ionization energy 780 eV, or 16 \AA\; cf. \cite{SINHAROY1980369}. The scale is roughly 4 lattice constant. By this account, the onset of the SC phase at $\delta_{h} \cong 0.05$ can be identified as finding roughly 2 holes close enough to start the interaction. As illustrated earlier in Fig.~\ref{Fig1}, the two-body force is a current-current attraction when two electrons (or holes) move in opposite direction on topologically same path but relative to different Ba$^{2+}$'s in real space.

At the optimal doping for condensation energy \cite{KOZLOWSKI1991113}, $\delta_{h} \cong 0.2$, there are $\sim 10$ holes within the pairing range that a hole can find. Can such a low number be sufficient for the observed condensation energy in CS? For a rough estimate, we assume that each pair is capable of taking a few percentage share of the pairing energy ($\sim 10^{-2}$ eV), i.e. contributing an average $\sim 10^{-4}$ eV to the condensation. The 10 pairs add up to $\delta_{h}/2 \times 10 \times 10^{-4}$ eV $\sim 10^{-4}$ eV (i.e. $\sim $ K) per unit cell of the cuprate plane, the correct magnitude found in CS \cite{LORAM2000831,LEGGETT19981729}. More analysis is presented in Appendix \ref{SODLRO}, which includes ``crowd'' limitation that can lead to rapid drop-off of the energy in the over-doped regime.

\subsection{Spin-Hole Separation Revisited}
\label{sect_HTS_D}

Considerable details can be worked out once the nature of the pairing force is settled.  To set the stage, we need an appropriate framework that can describe reasonably well the normal-state properties. Appendix \ref{SHub} starts with a two-band, three-orbital Hubbard model with realistic parameters based band calculation \cite{PhysRevB.39.9028}. The work by Zhang \& Rice \cite{PhysRevB.37.3759} which derived the popular one-band $t$-$J$ model is revisited. We found that the validity of the one-band truncation must be questioned once the itinerancy of the $p$-band is included.  Rather, thoughtful analyses on processes for the effective interaction derived from the two-band Hubbard model presents a different picture as discussed below.

What is the energy of the slave boson, a spin-singlet entity which represents an empty ``$d$-state'' of Cu$^{2+}$-site in the model? The entity results from binding of a central $d$-spin to the $p^{\text{(s)}}$-hole, a symmetrically superposition of $p$-states on its four O$^{2-}$ neighbors. It turns out the energy lies quite literally above the bottom of the $p$-band because the $p^{\text{(s)}}$-branch is from the upper dispersion of the $p$-band. There is another branch formed by its anti-symmetric conjugate, denoted as $p^{\text{(a)}}$-hole that takes the lower dispersion. A $p^{\text{(a)}}$-hole in fact favors triplet pairing with $d$-spin at reduced strength. As a result, the slave boson would become a $d$-spin binds to a wave package of $p$-hole that also engages much of the $p^{\text{(a)}}$-states. The binding is shallow and can be detached. The dissolution can result in itinerant wave packages in the $p^{\text{(a)}}$-branch, while the bing energy manifests itself as the well-known pseudo-gap widely observed in CS.

In an attempt to justify the framework, we notice that the underlying electronic configuration for the Hubbard model, as illustrated in Fig.~\ref{FigS1}, has asymmetry in the mirror reflection with regard to the bonding and anti-bonding for pairs between $d$-state of Cu$^{2+}$ and $p$-state of O$^{2-}$. Small hybrid of O$^{2-}$ $s$-state onto the $p$-orbitals results in broken symmetry on the $p^{\text{(a)}}$-band, i.e. uneven dispersion on two diagonal directions,  cf. Fig.~\ref{FigS3}. This explains naturally the electronic nematicity detected in a carefully crafted experiment \cite{Wu2017} where rare zero-field ``Hall resistivity'' oscillates continuously as the orientation of measurement rotates. The behavior was observed over a wide range of doping and temperature, making it challenge to other types of interpretation as claimed by the work.

\subsection{Pairing without $\vec{k}$-space Redistribution}
\label{sect_HTS_E}

We now move on to the superconductivity. In Appendix \ref{SRA}, the relativistic two-body ``attractive'' interaction is introduced in accordance with the underlying physical processes identified in Sect. \ref{sect_HTS_C}. Included in the terms is from the current-current process with no spin flips. Some spin-flip couplings are ignored based on transition amplitude comparison. These terms are picked for having (likely) negative matrix elements within a range of distance ($\sim 4$ lattice constant for Ba$^{2+}$). In Appendix \ref{SODLRO}, we show how off-diagonal long range order (ODLRO) in the presence of the attraction can arise and lead to condensation. The paring is among the $p$-holes only. Some ballpark doping criteria were derived for the possible range of SC, which are found to match experiment.

In Appendix \ref{SBCS} we present a generic, but in-depth argument why a non-Fermi distribution of $p$-holes can be crucial to HTS. Both the ground state condensation energy and the finite temperature extension were done in parallel to the classical BCS theory. The procedure proposes the keys to achieve high $T_{c}$. Finally in Appendix \ref{SWavepacket}, the approach is further refined with the band details derived earlier in Appendix \ref{SHub}. It results in what we term as ``Wave package-based Coooper pairs''. Various peculiar properties of CS are explored, which covers the relationship to the pseudo gap, the entropy-induced doping dependence and pre-$T_c$ Cooper pairs, as well as why the optimal doping does not coincide with the maximum condensation energy.

Our quantitative analyses in the appendices have consolidated the speculation on the origin of CS. The critical characteristic of CS lies in that $p$-holes are unconventional, the elaborate correlations between $d$- and $p$-holes leads to occupation number in $\vec{k}$-space across portion of the $p$-band that is neither zero or unity (at zero temperature). Such non-Fermi distribution appears to be a prerequisite for HTS. It can allow relatively weak attraction force to regulate the pairing amplitude and achieve ODLRO on the $p$-holes with minimal extra burden such as ``kinetic'' energy. The low cost in free energy can persist to finite temperature and is closely related to the pseudo gap in the normal phase.  

\subsection{Evidences of Heavy Element Effects}
\label{sect_HTS_F}

The mechanism proposed in this work, as summarized earlier in Fig.~\ref{Fig1}, primarily relies on having some heavy element in the ``loop''. What is the best way to select the element(s)? It appears that having a shear large atomic number $Z$ is not necessarily the answer. The reason that Barium and Strontium are ideal picks is also owing to their sizes. Overlap of wavefunctions between the outer and the inner shells is crucial for exposing the relativistic effects. In fact, common leading elements in terms of atomic radius are: Francium (Fr), Caesium (Cs), Rubidium (Rb), Potassium (K), Barium (Ba), Strontium (Sr), Yttrium (Y), Calcium (Ca). And many of them do have had frequent appearance in CS (cf. Table 50.4 and 50.9 of \cite{Wesche2017}). In a particular arrangement \cite{PhysRevB.80.094523}, a systematic substitute of Sr by Ba in Sr$_{2-x}$Ba$_{x}$CuO$_{3+\delta}$ shows a steady increase of $T_{c}$ from 75 K to 98 K at $x=0.6$, which lends some support to the above speculation.

The degree of overlap also explains the variation of T$_c$ with respect to the number of cuprate planes in HTS materials. The crystal distances in Tl-12$(n-1)n$ compounds in the $c$-axis (cf. Fig. 50.14 of \cite{Wesche2017}) clearly indicate that Ba$^{2+}$ are closer to the cuprate planes as the layers stack up, leading to shorter distance between O$^{2-}$ and Ba$^{2+}$ (or its substitute). This results in stronger overlap hence enhances the relativistic two-body attraction.

The same can be said on the pressure-induced $T_{c}$ enhancement. As a further, exemplary evidence, the overlap effects become rather dramatic in a report where apical Cu-O has a shorter bond length than the in-plane Cu-O (cf. Fig. 3 in \cite{Li12156}), leading to much reduced distance between Ba$^{2+}$ and in-plane O$^{2-}$. An 75\% increase of T$_c$ has been observed as the consequence as well as extending the SC phase to the heavily overdosed region (predicted in Appendix \ref{SODLRO}).


\section{Discussions}
\label{sect_CON}

It is rather improbable to explore the entire HTS literature in a single work,  we are hopeful that the new concept, formalism, hypothesis and predictions inject some ``fresh ideas'' to the HTS research in a general way. We have not touched the iron-based HTS, though we do expect that some of the approaches work there too.
We have also not mentioned any optical properties. To investigate the latter one will need to carry out more specific calculations based on the formalism. Therefore the EM properties of the new mechanism remains elusive. Though many of the properties are likely not directly relevant to HTS \cite{Markowitsch_2009}, some anomalies \cite{PhysRevB.63.224514} may be be further studied in the current context.

How does HTS benefit from the low dimensionality? One primary character of the latter is to increase the opportunity of having the current-current attraction  where a pair of holes head on opposite directions. It also appears to be a necessary environment for confining the states of $p$- and $d$-holes for bound pair, creating the pre-cursor for SC pairing under a non-Fermi distribution. Finally the existence of separate charge reservoir layers where heavy heavy element resides might be beneficial. These points have not had much attention in our analyses. More should be explored in future studies.

We would like to conclude with some remarks on testing the theory. Are we able to put forward certain proposal to make our theory falsifiable? Having presented considerable algebraic details, the task might not be as difficult as it sounds. For instance the relationship between the pairing amplitude, the $\vec{k}$-space particle density, and the condensation energy presented in Appendix \ref{SWavepacket} may be compared to experiment.

Moreover, we do have concrete predictions related to the relativistic atomic effects that may be verified / falsified experimentally. The first is the existence of radiative-induced attraction between two close-shell heavy atoms/ions. It decays over distance as $1/R^{4}$, slower than $1/R^{6}$ in the Lennard-Jones potential. This can be tested on e.g. inert gas. The other one is the relativistic RET over long distance. Such effects may have been observed \cite{excitation_energy_transfer} in novel energy transfer from excited Mercury to Thallium in a mixed metal vapor at merely 500K. The process undergoes a large blue shift ($\sim 1$ eV), picking up thermal energy from Maxwell distribution.  Experiments like this (century old, predated quantum mechanics) can be re-analysed with our new formula.

To conclude, we take an ambitious task to propose a relativistic, a rather fresh mechanism for CS.  Our claims are backed up by standard QED calculations that target the effects from the core electrons of large and heavy element. Applying the discovery to HTS and taking into account the specific circumstance around the cuprate plane(s), we are able to present a consistent, physically-intuitive theory for the ``exotic'' superconductivity. Some predictions are subject to experimental tests and we look forward to affirmative outcomes. Relativity might appear ultra fast and untouchable, but it after all offers us the wonderful magnetism in everyday life.

\begin{acknowledgments}
This work was supported in part by the National Natural Science Foundation of China (YCC, Grant Approval No. 12375034).  AJL thanks the Shanghai Center for Quantitative Life Sciences and Shanghai University for their hospitality while part of this work was performed. And YCC, BS and XZ are grateful to the hospitality of Material Science Research Lab in UIUC where some key ideas were formulated in the spring break of 2019. We thank Prof. J. M. Kosterlitz for his critical reading of the manuscript and valuable suggestions on this project. \\ \\
\end{acknowledgments}


\appendix
\newcounter {figure1}
\renewcommand{\thefigure}{S\arabic{figure1}}

\newpage
\section{Hamiltonians from a Two-band Hubbard Model}
\label{SHub}

Throughout this and the remaining appendices, the fundamental carriers used in our analyses always refer to {\em holes} in a cuprate plane. The ``vacuum state'' $|0\rangle$ of no holes corresponds to the close shell Cu$^{1+}$ ($d^{10}$) and O$^{2-}$ ($p^{6}$). Hence $\varepsilon_{p}$  below is the energy to add a hole to an in-plane O$^{2-}$ which would become O$^{1-}$, while $\varepsilon_{d}\,(\triangleq  0)$ is for Cu$^{2+}$ (singly occupied state) and it sets the reference energy level for the entire system.

We have discussed in depth in the main work the application of the newly uncovered relativistic/radiative effects to HTS. It may present a new perspective to understand CS. The proposed theory is based on a two-band model in which Cu$^{2+}$ spins are largely separated from itinerant $O^{1-}$ holes. In this appendix,  we justify such a picture starting with a realistic two-band, three-orbital tight-binding Hubbard model, which ought to cover reasonably well the essence of the cuprate plane. To be specific, we will utilize a set of reference parameters extracted from band calculation \cite{PhysRevB.39.9028}. We will focus on small doping that matches to the under-doped regime where the Cu spins are in RVBs beyond the AF phase.

\subsection{From Hubbard Model to Spin Hamiltonian}

\begin{figure}[!ht]
\addtocounter {figure1} {1}
\centering
\begin{tabular}{c}
\includegraphics[width=0.48\textwidth]{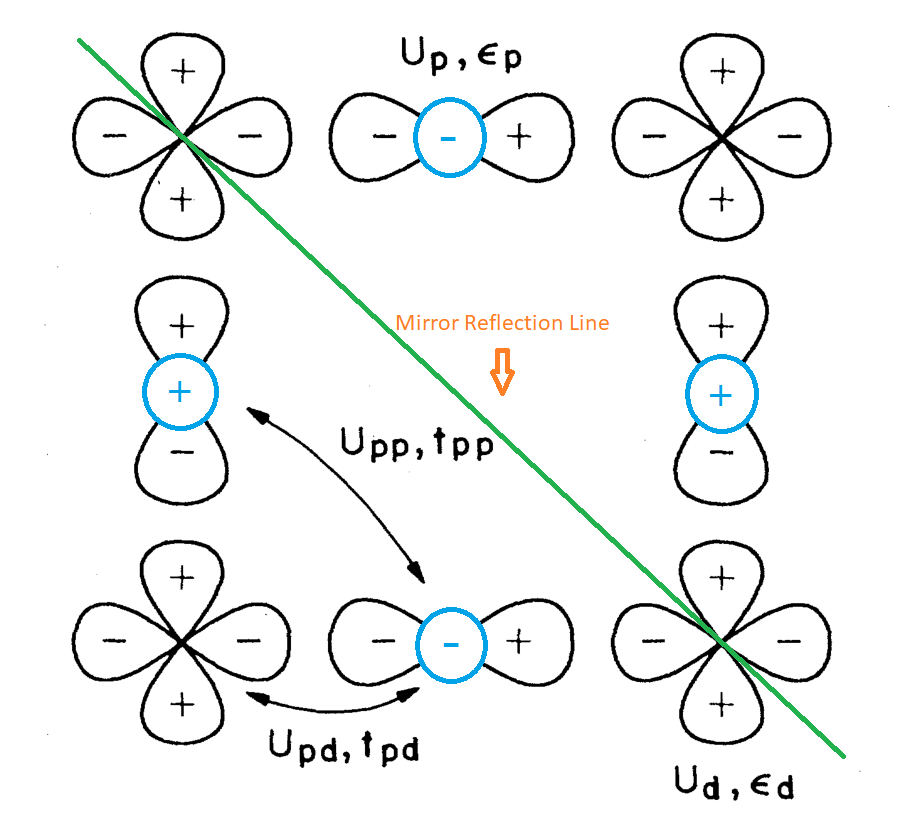}
\end{tabular}
\protect\caption{The electronic orbitals of holes in the starting Hamiltonian, with $d$ referring to Cu and $p$ to O sites. We let $\varepsilon_{d} = U_{pp} = U_{pd} = 0$ to retain only the on-site Coulomb repulsion for clearance. A set of reference parameters are taken from \cite{PhysRevB.39.9028}, which has $U_{d}\sim 10$ eV, $\varepsilon_{p} \sim 3$ eV, $U_{p} \sim 4$ eV, $t_{pd} \sim 2 t_{pp} \sim 1$ eV. Small hybrid of $s$-orbitals (in blue circles) on each O$^{2-}$ strengthens (weakens) the bonding (anti-bonding) to the $d$-orbitals. It has the same symmetry as the $d$-states therefore preserves a mirror symmetry (with odd parity) as indicated.}
\label{FigS1}
\end{figure}

The basic electronic configuration for the Hubbard model is shown in Fig.~\ref{FigS1} where $t_{pd}$ and $t_{pp}$ are much smaller than $U_{d}$, $\varepsilon_{p}$ and $U_{p}$. This is often called three-orbital or three-band model that includes the orbitals of $d_{x^{2}-y^{2}}$ on Cu and $p_{x}$, $p_{y}$ on O's in two axes. In the large-$U$ limit we  take the inter-atomic tunneling as perturbation to the on-site Hamiltonian. In terms of 2$^{\text{nd}}$ quantization operators, $\hat{d}^{\dag}_{j\sigma}, \hat{d}_{i\sigma}$, $\hat{n}^{\text{d}}_{j\sigma}\equiv  \hat{d}^{\dag}_{j\sigma}\hat{d}_{j\sigma}$ for a hole of spin $\sigma$ on $j^{\text{th}}$ Cu$^{1+}$ ($\varepsilon_{d}$ set to zero), and $\hat{p}^{\dag}_{l\sigma}, \hat{p}_{l\sigma}$, $\hat{n}^{\text{p}}_{l\sigma} \equiv \hat{p}^{\dag}_{l\sigma}\hat{p}_{l\sigma}$ on $l^{\text{th}}$ O$^{2-}$, we have the 0$^{\text{th}}$ order Hamiltonian
\begin{equation}\label{SH0}
\hat{H}_{0} = \sum_{j}U_{d}\hat{n}^{\text{d}}_{j\uparrow}\hat{n}^{\text{d}}_{j\downarrow}
+\sum_{l,\sigma}\varepsilon_{p}\hat{n}^{\text{p}}_{l\sigma} + \sum_{l}U_{p}\hat{n}^{\text{p}}_{l\uparrow}\hat{n}^{\text{p}}_{l\downarrow},
\end{equation}
and the interaction terms
\begin{eqnarray}\label{SH1}
\nonumber
\hat{H}_{1} & \equiv & \hat{H}_{pd} + \hat{H}_{pp}\\
& = & -\sum_{\langle jl\rangle,\sigma}\left(V_{jl}\hat{d}^{\dag}_{j\sigma}\hat{p}_{l\sigma} + \text{h.c.}\right)
-\sum_{\langle ll'\rangle,\sigma}\left(V_{ll'}\hat{p}^{\dag}_{l\sigma}\hat{p}_{l'\sigma} + \text{h.c.}\right).
\end{eqnarray}
In the above, the summation of $j$'s runs over the Cu ($d$-), while $l$'s over the O ($p$-) sites, and $V_{jl}$, $V_{ll'}$ are between nearest neighbors only. We take $t_{pd}, t_{pp} > 0$ (but the sign can be subtle, to be addressed later in this Appendix). The sign alternations on the matrix elements are determined by relative bonding symmetry as shown in Fig.~\ref{FigS1},
\begin{eqnarray}\label{SVjl}
V_{jl}
& = &  t_{pd}\,[-\vec{r}_{jl}\cdot(\vec{i} - \vec{j})\,(2/a)],\\
\label{SVll'}
V_{ll'} & = & t_{pp}\exp[i\vec{r}_{ll'}\cdot(\vec{i}+\vec{j})\,(\pi/a)],
\end{eqnarray}
where $\vec{r}_{jl}\equiv \vec{r}_{j}-\vec{r}_{l}$, $\vec{r}_{ll'}\equiv \vec{r}_{l}-\vec{r}_{l'}$, and the boldface $\vec{i}, \vec{j}$ refer to the unit vector on the $x$-, $y$- axes with $a$ being the lattice constant of $d$-sites. We shall take all distances in unit of $a$ and wave vectors in unit of $1/a$ then drop $a$ from subsequent expressions unless an explicit display helps certain clarification. We will also use exclusively index $j$ to enumerate the Cu and $l$ the O sites, which helps distinct the two sets of lattices. Finally, $\alpha, \beta, \sigma$ are reserved for spin indices, except the boldface $\bvec{\sigma}$ is reserved for the vector of three Pauli matrices.

At half-filling there is one hole per unit cell. It sits on the Cu site, making the ion nominally Cu$^{2+}$ and referred to as the $d$-spin hereafter. There are virtual exchanges leading to effective AF coupling between neighboring $d$-spins. These are from 4$^{\rm{th}}$-order perturbation of $\hat{H}_{pd}$ in Eq.~(\ref{SH1}). The processes engage the intermediate doubly occupied Cu$^{3+}$ or O$^{0-}$ states. Take two Cu$^{2+}$'s paired in a spin-singlet state,
$(\uparrow\downarrow-\downarrow\uparrow)/\sqrt{2}$, the perturbation process then involves the following virtual paths: i) A hole migrates from a Cu site on to a nearby O site, then on to the Cu beyond it, creating double occupancy in the course before it reverses. There are 8 counts of distinct paths.  ii) Two holes migrate on to the shared middle O site (again doubly occupied) then reverses. There are 16 counts in this class of paths. Note that a different spin can return to the first site in a reverse trip, resulting in spin flip. Each flip is accompanied by a change of fermion orders and introduces a sign change.  They add up in spin-singlet but would ensure mutual cancellation in spin-triplet pairing. Divided by a normalization factor of 2, the entire procedure leads to a well-known AF Hamiltonian,
\begin{equation}\label{SHS}
  \hat{H}_{S} = J\sum_{\langle jj'\rangle}\left(\hat{\vec{S}}_{j}\cdot\hat{\vec{S}}_{j'}-\frac{\hat{n}^{\text{d}}_{j}\,\hat{n}^{\text{d}}_{j'}}{4}\right), \;\;\;\hat{\vec{S}}_{j}\equiv \frac{1}{2}\sum_{\alpha,\beta}\hat{d}^{\dag}_{j\alpha}\bvec{\sigma}_{\alpha,\beta}\hat{d}_{j\beta},
\end{equation}
where $\hat{n}^{\text{d}}_{j}=\sum_{\sigma}\hat{n}^{\text{d}}_{j\sigma}$, $\langle jj'\rangle$ runs over nearest neighbor $d$-$d$ pairs, and
\begin{equation}\label{SHJ}
J = \frac{4\,t_{pd}^{4}}{\varepsilon_{p}^{2}U_{d}} +  \frac{8\,t_{pd}^{4}}{\varepsilon_{p}^{2}(2\varepsilon_{p} + U_{p})}\sim 0.15\text{ eV}.
\end{equation}

Away from the half-filling, a doped hole favors O$^{1-}$ by virtue of Coulomb repulsion, referred to as $p$-hole from now on. It can travel across the lattice with the direct tunneling $t_{pp}$ in Eq.~(\ref{SH1}). In the small doing regime where the on-site Coulomb term for the $p$-band is ignored, the rest can be diagonal in the reciprocal space of $\vec{k}$'s. Combining the 2$^{\text{nd}}$ terms in Eqs.~(\ref{SH0}) and (\ref{SH1}) yields
\begin{equation}\label{SHP}
  \hat{H}_{P} = \sum_{\vec{k}\in \text{BZ}_{p},\sigma}[\varepsilon_{p}+\varepsilon(\vec{k})]\hat{p}^{\dag}_{\vec{k}\sigma}\hat{p}_{\vec{k}\sigma},
\end{equation}
where
\begin{equation}\label{SBloch0}
\hat{p}_{\vec{k}\sigma} =\frac{1}{\sqrt{2N}}\sum_{l}\hat{p}_{l\sigma}\exp[-i\vec{k}\cdot\vec{r}_{l}],
\end{equation}
and the dispersion from the hopping term is
\begin{eqnarray}\label{SEP}
\nonumber
  \varepsilon(\vec{k}) & = & -2\,t_{pp}\left\{\cos\left[\frac{(k_{x}-k_{y})}{2}\right] - \cos\left[\frac{(k_{x}+k_{y})}{2}\right] \right\} \\
  & = & -4\,t_{pp}\left[\sin(k_{x}/2)\sin(k_{y}/2)\right].
\end{eqnarray}
BZ$_{p}$ in Eq.~(\ref{SHP}) is the 1$^{\rm{st}}$ Brillouin zone for the sub lattice of $O^{2-}$, a $(\pi/4)$ rotation on a square lattice of length $2\pi\sqrt{2}$. We can also specify BZ$'_{p}$, a $\vec{k}_{p} = (\pi, \pi)$ translation of BZ$_{p}$ on which $\vec{k}_{p}$ sits on the bottom of the $p$-band. Now BZ$'_{p}$ is twice as large as BZ$_{d}$ (1$^{\rm{st}}$ Brillouin zone for the full or Cu$^{2+}$ lattice), which therefore yields two sub bands with $\varepsilon(\vec{k})  \lessgtr 0$ once $\vec{k}$'s that are outside BZ$_{d}$ are brought back to BZ$_{d}$ by reciprocal lattice translation. More details can be found in Fig.~\ref{FigS5} later in Appendix \ref{SRA}.

The interaction of a $p$-hole with a nearby $d$-spin may be described as, from 2$^{\text{th}}$ order perturbation of $\hat{H}_{pd}$ in Eq.~(\ref{SH1}),
\begin{equation}\label{SHS1}
   \hat{H}_{I} = J_{I}\sum_{\langle jl\rangle}\left(\hat{\vec{S}}_{j}\cdot\hat{\vec{s}}_{l}-\frac{\hat{n}^{\text{d}}_{j}\,\hat{n}^{\text{p}}_{l}}{4}\right), \;\;\;\hat{\vec{s}}_{l}\equiv \frac{1}{2}\sum_{\alpha,\beta}\hat{p}^{\dag}_{l\alpha}\bvec{\sigma}_{\alpha,\beta}\hat{p}_{l\beta},\;\;\;
   \hat{n}_{l}=\sum_{\sigma}\hat{n}^{\text{p}}_{l\sigma},
 \end{equation}
where $\hat{n}^{\text{p}}_{l}=\sum_{\sigma}\hat{n}^{\text{p}}_{l\sigma}$, the lower case $\hat{\vec{s}}_{l}$ is for the spin of a $p$-hole at $l^{\text{th}}$ site,  $\langle jl\rangle$ runs over nearest neighbor $p$-$d$ pairs, and
\begin{equation}\label{SHJ1}
J_{I} = \frac{2\,t_{pd}^{2}}{U_{d}-\varepsilon_{p}} +  \frac{2\,t_{pd}^{2}}{(\varepsilon_{p} + U_{p})}\sim 0.6\text{ eV}.
\end{equation}

Putting all terms together we would arrive at a tentative Hamiltonian
\begin{equation}\label{SHT}
  \hat{H} = \hat{H}_{S} + \hat{H}_{P} + \hat{H}_{I},
\end{equation}
which characterizes the electronic properties of the cuprate plane. However, as $J_{I}\gg J$ and is comparable to $t_{pp}$, we by no means can automatically regard $\hat{H}_{I}$ as perturbation to the other two parts. In what follows, we will try to resolve this dilemma via a re-branching of the $p$-band in accordance with the strength of interaction with the $d$-spins.

\subsection{Singlet and Triplet Bonding Branches}

We aim to separate the $p$-band into sub bands according  to their coupling to the $d$-spins. There exists strong binding of a spin-singlet pair between a $d$-spin and a $p$-hole whose state is a superposition of the 4 surrounding states. Specifically the $p$-state is an in-phase rearrangement such that each constituent is in bonding with the $d_{x^{2}-y^{2}}$ symmetry of the central spin. As a result, all transition matrix elements between them take a positive and uniform value of $t_{pd}$.  It leads to binding energy roughly 4 times lower than that offered by Eqs.~(\ref{SHS1}) and (\ref{SHJ1}). Though after taking into account the realistic kinetic energy of the symmetrized $p$-state, the magnitude is still firmly above the bottom of the $p$-band [cf. Eqs.~(\ref{SHJ1}) and (\ref{SEP})]. Then there is an orthogonal alternative to the \textcolor{blue}{symmetric} ``(s)'' arrangement, called the \textcolor{blue}{anti-symmetric} ``(a)'' branch. A $p^{\text{(a)}}$-hole prefers triplet alignment with the $d$-spins and the binding is much weaker than that of the singlet one.  It may offer wave packets that travel freely in the RVB background, hence constitutes the ``carrier'' branch which dictates the transport properties.

The singlet-binding concept was first proposed and its nature of ``quantum coherence'' was heavily emphasized by Zhang \& Rice (ZR) \cite{PhysRevB.37.3759} in their derivation of $t$-$J$ model based on the three-orbital Hubbard model. The coherence involves in-phase addition of exchange paths of non-double occupancy, shifting the two holes around in a compartment of 5 sites. Our analysis below reproduces their binding energy calculation. But it does not validate the $t$-$J$ model in the presence of $t_{pp}$, as their original derivation left out the crucial itinerant branch \cite{PhysRevB.37.3759}.

Following the outlined strategy, it is more appropriate to re-mix the $p$-band into two branches as
\begin{equation}\label{SPs}
\hat{p}^{\text{(s)}}_{j\sigma} =\frac{1}{2}\sum_{l}(V_{jl}/t_{pd})\delta_{\langle jl\rangle}\,\hat{p}_{l\sigma},\;\;
\hat{p}^{\text{(a)}}_{j\sigma} =\frac{1}{2}\sum_{l}\delta_{\langle jl\rangle}\,\hat{p}_{l\sigma},
\end{equation}
where $\delta_{\langle jl\rangle}  = 1$ for nearest neighbor pairs of $\langle jl\rangle$ and zero otherwise.  All states in $\hat{p}^{\text{(s)}}_{j\sigma}$ are  bonding pairs with the central $d$-spin as mentioned. The $p^{\text{(a)}}$-branch, on the other hand, leaves it the natural way (but we will discuss other choices later on). The spin-singlet pairing refers to
\begin{equation}\label{Sh1}
\hat{h}^{\text{(s,a)}\dag}_{j} \equiv [\hat{d}^{\dag}_{j\uparrow}\hat{p}^{\text{(s,a)\dag}}_{j\downarrow}-
\hat{d}^{\text{(s,a)}\dag}_{j\downarrow}\hat{p}^{\text{(s,a)}\dag}_{j\uparrow}]/\sqrt{2},\;\;\; |h^{\text{(s,a)}}_{j}\rangle = \hat{h}^{\text{(s,a)}\dag}_{j}|0\rangle.
\end{equation}
We will next calculate the binding energy to 2$^{\text{th}}$ order of $\hat{H}_{pd}$ from Eq.~(\ref{SH1}) under $\hat{H}_{0}$ of Eq.~(\ref{SH1}), which amounts to evaluate the matrix element of an effective Hamiltonian
\begin{eqnarray}\label{SHeff}
\hat{H}_{2} = \hat{H}_{pd}\,[\varepsilon_{p} - \hat{H}_{0}]^{-1}\,\hat{H}_{pd},
\end{eqnarray}
where the subscript ``2'' denotes the order of perturbation.

In order to make comparison with the work of ZR \cite{PhysRevB.37.3759}, we need to clarify on the reference point in our calculation. We will compute, under the same $t_{pd}$ \textcolor{blue}{but absence of other particles}, the energy difference of a nearest-neighbor pair of $d$-$p$ holes to a pair far apart, whereas ZR's work includes self-energy and their binding energy is relative to setting $\hat{H}_{pd} = 0$.

A self-energy arises when a hole hops under $\hat{H}_{pd}$ to a nearby site and returns. One such loop contributes an energy $-\,K = -\,t_{pd}^{2}/\varepsilon_{p}$ for a $d$-hole, but $+\,K$ for a $p$-hole. The ``+'' sign on the latter is due to that the starting $p$-state has higher energy than the intermediate $d$-state. Hence a $d$-hole with empty $p$-sites around has a self-energy $-4\,K$, while the same is $+2\,K$ for a stand alone $p$-hole. The total of a pair far apart is $-2\,K$. Now when the two move close we need to exclude paths that cross each other, which then results in the same self-energy. In the subsequent calculation we will ignore $d$-sites on the opposite end of the $p$-sites so that the correct self-energy to subtract is $E_{\text{self}} = -3\,t_{pd}^{2}/\varepsilon_{p}$, identical to 3 counts of making the central $d$-hole an unconnected round-trip.

For sake of transparency, we ignore for the moment the subscript $j$ and denote the 4 $p$-state creation operators by $\hat{p}^{\dag}_{\pm x\sigma}$ and $\hat{p}^{\dag}_{\pm y\sigma}$. The new subscripts indicate respectively their locations in Fig.~\ref{FigS1}. The singlet pairing state can be explicitly written down as
\begin{equation}\label{SPse}
\hat{p}_{\sigma}^{\text{(s)}\dag}  = [\hat{p}^{\dag}_{x\sigma} + \hat{p}^{\dag}_{y\sigma} + \hat{p}^{\dag}_{-x\sigma} + \hat{p}^{\dag}_{-y\sigma}]/2,
\end{equation}
\begin{equation}
\label{SHse}
\hat{h}^{\text{(s)}\dag}  = [\hat{d}^{\dag}_{\uparrow}\,\hat{p}_{\downarrow}^{\text{(s)}\dag} -
\hat{d}^{\dag}_{\downarrow}\,\hat{p}_{\uparrow}^{\text{(s)}\dag}]/\sqrt{2}.
\end{equation}
With the phases properly adjusted on the $p$-states, $\hat{H}_{pd}$ reduces to
\begin{equation}\label{SHpde}
\hat{H}_{pd}  = -t_{pd}\sum_{\sigma}\left\{\hat{d}^{\dag}_{\sigma}\,[\hat{p}_{x\sigma} + \hat{p}_{y\sigma} + \hat{p}_{-x\sigma} + \hat{p}_{-y\sigma}] + \text{h.c.}\right\}. \end{equation}
We are left to evaluate $\langle 0|\hat{h}^{\text{(s)}}\,\hat{H}_{2}\, \hat{h}^{\text{(s)}\dag}|0\rangle$ with $\hat{H}_{2}$ given by Eq.~(\ref{SHeff}).

The state $\hat{h}^{\text{(s)}\dag}|0\rangle$ contains 8 terms and there is an overall normalization factor of 8 to divided. \textcolor{blue}{We can simply pick one term from Eq.~(\ref{SHse}) for the computation}. Note that an exchange of fermion operators helps cancel the ``-'' sign in the spin-singlet pairing. To illustrate the point, take for instance an initial state $|i\rangle = \hat{d}_{\uparrow}^{\dag}\hat{p}^{\text{(a)}\dag}_{x\downarrow}|0\rangle$ and a final state $|f\rangle = - \hat{d}_{\downarrow}^{\dag}\hat{p}^{\text{(a)}\dag}_{y\uparrow}|0\rangle$ from Eq.~(\ref{SHse}). One of the terms in $\hat{H}_{2}|i\rangle$, which arises from taking the $d$-hole to the $p_{y}$-site then the $p_{x}$-hole back to the $d$-site, lands on $|f'\rangle = -(t^{2}_{pd}/\varepsilon_{p})\,\hat{p}^{\text{(a)}\dag}_{y\uparrow}\hat{d}_{\downarrow}^{\dag}|0\rangle \equiv -(t^{2}_{pd}/\varepsilon_{p})\,|f\rangle$ upon a fermion exchange. Hence the virtual path contributes $-(t^{2}_{pd}/\varepsilon_{p})$. \textcolor{blue}{The same algebra applies whenever there is an exchange on particles' order}.

Computation of the binding energy involves finding the virtual paths connecting the initial to one of the final states under two hops. For a given path, the contribution is $t_{pd}^{2}$ divided by a denominator which measures the energy difference between the intermediate and the initial states, cf. Eq.~(\ref{SHeff}).  Below is a complete list of connected paths. i) Virtual paths with no double occupancy in which the central $d$-hole moves to an empty $p$-site, then the initial $p$-hole moves in. It connects to one of the available final states. There are 3 empty sites hence it contributes $-3\,t^{2}_{pd}/\varepsilon_{p}$ to the binding energy. ii) The initial $p$-hole moves to the $d$-site (double occupancy of $d$-site), then either particle can move out to a $p$-site. There are 8 counts of paths hence they contribute another $-8\,t^{2}_{pd}/(U_{d}-\varepsilon_{p})$. iii) The $d$-hole moves to the initial $p$-site (double occupancy of $p$-site), then one of them returns. There are 2 counts which lead to $-2\,t^{2}_{pd}/(\varepsilon_{p} + U_{p})$. Putting them together we get
\begin{eqnarray}\label{Sh3}
J^{\text{(s)}}_{\uparrow\downarrow} & \equiv & \left[\frac{3\,t^{2}_{pd}}{\varepsilon_{p}} +
\frac{8\,t_{pd}^{2}}{U_{d}-\varepsilon_{p}} +  \frac{2\,t_{pd}^{2}}{(\varepsilon_{p} + U_{p})}\right],
\end{eqnarray}
\begin{eqnarray}
\label{Sh3_0}
\langle h^{\text{(s)}}|\hat{H}_{2}|h^{\text{(s)}}\rangle & = & -J^{\text{(s)}}_{\uparrow\downarrow} + E_{\text{self}}.
\end{eqnarray}

We would like to stress that the result agrees with that of ZR \cite{PhysRevB.37.3759} upon setting $U_{p} = 0$. Here it includes effects of finite $U_{p}$ and identities the contribution from self-energy which ought to be subtracted.  $J^{\text{(s)}}_{\uparrow\downarrow}$ evaluates to $2.4$ eV $\approx 4J_{I}$, i.e. 4 times larger than that of individual binding seen in Eq.~(\ref{SHJ1}). On the other hand, the hopping terms $\hat{H}_{pp}$ from Eq.`(\ref{SH1}) between the constituents of the $p^{\text{(s)}}$-particle contribute $2t_{pp}$. The combined energy $-4J_{I} + 2t_{pp} \approx  -1.4$ eV is well above $-4t_{pp}\approx -2.0 $ eV, the bottom of the $p$-band. We will return to this point after evaluating other pairing scenarios.

We now look at the spin-triplet pairing case. Let us start with the simplest state $\hat{d}^{\dag}_{\uparrow}\hat{p}^{\text{(s)\dag}}_{\uparrow}|0\rangle$. Again picks an arbitrary term to start with. We have the same 3 occurrences as in the scenario i) above. But each contributes a positive energy after fermion exchange, which cancels out the self-energy. The scenarios ii) and iii) are forbidden.  We have thus recovered the ZR's result again. For the triplet state with mixed spins, $(\uparrow\downarrow+\downarrow\uparrow)$, the contributions in the last two scenarios can be broken down into with or without fermion exchange. Then the two parts cancel each other as the exchange induces a sign change. Excluding the self-energy, the spin-triplet pairing actually gains a \textcolor{blue}{repulsive} energy $J^{\text{(s)}}_{\uparrow\uparrow} =3\,t^{2}_{pd}/\varepsilon_{p}$.

We next turn to the spin-singlet pairing of $d$-spin with $p^{\text{(a)}}$-state of Eq.~(\ref{SPs}), rewritten as
\begin{equation}\label{SPae}
\hat{p}_{\sigma}^{\text{(a)}\dag}  = [\hat{p}^{\dag}_{x\sigma} - \hat{p}^{\dag}_{y\sigma} - \hat{p}^{\dag}_{-x\sigma} + \hat{p}^{\dag}_{-y\sigma}]/2.
\end{equation}
Note that there is an equal number of terms with opposite signs. Such a property brings up some difference  to the scenario i) above. Let us pick a positive term to start with, then 2 out of the 3 paths land on a negative final state. Therefore the 3 counts of paths result in a repulsive $+\,t^{2}_{pd}/\varepsilon_{p}$ to the binding energy. In the scenario ii), there are equal number of opposite signs when a hole moves out of the $d$-site, hence contributing a net zero. There is no difference to the scenarios iii) above. Putting these together we get a binding energy $(-J^{\text{(a)}}_{\uparrow\downarrow} + E_{\text{self}})$ with
\begin{equation}\label{Sh4}
J^{\text{(a)}}_{\uparrow\downarrow} = \left[-\,t^{2}_{pd}/\varepsilon_{p} +
2\,t_{pd}^{2}/(\varepsilon_{p} + U_{p})\right].
\end{equation}

Finally, following the argument as in the $p^{\text{(s)}}$ case, the spin-triplet pairing of $d$- and $p^{\text{(a)}}$-holes has actually a binding energy $(-J^{\text{(a)}}_{\uparrow\uparrow} + E_{\text{self}})$ with $J^{\text{(a)}}_{\uparrow\uparrow} = t^{2}_{pd}/\varepsilon_{p}$.  The above agrees once more with the ZR's result ($-4\,t_{pd}^{2}/\varepsilon_{p}$) in the limit of $U_{p}=0$. The spin-dependent part of Hamiltonian [cf. Eq.~(\ref{SHS11})] has the ferromagnetic coupling strength $J^{\text{(a)}}_{\uparrow\uparrow}-J^{\text{(a)}}_{\uparrow\downarrow}\approx 0.4$ eV, which is $\geq 2J$ but $\ll 4J_{I}$. The resulting energy for a triplet bond $\sim 0.1$ eV is small compared to that of the 4 shared bonds per spin, $\sim 1.3 J \approx 0.2$ eV \cite{CHEN1993373,PhysRevB.53.289},  which the $d$-spin would lose from the RVB background. Hence the $p^{\text{(a)}}$-branch can be regarded as interacting with but non-bonding to the $d$-spins. It may prefer to stay clustered, i.e. form wave packets to share the cost of bond breaking.

The Hamiltonian for binding of $p^{\text{(s,a)}}$-holes to the on-site $d$-spins then takes the similar form as Eq.~(\ref{SHS1}),
\begin{equation}\label{SHS11}
   \hat{H}^{\text{(s,a)}}_{I} = \sum_{j}\left\{J^{\text{(s,a)}}_{\uparrow\downarrow}\left[\hat{\vec{S}}_{j}\cdot\hat{\vec{s}}^{\text{(s,a)}}_{j}-\frac{1}{4}\hat{n}^{\text{d}}_{j}\,\hat{n}^{\text{(s,a)}}_{j}\right]
   \pm J^{\text{(s,a)}}_{\uparrow\uparrow}\left[\hat{\vec{S}}_{j}\cdot\hat{\vec{s}}^{\text{(s,a)}}_{j}+\frac{3}{4}\hat{n}^{\text{d}}_{j}\,\hat{n}^{\text{(s,a)}}_{j}\right]
    \right\},
\end{equation}
where $\pm$ refers to the (s)/(a)-branch with
\begin{equation}\label{SHS12}
\hat{\vec{s}}^{\text{(s,a)}}_{j}\equiv \frac{1}{2}\sum_{\alpha,\beta}\hat{p}^{\text{(s,a)}\dag}_{j\alpha}\bvec{\sigma}_{\alpha,\beta}\hat{p}^{^{\text{(s,a)}}}_{j\beta},\;\;\;
    \hat{n}^{\text{(s,a)}}_{j}=\sum_{\sigma}\hat{p}^{\text{(s,a)}\dag}_{j\sigma}\hat{p}^{\text{(s,a)}}_{j\sigma}.
 \end{equation}
For the particle-number term $\hat{n}^{\text{d}}_{j}\,\hat{n}^{\text{(s)}}_{j}$, the coefficient is  $(3J^{\text{(s)}}_{\uparrow\uparrow}/4 - J^{\text{(s)}}_{\uparrow\downarrow}/4) \approx $ 0.15 eV, whereas for $\hat{n}^{\text{d}}_{j}\,\hat{n}^{\text{(a)}}_{j}$ it is $-(J^{\text{(a)}}_{\uparrow\downarrow}/4+3J^{\text{(a)}}_{\uparrow\uparrow}/4) \approx -0.25$ eV. Clearly if not considering the spin polarization, the RVB background gives preference to the $p^{\text{(a)}}$-branch with an energy advantage of $\sim 0.4$ eV.

Once the bonding state is set, the choice of the non-bonding state is not unique. The key point is that 2 out of the 4 $p$-states change signs, which can be done by 3 distinct ways, representing 3 mutually orthogonal states that are also orthogonal to the $p^{\text{(s)}}$-state (at the local site). Evidently, the above consideration on $p^{\text{(a)}}$ pairing applies to any of them. Furthermore, it also holds for any linear combination of the three as mixed matrix elements between them all vanish due to the presence of the opposite signs (it takes some effects to verify). A mirror reflection of the $p^{\text{(a)}}$-state on the $x$-axis (same on a $\pi/2$-rotation), denoted by $p^{\text{(b)}}$-state, gives
\begin{equation}\label{SPbe}
\hat{p}_{\sigma}^{\text{(b)}\dag}  = [\hat{p}^{\dag}_{x\sigma} + \hat{p}^{\dag}_{y\sigma} - \hat{p}^{\dag}_{-x\sigma} - \hat{p}^{\dag}_{-y\sigma}]/2.
\end{equation}
A third option, denoted by $p^{\text{(c)}}$-state, has the negative sign on one of the axes
\begin{equation}\label{SPce}
\hat{p}_{\sigma}^{\text{(c)}\dag}  = [\hat{p}^{\dag}_{x\sigma} - \hat{p}^{\dag}_{y\sigma} + \hat{p}^{\dag}_{-x\sigma} - \hat{p}^{\dag}_{-y\sigma}]/2,
\end{equation}
and is invariant under the reflection. In terms of the original basis used in Eq.~(\ref{SPs}), they are
\begin{equation}\label{SPs1}
\hat{p}^{\text{(b)}}_{j\sigma} =\frac{1}{2}\sum_{l}e^{2\pi i(\vec{r}_{lj}\cdot\vec{j})}\delta_{\langle jl\rangle}\,\hat{p}_{l\sigma},\;\;
\hat{p}^{\text{(c)}}_{j\sigma} =\frac{1}{2}\sum_{l}[2\vec{r}_{lj}\cdot(\vec{i}+\vec{j})]\delta_{\langle jl\rangle}\,\hat{p}_{l\sigma}.
\end{equation}
Namely, the $\hat{p}_{l}$'s take a ``-'' sign on the $\pm y$ axes for the ${p}^{\text{(b)}}$- and similarly  for the ${p}^{\text{(c)}}$-branch on the $-x$ or $-y$ sites. In the $\vec{k}$-space, the dispersion of $p^{\text{(c)}}$ and $p^{\text{(b)}}$ is $\pi/2$-rotation of the $p^{\text{(s)}}$'s and the $p^{\text{(a)}}$'s respectively, cf. Eqs.~(\ref{SHS12}) and (\ref{SBloch2}).

\subsection{Dispersion of the Sub-branches of $p$-band}

The rearranged local states, however, have nonzero nearest neighbor overlap among themselves. Let $|p^{\text{(s,a)}}_{j\sigma}\rangle \equiv \hat{p}^{\text{(s,a)\dag}}_{j\sigma}|0\rangle$ [likewise for $|p^{\text{(s,a)}}_{\vec{k}\sigma}\rangle$ in the $\vec{k}$-space], we have
\begin{equation}\label{SHS12}
   \langle p^{\text{(s,a)}}_{j\sigma}|p^{\text{(s,a)}}_{j'\sigma'}\rangle = \delta_{\sigma\sigma'}\,\left[\delta_{jj'} \mp \frac{1}{4}\delta_{\langle jj'\rangle}\right],
 \end{equation}
\begin{eqnarray}\label{SHS12_1}
   \langle p^{\text{(a)}}_{j\sigma}|p^{\text{(s)}}_{j'\sigma'}\rangle
   & = & \frac{1}{4}[\delta_{\sigma\sigma'}\delta_{\langle jj'\rangle}]\,[\vec{r}_{jj'}\cdot(\vec{i} - \vec{j})].
 \end{eqnarray}
Here $\mp$ again  refers to the (s)/(a)-state and $\delta_{\langle jj'\rangle} = 1$ for nearest neighbor pairs and $0$ otherwise. They lead to the $\vec{k}$-space Bloch-state operators
\begin{equation}\label{SBloch1}
\hat{p}^{\text{(s,a)}}_{\vec{k}\sigma} =\frac{1}{\sqrt{NN^{\text{(s,a)}}_{\vec{k}}}}\sum_{j}\hat{p}^{\text{(s,a)}}_{j\sigma}\exp[-i\vec{k}\cdot\vec{r}_{j}],
\end{equation}
with the crystal size $N$ and the extra normalization factors
\begin{equation}\label{SBloch2}
N^{\text{(s,a)}}_{\vec{k}} = 1 \mp \frac{[\cos k_{x} + \cos k_{y}]}{2}.
\end{equation}
Note that there is overlap between the Bloch states from different branches,
\begin{eqnarray}\label{SBloch3}
\nonumber
 \langle p^{\text{(a)}}_{\vec{k}\sigma}|p^{\text{(s)}}_{\vec{k}'\sigma'}\rangle & = &
 \delta_{\vec{k}\vec{k}'}\delta_{\sigma\sigma'}\times\lambda_{\vec{k}}, \\
 \lambda_{\vec{k}} & = & \frac{i}{2}(\sin k_{y} - \sin k_{x})/\sqrt{N^{\text{(a)}}_{\vec{k}}N^{\text{(s)}}_{\vec{k}}},
\end{eqnarray}
and no-vanishing matrix element of $\hat{H}_{P}$ between the two branches,
\begin{eqnarray}\label{SEP3}
\nonumber
 \langle p^{\text{(a)}}_{\vec{k}\sigma}|\hat{H}_{P}|p^{\text{(s)}}_{\vec{k}'\sigma'}\rangle & = & \delta_{\vec{k}\vec{k}'}\delta_{\sigma\sigma'}\times \gamma_{\vec{k}},\\
 \gamma_{\vec{k}} & = & i\,t_{pp}\,\left[
 (\sin k_{y} - \sin k_{x}) - \sin (k_{y}- k_{x})
 \right]/ \sqrt{N^{\text{(a)}}_{\vec{k}}N^{\text{(s)}}_{\vec{k}}}.
\end{eqnarray}

The overlap vanishes on the diagonal $(1,1)$ line, along with the off-diagonal elements of $\hat{H}_{P}$, which results in a weakly overlapped regime between the two branches on two sides of the diagonal line. The orthogonality follows by simple symmetry consideration as follows. The $p^{\text{(a)}}$-states in real space show two lines of along the $(1,1)$ direction if we look at the strip formed by squares of 4 $p$-sites centering at a $d$-site along the same direction. The states on the upper line are consistently negative  [cf. Eq.~(\ref{SPae})] compared to the same for $p^{\text{(s)}}$. This makes the two sets orthogonal in $\vec{k}$-space for $k_{x} = k_{y}$. By the same argument, $p^{\text{(s)}}_{\vec{k}\sigma}$ and $p^{\text{(b)}}_{\vec{k}\sigma}$ are orthogonal in the $(1,-1)$ direction, while for $p^{\text{(c)}}_{\vec{k}\sigma}$ it is on the two axes.

The question of overlap can be further explored from a different perspective. Returning to Eqs.~(\ref{SHP})-(\ref{SEP}) where $\hat{H}_{P}$ is diagonal, there are two states for each $\vec{k}$ within the BZ$_{d}$ from respectively an upper and a lower sub-branch. In the current context, a special $p^{\text{(s)}}_{\vec{k}\sigma}$-state is identified for singlet bonding with the $d$-spins. The state orthogonal to it becomes the non-bonding (or triplet-bonding) branch. But there are always  off-diagonal matrix elements of $\hat{H}_{P}$ between the two states. Except on special lines, $(1, 1)$, $(1, -1)$, and the two $x$-, $y$- axes, $\hat{H}_{P}$ turns diagonal. In these cases, the non-bonding branch reduces to the branch formed by $p^{\text{(a)}}$-, $p^{\text{(b)}}$-, and $p^{\text{(c)}}$-holes respectively. In particular, $p^{\text{(a+b)}}$-branch is of great importance as they share the band minimal on the same regions.

In terms of $p^{\text{(s)}}$-states, the Hamiltonian $\hat{H}_{P}$ in Eq.~(\ref{SHP}) now has elements up to next nearest neighbors. The dispersion for the branch can be readily obtained as [replacing $\varepsilon(\vec{k})$ in Eq.~(\ref{SHP})],
\begin{eqnarray}\label{SEP1}
  \varepsilon^{\text{(s)}}_{\vec{k}}  =  & 2\,t_{pp}  +  t_{pp} & \left[-(\cos k_{x}+\cos k_{y}) + 2\,\cos (k_{x})\cos (k_{y})\right]/N^{\text{(s)}}_{\vec{k}}.
\end{eqnarray}
This is the new ``upper'' branch since $\varepsilon^{\text{(s)}}_{\vec{k}}\geq 0$.
For the $p^{\text{(a)}}$-branch, only the next nearest neighbor hopping contributes.  Hence
\begin{eqnarray}\label{SEP2}
  \varepsilon^{\text{(a)}}_{\vec{k}} & = & -2\,t_{pp}\,\left[\sin (k_{x})\sin (k_{y})\right]/N^{\text{(a)}}_{\vec{k}},
\end{eqnarray}
which defines an even function but odd under $\pi/2$ rotation.

\begin{figure}[!ht]
\addtocounter {figure1} {1}
\centering
\begin{tabular}{cc}
(a)Landscape of $\varepsilon^{\text{(s)}}_{\vec{k}}/t_{pp}$ & (b) $\min[\pm\varepsilon^{\text{(a)}}_{\vec{k}}]/t_{pp}$ \\
\includegraphics[width=0.45\textwidth]{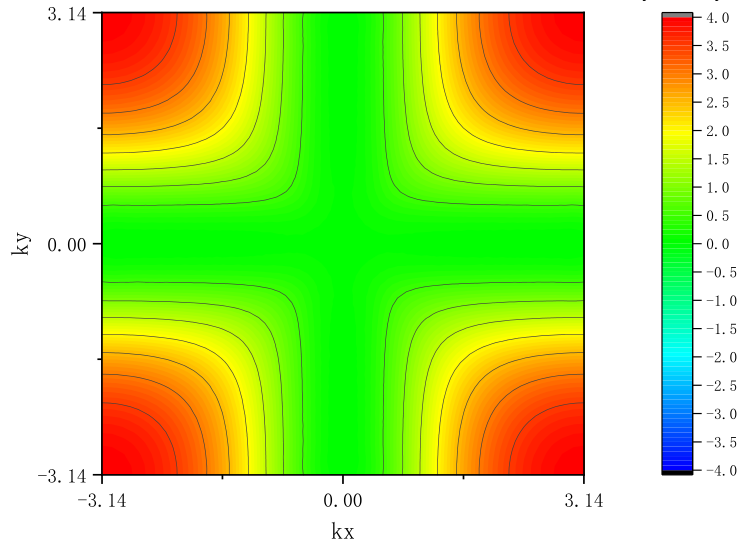} & \includegraphics[width=0.45\textwidth]{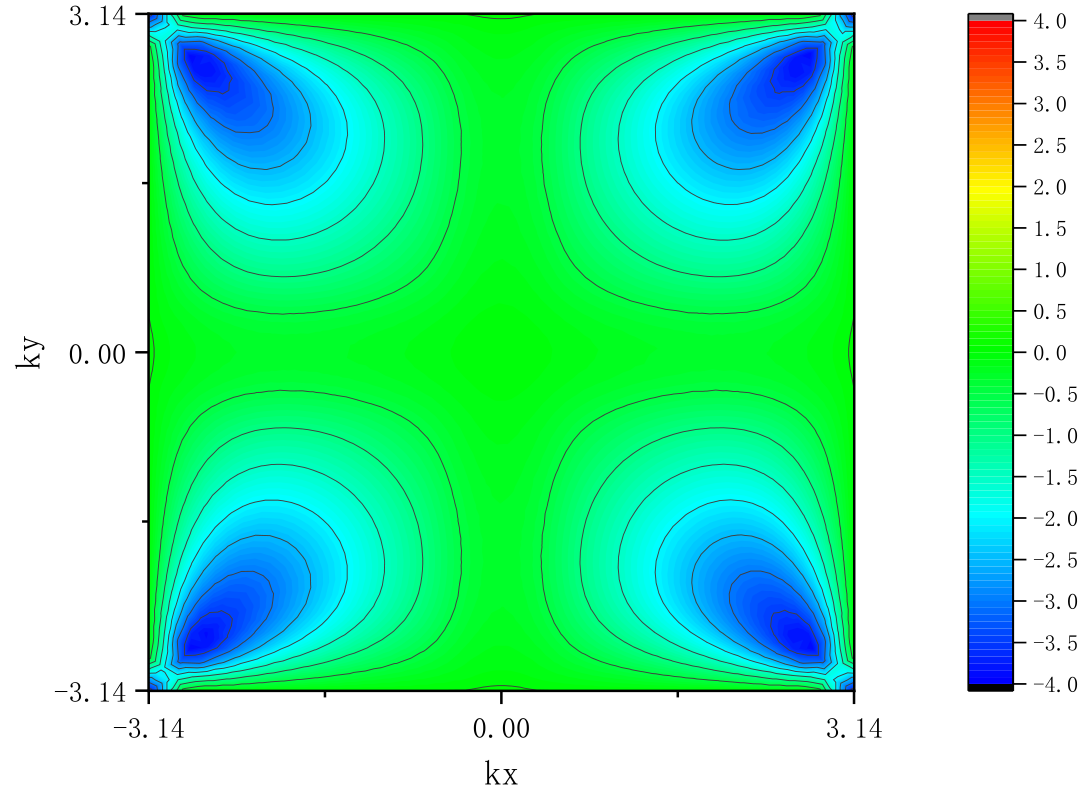}
\end{tabular}
\protect\caption{The landscape of the symmetric (upper branch) and the symmetrized anti-symmetric (lower branch) dispersion in the 1$^{\rm{st}}$ Brillouin zone.}
\label{FigS2}
\end{figure}

The oddness of $\varepsilon^{\text{(a)}}_{\vec{k}}$ under a $\pi/2$-rotation is an apparent artifact of our choice of the non-bonding branch (states) for the analysis.
In fact we can also choose the $p^{\text{(b)}}$-state, which is  orthogonal to the current one, and the $p^{\text{(s)}}$-state unchanged. The same procedure now leads to a special direction on the $(1,-1)$ line as discussed earlier. The new choice is simply a $\pi/2$-rotation of the first. We can therefor take symmetrized ${\varepsilon}^{\text{(a+b)}}_{\vec{k}} = \min[\pm\varepsilon^{\text{(a)}}_{\vec{k}}]\leq 0$ as the dispersion which restores the rotation symmetry in the $\vec{k}$-space.  The result is a new ``lower '' ${p}^{\text{(a+b)}}$-branch and Fig.~\ref{FigS2} plots the dispersion of the two branches.

\subsection{Broken Symmetry with $s$-orbital Hybrid}

The artifact of asymmetry can turn into observable symmetry breakdown when the itinerant $p$-holes have to cope with the symmetry of the $d$-state wavefunction, i.e. the relative bonding between the $p$- and $d$- orbitals. Take a close look at Fig.~\ref{FigS1} for the fundamental block upon which the tight-biding model is built. It reveals a mirror symmetry on the $(1, -1)$ line with an eigenvalue $-1$. The symmetry here refers to the relative bonding arrangement of $+/-$, $+/+$ and $-/-$ pair-ups. No such symmetry is present on the $(1, 1)$ line. This seemly dissymmetry is due to intrinsic topology of the electronic configuration. It can lead to the novel symmetry breakdown seen below.

Bonding and anti-bonding can affect the tunneling matrix element $t_{pp}$. When a hole moves across an anti-bonding pair of wave functions it will experience a node in between, resulting in reduced magnitude for the element. In the current context, the change can be accomplished by small hybrid of $s$-orbital on O$^{2-}$. The sign of the additional $s$-component ought to match the wave functions of two adjacent $d$-states to reduce variations, as illustrated in Fig.~\ref{FigS1}.
The uneven wave function of O$^{-2}$ may cause the cuprate plane to ``buckle'', i.e. the Cu-O bonds not parallel to the a- and b- axes (cf. Chap 7.2  in \cite{book:501605}).

\begin{figure}[!ht]
\addtocounter {figure1} {1}
\centering
\begin{tabular}{cc}
Symmetric Dispersion & Anti-symmetric Dispersion\\
(a) $\gamma^{2}=0.1$ & (b) Symmetric  $\gamma^{2}=0.1$ \\
\includegraphics[width=0.45\textwidth]{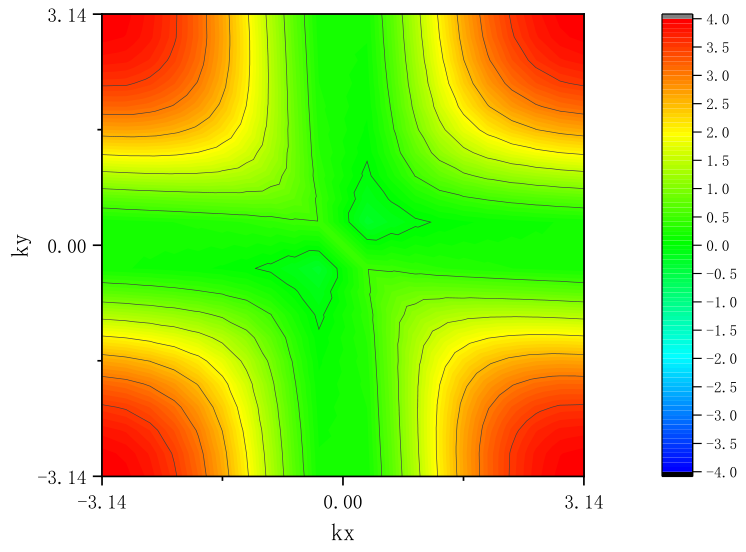} & \includegraphics[width=0.45\textwidth]{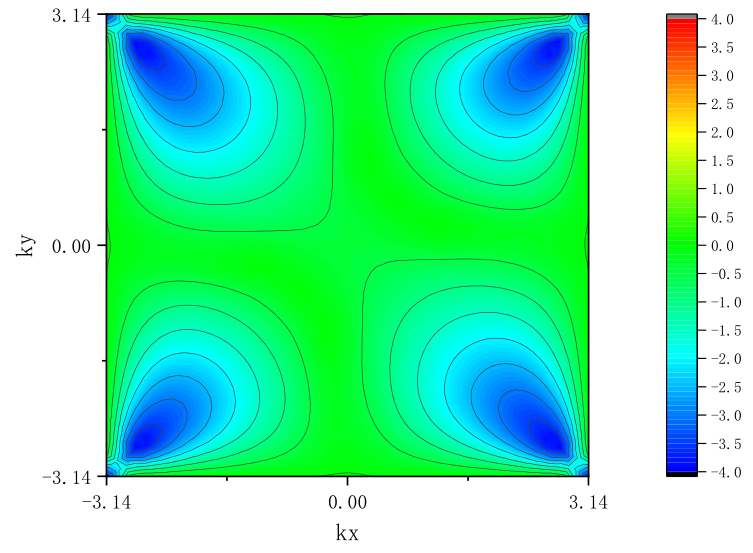} \\
(b) $\gamma^{2}=0.2$ & (d) $\gamma^{2}=0.2$ \\
\includegraphics[width=0.45\textwidth]{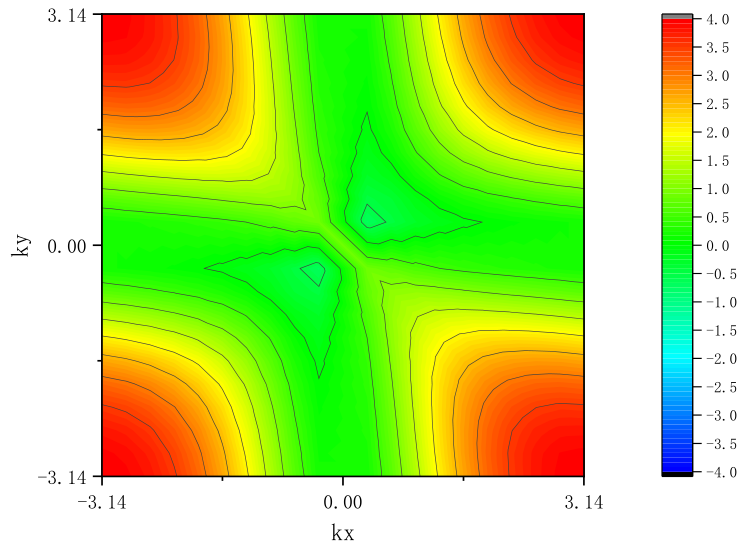} & \includegraphics[width=0.45\textwidth]{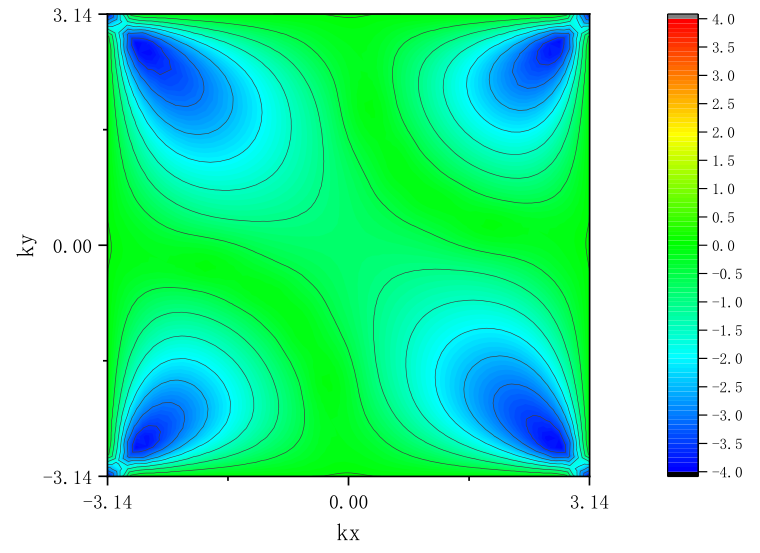} \\
\end{tabular}
\protect\caption{Distortion of the symmetric dispersion $[\varepsilon^{\text{(s)}}_{\vec{k}} + \Delta \varepsilon^{\text{(s)}}_{\vec{k}}]/t_{pp}$, and the anti-symmetric $\min\{\pm [\varepsilon^{\text{(a)}}_{\vec{k}} + \Delta\varepsilon^{\text{(a)}}_{\vec{k}}]/t_{pp}\}$ with broken symmetry by $s$-orbital hybrid.}
\label{FigS3}
\end{figure}

The alteration breaks the $\pi/2$-rotation symmetry but preserves the said mirror symmetry in the dispersion. Let the uneven amplitudes of an $(p+s)$ state on its ``$\pm$'' end be $\sim (1\pm \gamma)$. We then have extra terms to Eqs.~(\ref{SEP1}) and (\ref{SEP2}) as
\begin{eqnarray}\label{SEP11}
  \Delta \varepsilon^{\text{(s)}}_{\vec{k}} & = & \left. -2\,t_{pp}\,\gamma^{2}\,\left[\sin (k_{x}) \sin (k_{y})\right]\right/N^{\text{(s)}}_{\vec{k}}, \\
\label{SEP21}
\nonumber
  \Delta \varepsilon^{\text{(a)}}_{\vec{k}} & = & 2t_{pp}\,\gamma^{2}  + t_{pp}\,\gamma^{2}  \left\{\left[\cos k_{x} + \cos k_{y}\right] \right. \\
  & & \left.+ 2\,\left[\cos (k_{x}) \cos (k_{y})\right]\right\}/N^{\text{(a)}}_{\vec{k}}.
\end{eqnarray}
The calculation for $\Delta \varepsilon^{\text{(a)}}_{\vec{k}}$ runs from on-site to next nearest neighbor terms. Note that $\Delta \varepsilon^{\text{(a)}}_{\vec{k}} > 0$ but $ \Delta \varepsilon^{\text{(a)}}_{\vec{k}} \rightarrow 0$ as $\vec{k}  \rightarrow (\pi,\pm\pi)$. Repeating the same for the $p^{\text{(b)}}$-branch leads to dispersion $-[\varepsilon^{\text{(a)}}_{\vec{k}} + \Delta \varepsilon^{\text{(a)}}_{\vec{k}}]$. The distorted landscape of the $p^{\text{(s)}}$- and $p^{\text{(a+b)}}$-branches is shown in Fig.~\ref{FigS3}. On the $p^{\text{(a+b)}}$-branch it clearly prefers the $(1, -1)$ direction. When everything else is equal, this predicts more carriers in the 2$^{\rm{nd}}$ and 4$^{\rm{th}}$ quadrants, albeit the bias gets smaller towards the corners of the 1$^{\rm{st}}$ BZ.

The symmetry breakdown stems from the change to the original dispersion on the O$^{2-}$ sublattice, Eq.~(\ref{SEP}). With the $s$-$p$ hybrid, the 1$^{\rm{st}}$  term in the right-hand side acquires a factor $(1-\gamma^{2})$ while the 2$^{\rm{nd}}$ term gets $(1+\gamma^{2})$. Hence
\begin{eqnarray}\label{SEP31}
  \Delta\varepsilon(\vec{k})
  & = & +4\,t_{pp}\gamma^{2}\left[\cos(k_{x}/2)\cos(k_{y}/2)\right].
\end{eqnarray}
The band minimum is located at $\vec{k}=(\pi, \pi)$, cf. Fig. \ref{FigS5}. Around that point, the change increases in the 1$^{\rm{st}}$ and 3$^{\rm{rd}}$, but decreases on the 2$^{\rm{nd}}$ and 4$^{\rm{rd}}$ quadrants. Upon translating the 2$^{\rm{nd}}$, 3$^{\rm{rd}}$ and 4$^{\rm{rd}}$ quadrants back into the 1$^{\rm{st}}$ BZ, the landscape depicted in Fig.~\ref{FigS3}(b) is recovered.

The crucial point on the above is that the change to the dispersion can affect transport properties such as dc conductivity. This rather fundamental breakdown of symmetry would nonetheless be ignored if one omitted the $p^{\text{(a/b)}}$-branches, as was the case in the popular $t$-$J$ model. Crucial electronic properties that may well lead to the understanding of superconductivity can be lost due to the oversight of the simplification.  \textcolor{blue}{We will attribute below the observed electronic nematicity \cite{Wu2017} to this novel asymmetry}.

\subsection{Bound state as a Kondo-like Problem}
\label{SKondo}

Recall that a $p^{\text{(s)}}$-hole is energetically favored to attach to a $d$-spin if one ignores the kinetic energy of the $p$-hole. The two holes could form a bound entity of spin-singlet, essentially a vacancy in a sea of RVB spins. The composite is usually referred to as ``slave boson''. It has been the corner stone of the much studied single-band $t$-$J$ model in the literature. However, taking into account the itinerancy of $p$-holes shakes the foundation immediately.

The problem with the bare $h^{\text{(s)}}$-pair in Eq.~(\ref{Sh1}) lies in that the $p^{\text{(s)}}$-hole is from the upper branch of $p$-band when hopping is added. And the combined energy is considerably above the bottom of the $p$-branch. Nevertheless, the pair can be expanded to include the itinerant $p^{\text{(a+b)}}$-holes from the lower branch. The latter will intend to align parallel with the $d$-spins at reduced strength and lower hopping energy. There is no absolute distinction, $p^{\text{(a)}}$- and $p^{\text{(s)}}$-particles can interchange for their states do overlap. Specifically, we seek for a Kondo-like profile for, in the presence of RVBs, a $h$-particle that minimizes the Hamiltonian $\hat{H}^{\text{(s)}}_{I} + \hat{H}^{\text{(a+b)}}_{I}+ \hat{H}_{P}$ from Eqs.~(\ref{SHS11}) and (\ref{SHP}),
\begin{equation}
\label{SHse1}
\hat{h}^{\dag}_{j}  = \sum_{j',\sigma'=\pm} \left\{\hat{d}^{\dag}_{j\sigma'}[\sigma'A_{j,j'}\,\hat{p}_{j'-\sigma'}^{\text{(s)}\dag}
+ B_{j,j'}\, \hat{p}_{j'-\sigma'}^{\text{(a+b)}\dag}]
\right\}/\sqrt{2},
\end{equation}
where with $A_{j,j'}$ and $B_{j,j'}$ are the amplitudes of $p$-partilces to be optimized. Note that the ``(a+b)'' branch is defined via the Bloch states: With the four quadrants, we take $\hat{p}_{\vec{k}\sigma}^{\text{(a+b)}\dag}\equiv \hat{p}_{\vec{k}\sigma}^{\text{(a)}\dag}$ for $\vec{k}\in $
I \& III, and $\hat{p}_{\vec{k}\sigma}^{\text{(a+b)}\dag}\equiv \hat{p}_{\vec{k}\sigma}^{\text{(b)}\dag}$ for $\vec{k}\in $ II \& IV.  It can be realized by having two $B$-terms in Eq.~(\ref{SHse1}) for the choices, $B^{\text{(a)}}_{j,j'}$ and $B^{\text{(b)}}_{j,j'}$ except their Fourier transforms vanish outside the designated quadrants in $\vec{k}$-space. In addition, between the $d$- and the $p^{\text{(a+b)}}$-particle, the spins actually align as a triplet state ($S=1, M=0$).

With the proposed profile, it would however be an awfully complicated task to find the solution. But the knowledge accumulated in the last a few sub sections points to an object of the following features: i) The original sole amplitude of $A_{0,0}$ will be largely expanded into many more components that include $B_{j,j'}$'s in order to take advantage of the hopping terms. ii) The profile of $B_{j,j'}$'s forms a wave packet in real space: Since the ferromagnetic interaction between the $p^{\text{(a+b)}}$- and $d$- particles is insufficient to break 4 bonds of RVBs on a given site, $p^{\text{(a+b)}}$-amplitudes ought to stay clustered and they share/reduce the cost of breaking the bonds. iii) The final entity is a bound state below the $p$-band, whose  binding energy $\varepsilon_{0}$ likely corresponds to the well-known pseudo gap in cuprate plane observed experimentally. iv) The bound $p$-hole may be dissolved whereby the $d$-spin returns to the RVB background and the detached $p$-hole retains mostly the wave package profile of $B_{j,j'}$'s. This process can be by thermal fluctuations or SC condensation (cf. Appendix \ref{SWavepacket}). Clearly neither $d$- nor the $p$-particle follows the usual Fermi distribution in the $\vec{k}$-space. Any observed Fermi surface, if any, is a combination of the $d$- and $p$-bands as whole. It may just indicate the delocalization of $d$-holes and can be rather irrelevant in the current context.

\subsection{Novel Experimental Evidence}
\label{SEE}

Besides the pseduo-gap match-up, is there any experimental evidence that can specifically justify the framework outlined in this Appendix? Recently, a carefully crafted experiment \cite{Wu2017} clearly demonstrated spontaneous broken symmetry in thin films of CS epitaxially constrained to be tetragonal (also in Iron-based HTS \cite{Ishida6424},  which may or may not be related). Breakdown of the four-fold rotational symmetry manifests itself as in-plane anisotropy in electronic transport, in rare zero-field Hall resistivity which oscillates continuously as the orientation of measurement rotates. The authors concluded that ``this occurs in zero magnetic field, and has nothing to do with normal or anomalous Hall effect, ferromagnetism, skew spin scattering and lateral hops, Berry phase, loop currents, orbital antiferromagnetism, Rashba spin-orbit coupling, and so on.''

In our model, the in-plane anisotropy arises from the asymmetry in conductivity due to the $s$-orbital hybrid. To see what shows up in experiment, one only has to realize that different cuprate layers (and/or regions) can pick a particular line for the breakdown of the mirror reflection symmetry. The statistical residue upon averaging makes the final axes of the resistivity tensor display random angles of deviation from the crystal axis, which can vary upon temperature due to changing population of holes. Indeed some research group (unpublished) finds the phenomenon rapidly disappearing with increased film thickness.

Eventually, a further increase in doping would land the system into the over-doped regime, which can be described by the original Hamiltonian in Eqs.~(\ref{SH0}) and (\ref{SH1}). Including the $d$-band which is actually half-filled, Fermi surface of the combined would symbolically enclose a hole-like Fermi sea centered at $\vec{k}_{p}$. It covers an area $(1+\delta_{h})/2$ of BZ$_{d}$ with the doping $\delta_{h}$ per unit cell, cf. Figs 7.8 and 7.12 in \cite{book:501605}.


\section{Virtual Exchange under Pauli Approximation}
\label{SAP}


In the main work we have kept the entire computations within the framework of relativistic QED. But they are often lengthy and opaque in physical sense. In this appendix, we conduct some excises in the non-relativistic limit, which helps clarify physical meanings of the relativistic calculations in the main work. Can similar conclusions be obtained when one starts with the Pauli approximation with spins and spatial degrees of freedom separated? In other words, will the ``relativistic'' features persist and become more transparent with  non-relativistic analysis? The question is legitimate since photons are always relativistic.

Consider a system of $N$ electrons in coordinate representation with coupling to the radiation field as described by Eqs.~(\ref{H_R}) and (\ref{A_r}) in the main work. Under the Pauli approximation, the coupling Hamiltonian can be written as
\begin{equation}\label{SPauli}
 \hat{H}_{I} = \frac{e}{2m}\sum_{\alpha=1}^{N}\left[2\hat{\vec{A}}_{\perp}(\vec{r}_{\alpha})\cdot\hat{\vec{p}}_{\alpha} + \hbar\hat{\vec{B}}(\vec{r}_{\alpha})\cdot\hat{\bvec{\sigma}}_{\alpha}\right],
\end{equation}
where $\hat{\vec{p}}_{\alpha} \equiv -i\hbar\nabla_{{\alpha}}$ is the momentum operator [but operates on neither $\hat{\vec{A}}_{\perp}(\vec{r}_{\alpha})$ nor $\hat{\vec{B}}(\vec{r}_{\alpha}) \equiv \nabla_{{\alpha}}\times \hat{\vec{A}}_{\perp}(\vec{r}_{\alpha})$], and $\hat{\bvec{\sigma}}_{\alpha}$ is the usually Pauli matrix for the $\alpha$th electron. There is also the quadratic term $\sum_{\alpha}[e\hat{\vec{A}}_{\perp}(\vec{r}_{\alpha})]^{2}/2m$ which does not participate in one-photon exchange,  hence is not included from Eq.~(\ref{SPauli}).

We are interested in the effective interaction between two electrons via the exchange of a virtual photon, a straightforward problem of second order perturbation. In what follows, we will ignore the electron recoil energies in the perturbation denominator. We will also use the same subscript on the resulting Hamiltonian for a better match-up with Eq. (39.14) in the book ``\textcolor{blue}{Quantum Mechanics of One- and Two-Electron Atoms}'' by Bethe \cite{book:61030} [supplemented by Eq. (39.19) for the quadratic terms ignore here]. Finally, the Fourier transforms found in Eqs.~(39.7) - (39.11) of \cite{book:61030} are employed in various intermediate steps.

For the coupling between $\hat{\vec{p}}_{1}$ and $\hat{\vec{p}}_{2}$, the one photon process yields
\begin{eqnarray}\label{SH2}
\hat{H}_{2}(\vec{r}_{1},\vec{r}_{2}) & = & -\hat{\vec{p}}_{1}\cdot\overleftrightarrow{{R}}_{2}(\vec{r}_{1},\vec{r}_{2})\cdot\hat{\vec{p}}_{2},
\end{eqnarray}
where the response tensor (indicated by the overhead ``$\overleftrightarrow{}$'') in between $\hat{\vec{p}}_{1}$ and $\hat{\vec{p}}_{2}$ reads
\begin{widetext}
\begin{eqnarray}\label{SR2}
\nonumber
\overleftrightarrow{{R}}_{2}(\vec{r}_{1},\vec{r}_{2}) & = & 2\left(\frac{e}{m}\right)^{2}\int \text{d}^3 k \sum_{\lambda=1,2}\frac{\langle 0|\hat{\vec{A}}_{\perp}(\vec{r}_{1})\hat{a}^{\dag}_{\vec{k}\lambda}|0\rangle\langle0|\hat{a}_{\vec{k}\lambda}\hat{\vec{A}}_{\perp}(\vec{r}_{2})|0\rangle}{\hbar\omega_{\vec{k}}}\\
\nonumber& = & \left(\frac{e}{m}\right)^{2}\int \frac{\text{d}^3 k}{(2\pi)^{3}} \sum_{\lambda=1,2}\bvec{\varepsilon}_{\vec{k}\lambda}\bvec{\varepsilon}_{\vec{k}\lambda}\frac{\exp[i\vec{k}\cdot(\vec{r}_{1}-\vec{r}_{2})]}{\epsilon_{0}\omega_{\vec{k}}^{2}} \\
\nonumber
& = & \left(\frac{e}{mc}\right)^{2}\int \frac{\text{d}^3 k}{(2\pi)^{3}} \left[\overleftrightarrow{{I}} -\frac{\vec{k}\vec{k}}{k^{2}}\right]\frac{\exp[i\vec{k}\cdot\vec{r}_{12}]}{\epsilon_{0}k^{2}} \\
\nonumber
& = & \left(\frac{e}{mc}\right)^{2}\int \frac{\text{d}^3 k}{(2\pi)^{3}} \left[\overleftrightarrow{{I}}
-\left(\frac{-i \nabla_{1}}{k}\right)\left(\frac{-k^{3}\nabla_{\vec{k}}k^{-2}}{2}\right)\right]\frac{\exp[i\vec{k}\cdot\vec{r}_{12}]}{\epsilon_{0}k^{2}} \\
\nonumber
& = & \left(\frac{e}{mc}\right)^{2}\int \frac{\text{d}^3 k}{(2\pi)^{3}} \left[\overleftrightarrow{{I}}
-\frac{1}{2}\nabla_{1}\vec{r_{12}}\right]\frac{\exp[i\vec{k}\cdot\vec{r}_{12}]}{\epsilon_{0}k^{2}} \\
\nonumber
& = & \frac{1}{2}\left(\frac{e}{mc}\right)^{2}\frac{1}{4\pi\epsilon_{0}r_{12}}\left[\overleftrightarrow{{I}} - r_{12}\left(\nabla_{1}r_{12}^{-1}\right)\vec{r}_{12}\right]\\
& = & \frac{1}{2}\left(\frac{e}{mc}\right)^{2}\frac{1}{4\pi\epsilon_{0}r_{12}}\left[\overleftrightarrow{{I}}
+\frac{\vec{r}_{12}\vec{r}_{12}}{r_{12}^{2}}\right].
\end{eqnarray}
In the derivation, $|0\rangle$ is the vacuum state of no photon and $\vec{r}_{12}\equiv \vec{r}_{1}-\vec{r}_{2}$. Eq.~(\ref{SH2}) becomes, with some re-arrangement of the momentum operators so that they do not act on  $\vec{r}_{12}$,
\begin{eqnarray}\label{SH21}
\hat{H}_{2}(\vec{r}_{1},\vec{r}_{2}) & = & -\frac{1}{2}\left(\frac{e}{mc}\right)^{2}\frac{1}{4\pi\epsilon_{0}r_{12}}\left[\hat{\vec{p}}_{1}\cdot\hat{\vec{p}}_{2}
+\frac{\vec{r}_{12}\cdot(\vec{r}_{12}\cdot\vec{p}_{1})\vec{p}_{2}}{r_{12}^{2}}\right].
\end{eqnarray}
It agrees with the radiative correction term $H_{2}$ in Eq.~(39.14) of \cite{book:61030}, by relativistic calculation and when we replace $e^{2}/(4\pi\epsilon_{0})$ by $e^{2}$ for the CGS unit there.

We next consider the cross terms between the magnetic and electric couplings. Following a similar calculation we have
\begin{eqnarray}\label{SH3}
\hat{H}_{3}(\hat{\bvec{\sigma}}_{1},\vec{r}_{1}; \hat{\bvec{\sigma}}_{2},,\vec{r}_{2}) & = & -\hat{\vec{p}}_{1}\cdot
\overleftrightarrow{{R}}_{3}(\vec{r}_{1},\vec{r}_{2})\cdot\hat{\bvec{\sigma}}_{2}  + (1\leftrightarrow 2),
\end{eqnarray}
where the response tensor now becomes
\begin{eqnarray}\label{SR5}
\nonumber
\overleftrightarrow{{R}}_{3}(\vec{r}_{1},\vec{r}_{2}) & = & 4\hbar\left(\frac{e}{2m}\right)^{2}\int \text{d}^3 k \sum_{\lambda=1,2}\frac{\langle 0|\hat{\vec{A}}_{\perp}(\vec{r}_{1})\hat{a}^{\dag}_{\vec{k}\lambda}|0\rangle\langle0|\hat{a}_{\vec{k}\lambda}\hat{\vec{B}}(\vec{r}_{2})|0\rangle}{\hbar\omega_{\vec{k}}}\\
& = & \frac{2\hbar}{\epsilon_{0}}\left(\frac{e}{2mc}\right)^{2}\int \frac{\text{d}^3 k}{(2\pi)^{3}} \sum_{\lambda=1,2}\bvec{\varepsilon}_{\vec{k}\lambda}(-i\vec{k} \times \bvec{\varepsilon}_{\vec{k}\lambda})\frac{\exp[i\vec{k}\cdot\vec{r}_{12}]}{k^{2}}.
\end{eqnarray}
Using the identity
\begin{equation*}
  \hat{\vec{p}}_{1}\cdot\sum_{\lambda=1,2}\bvec{\varepsilon}_{\vec{k}\lambda}(-i\vec{k} \times \bvec{\varepsilon}_{\vec{k}\lambda})\cdot\hat{\bvec{\sigma}}_{2}
\equiv (\hat{\vec{p}}_{1}\times \hat{\bvec{\sigma}}_{2})\cdot(-i\vec{k}),
\end{equation*}
the integral over $\vec{k}$ becomes $\sim\nabla_{2}(1/r_{12})=\vec{r}_{12}/r_{12}^{3}$. We obtain,
\begin{eqnarray}\label{SH31}
\nonumber
\hat{H}_{3}(\hat{\bvec{\sigma}}_{1},\vec{r}_{1}; \hat{\bvec{\sigma}}_{2},\vec{r}_{2}) & = & -\frac{2\hbar}{4\pi\epsilon_{0}}\left(\frac{e}{2mc}\right)^{2}(\hat{\vec{p}}_{1}\times \hat{\bvec{\sigma}}_{2})\cdot\frac{\vec{r}_{12}}{r_{12}^{3}}  + (1\leftrightarrow 2) \\
& = & -\frac{2\hbar}{4\pi\epsilon_{0}r_{12}^{3}}\left(\frac{e}{2mc}\right)^{2}(\vec{r}_{12}\times \hat{\vec{p}}_{1} )\cdot\hat{\bvec{\sigma}}_{2}  + (1\leftrightarrow 2).
\end{eqnarray}
It reproduces part of the $H_{3}$ term in Eq.~(39.14) of \cite{book:61030}. 

We move on to calculate the coupling induced by the magnetic field. Following the same procedure we have,
\begin{eqnarray}\label{SH5}
\hat{H}_{5}(\hat{\bvec{\sigma}}_{1},\vec{r}_{1}; \hat{\bvec{\sigma}}_{2},\vec{r}_{2}) & = & -\hat{\bvec{\sigma}}_{1}\cdot
\overleftrightarrow{{R}}_{5}(\vec{r}_{1},\vec{r}_{2})
\cdot\hat{\bvec{\sigma}}_{2}
\end{eqnarray}
with
\begin{eqnarray}\label{SR5}
\nonumber
\overleftrightarrow{{R}}_{5}(\vec{r}_{1},\vec{r}_{2}) & = & 2\hbar\left(\frac{e}{2m}\right)^{2}\int \text{d}^3 k \sum_{\lambda=1,2}\frac{\langle 0|\hat{\vec{B}}(\vec{r}_{1})\hat{a}^{\dag}_{\vec{k}\lambda}|0\rangle\langle0|\hat{a}_{\vec{k}\lambda}\hat{\vec{B}}(\vec{r}_{2})|0\rangle}{\hbar\omega_{\vec{k}}}\\
\nonumber
& = & \frac{1}{\epsilon_{0}}\left(\frac{e\hbar}{2mc}\right)^{2}\int \frac{\text{d}^3 k}{(2\pi)^{3}} \sum_{\lambda=1,2}\bvec{\varepsilon}_{\vec{k}\lambda}\bvec{\varepsilon}_{\vec{k}\lambda}\exp[i\vec{k}\cdot\vec{r}_{12}] \\
\nonumber
& = & \frac{1}{\epsilon_{0}}\left(\frac{e\hbar}{2mc}\right)^{2}\int \frac{\text{d}^3 k}{(2\pi)^{3}}
\left[\overleftrightarrow{{I}} -\frac{\vec{k}\vec{k}}{k^{2}}\right]\exp[i\vec{k}\cdot\vec{r}_{12}] \\
& = & \frac{1}{\epsilon_{0}}\left(\frac{e\hbar}{2mc}\right)^{2}\left[\frac{2}{3}\overleftrightarrow{{I}}\delta(\vec{r}_{12})
-\frac{1}{4\pi r_{12}^{3}}\left(\overleftrightarrow{{I}} - 3\frac{\vec{r}_{12}\vec{r}_{12}}{r_{12}^{2}}\right)\right]
.
\end{eqnarray}
In the above, the integral over the Fourier space yields the transverse delta-function $\delta^{\perp}(\vec{r})$, cf. Sect. A$_I$.2 in \cite{10.1002/9783527618422}.  Eq.~(\ref{SH5}) becomes
\begin{multline}\label{SH51}
\hat{H}_{5}(\hat{\bvec{\sigma}}_{1},\vec{r}_{1}; \hat{\bvec{\sigma}}_{2},\vec{r}_{2}) = -\frac{1}{4\pi\epsilon_{0}}\left(\frac{e\hbar}{2mc}\right)^{2} \\ \times \left\{\frac{8\pi}{3}\delta(\vec{r}_{12})\,\hat{\bvec{\sigma}}_{1}\cdot\hat{\bvec{\sigma}}_{2}
-\frac{1}{r_{12}^{3}}\left[\hat{\bvec{\sigma}}_{1}\cdot\hat{\bvec{\sigma}}_{2} - 3\frac{(\hat{\bvec{\sigma}}_{1}\cdot\vec{r}_{12})(\vec{r}_{12}\cdot\hat{\bvec{\sigma}}_{2})}{r_{12}^{2}}\right]\right\}
\end{multline}
The result again matches the $H_{5}$ term in Eq.~(39.14) of \cite{book:61030}.
\end{widetext}

Eq.~(\ref{SH21}) represents the interaction between two current sources. Part of the expression can be obtained from the classical Li\'{e}nard-Wiechert (LW) vector potential in the non-retarded limit. Some other terms arising from the exclusion of the longitudinal field. Recall that the LW potentials employs the Lorentz gauge and the time-retarded effects are built-in to both the scalar and vector potentials. But there is no such explicit correction to the Coulomb potential between charges. One might wonder how a time-retarded equivalence manifests itself in the Coulomb gauge? It turns out that transversity of the vector potential covers the necessary ground. Under that restriction, we can still apply the same LW formula, but only on to the transverse part of a current source. The latter is obtained by filtering a current source with $\delta^{\perp}(\vec{r})$, i.e. $\vec{j}(\vec{r},t)_{\perp} = \int \text{d}^{3}r' \delta^{\perp}(\vec{r}')\,\vec{j}(\vec{r}', t)$. Upon the action, the current acquires a fictitious instantaneous component over the space. This fictitious part compensates (cancels) exactly the instantaneous change of the Coulomb field by a moving source (e.g. a moving charge). For a thorough discussion,  cf. Sect. C$_I$.3 in \cite{10.1002/9783527618422}.

These terms are collectively referred to as the induced ``orbit-orbit'', ``orbit-spin'' and ``spin-spin'' coupling via virtual photon exchange.  Note that all of them are of the same order of magnitude when we put $p\sim \hbar/a_{0}$, $r\sim a_{0}$ with the atomic length $a_0 = 4\pi\epsilon_0\hbar^2/(me^2)$. They scale to $mc^{2}\alpha^{4}$ with the fine-structure constant $\alpha=e^2/(4\pi\epsilon_0\hbar c)$. Even though the original magnetic term is smaller in magnitude, the exchange photon occurs at higher energy spectrum which makes up the deficit.

The sign of the induced inter-electron SO coupling, Eq.~(\ref{SH31}) is of particular interest to us. It has the form $-\hat{\vec{L}}_{12}\cdot\hat{\bvec{\sigma}}_{2}$, where $\hat{\vec{L}}_{12}$ is the angular momentum relative to the second electron. Following the argument in Eqs.(40.2) -- (40.5) of \cite{book:61030}, $\hat{\bvec{\sigma}}_{2}$ can be effectively passed on to $\hat{\bvec{\sigma}}_{1}$ which eventually amounts to \textcolor{blue}{an inverse sign} for the SO coupling on the first electron, with respect to the normal $L$-$S$ coupling under nuclear electric field. There is another simple argument that $\hat{\bvec{\sigma}}_{1}$ and $\hat{\bvec{\sigma}}_{2}$ prefer parallel alignment to reduce their Coulomb repulsion. This unique sign reversal helps explain the observed spin-momentum locking property in Sect. \ref{sect_HTS_B} and below. Other terms above have their physical meanings too. $\hat{H}_{2}$ in Eq.~(\ref{SH21}) can modify the effective mass and $\hat{H}_{5}$ in Eq.~(\ref{SH51}) the magnetic moment of the first electron. But more remains to be explored.


\section{Relativistic Spin-momentum Locking}
\label{SRA}

In Sections \ref{OneP} and \ref{TwoP}, the radiative (i.e. relativistic) effects on conduction electrons from core ones of heavy element have been investigated. Sect. \ref{sect_HTS_A} explains how they can be carried over to the $p$-band on cuprate plane. In this appendix we examine the addition and consequence to the Hamiltonian $\hat{H}_{P}$ in Eq.~(\ref{SHP}).  As illustrated in Fig.~\ref{locking} of Sect. \ref{sect_HTS_B}, there is a SO coupling which depends on the position of Ba$^{2+}$.
In terms of 2$^{\rm{nd}}$ quantization operators, we have   \begin{equation}\label{SHp1}
\hat{H}_{p}^{(1)} = -g\sum_{\langle ll'\rangle}\tilde{V}_{ll'}\,[\tilde{\vec{r}}_{\perp}\times(i\,\tilde{\vec{r}}_{ll'})]\cdot \,\hat{\vec{s}}_{ll'}, \;\;\;\hat{\vec{s}}_{ll'}\equiv \frac{1}{2}\sum_{\alpha,\beta}\hat{p}^{\dag}_{l\alpha}\bvec{\sigma}_{\alpha,\beta}\hat{p}_{l'\beta},
\end{equation}
where $g\sim 0.1$ eV, $\tilde{V}_{ll'} = V_{ll'} / t_{pp}$, $\tilde{\vec{r}}_{ll'}\equiv \vec{r}_{ll'}/a $,  and $\tilde{\vec{r}}_{\perp}\equiv \vec{r}_{\perp}/|\vec{r}_{\perp}|$ representing the unit vector from the nearest Ba$^{2+}$ to the cuprate plane. Note that under tight-binding and in combination, the momentum $\vec{p}$ and the spin $\vec{s}$ operators map to $i\,\tilde{\vec{r}}_{ll'}$ and $\hat{\vec{s}}_{ll'}$ respectively. The relative phases of tight-binding states are maintained by $\tilde{V}_{ll'}$. The question of using a hole representation can be subtle. Hopping of an electron of a given spin is identical to that of a hole of the same spin in the reverse direction (can also define it as having an opposite spin). Then we have a sign change on the order of creation $\leftrightarrow$ annihilation operators, resulting in  no change on the form of the Hamiltonian (but cf. below in regard to experimental detection). The superscript ``(1)'' indicates one-body interaction, as opposed to the notation ``(2)'' in appendices below for two-body interaction.

\begin{figure}[!ht]
\addtocounter {figure1} {1}
\centering
\begin{tabular}{c}
(a) Spin textures in $\vec{k}$-space \\
\includegraphics[width=0.90\textwidth]{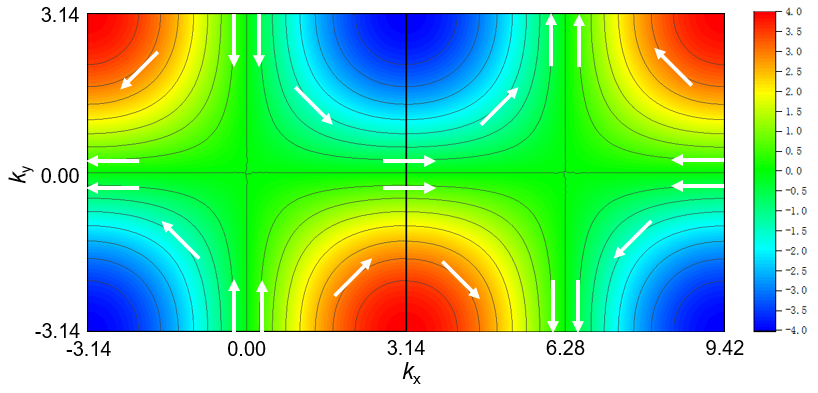} \\
(b) Two branches  in BZ$_{d}$\\
\includegraphics[width=0.90\textwidth]{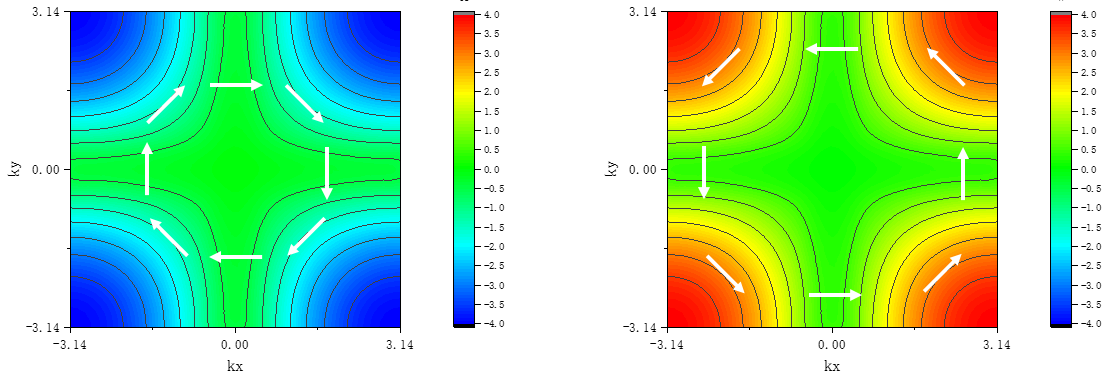} \\
\end{tabular}
\protect\caption{Textures of the spin-momentum locking in $\vec{k}$-space, plotted against the background of $p$-hole dispersion: (a) As appears in the reciprocal lattice; (b) After translating $k_{x}>\pi$ back to the first Brillouin zone BZ$_{d}$. The upper branch of holes (red) with $\varepsilon(\vec{k})\geq 0$ is never filled.  It corresponds to electrons buried deep under ``Fermi'' energy. The orientation, which has been \textcolor{blue}{converted into that of electrons}, agrees with those found in \cite{Gotlieb1271}.}
\label{FigS5}
\end{figure}

In terms of Bloch states in $\vec{k}$-space, i.e. Eq.~(\ref{SBloch0}), the expression becomes
\begin{equation}\label{SHp1.1}
\hat{H}_{p}^{(1)} = -g\sum_{\vec{k}} \vec{v}(\vec{k})\cdot \hat{\vec{s}}_{\vec{k}}, \;\;\;\hat{\vec{s}}_{\vec{k}}\equiv \frac{1}{2}\sum_{\alpha,\beta}\hat{p}^{\dag}_{\vec{k}\alpha}\bvec{\sigma}_{\alpha,\beta}\hat{p}_{\vec{k}\beta}
\end{equation}
with the momentum-dependent spin polarization vector
\begin{eqnarray}\label{SHp1.2}
\nonumber
\vec{v}(\vec{k}) & = & \mp\,(\vec{i}\times\vec{j})\times\frac{1}{2N}\sum_{\langle ll'\rangle} (i\,\vec{r}_{ll'}/a)\,\exp\{-i\vec{r}_{ll'}\cdot[\vec{k}-(\vec{i}+\vec{j})(\pi/a)]\}\\
& = &\mp \left\{\frac{(\vec{i}-\vec{j})}{{2}}\left[\sin\frac{(k_{x}+k_{y})a}{2}\right] + \frac{(\vec{i}+\vec{j})}{{2}}\left[\sin\frac{(k_{x}-k_{y})a}{2}\right]\right\},
\end{eqnarray}
which is a function of the wave vector $\vec{k}$. In the last step the ``$\mp$'' sign corresponds to Ba$^{2+}$ (or Sr$^{2+}$ in other materials) sitting atop (beneath) the cuprate plane. The orientation can be most easily visualized as in Fig~\ref{FigS5} when plotted against the landscape of $\varepsilon (\vec{k})$ from Eq.~(\ref{SEP}).

Eq.~(\ref{SHp1.2}) depicts the spin-momentum locking phenomenon discussed in Sect. \ref{sect_HTS_B}. Take a ``negative'' sign of the curly bracket in Eq.~(\ref{SHp1.2}), it represents a clockwise spin-momentum locking around $\vec{k}_{p} = (\pi/a, \pi/a)$, but a counter-clockwise on $\vec{k}_{p} = (\pi/a, -\pi/a)$, see Fig.~\ref{FigS5} (a).  When they are translated back into BZ$_{d}$, the former/latter corresponds to the lower/upper branch which rotates counter-clockwise/clockwise respective to the $\Gamma$ point, cf. Fig.~\ref{FigS5} (b). Note that the spins on the $x$- and $y$- axes are extrapolated as the translation gives conflicting directions on two sides of the axes.

When we compare the result to spin- and angle-resolved photoemission spectroscopy (SARPES) experiment, we will need to think in picture of electrons. They are first removed from the four corners upon doping. Empty part of a hole-dispersion is actually filled with electrons.  Now adding a hole to a location with a higher energy actually ejects the underlying electron from a state (of same spin, opposite $\vec{k}$) further down the ``Fermi'' surface. Hence \textcolor{blue}{the spin textures should be reversed to match the observed data based on electrons}.  In this way, the lower branch matches precisely to Fig. 5, whereas the upper branch (filled with deep electrons) fits the gray arrows in Fig. 4(C) of \cite{Gotlieb1271}, near the corners. Overall, the agreement is rather satisfactory, including the correct spin orientation.


\section{Relativistic Two-particle Attraction}
\label{SRA2}

Illustrated in Fig.~\ref{Fig1} and further detailed in Sect. \ref{sect_HTS_C}, there can exist relativistic ``attraction'' between two electrons (holes) under certain circumstances. It occurs when the two electrons exchange precisely their states (positions) relative to their own atoms (ions). By ``attraction'' we refer more precisely to a large subset of scattering amplitudes between particles that can keep the same phase. Moreover the phase is capable of generating negative expectation energies on physically realizable, i.e. energetically favored class of quantum states.

A major set of such scattering is in the form of current-current interaction in which a ``$x$-site'' electron jumps to a nearby "$y$-site" and another electron hops the opposite in a different location. Strictly speaking, the result in Sect. \ref{sect_HTS_C} requires the two electrons to have the same spin.
It is crucial at this stage to realize that such a restriction can be relaxed based on simple observations. In the derivation the spin at atom 1 is not much correlated with that at atom 2 (which is excited by a photon from atom 1). Take the non-relativistic Pauli approximation (cf. Appendix \ref{SAP}) for the moment. The spins are decoupled from the spatial coordinates, the dominant interaction comes from the electric terms. The spin-related magnetic terms can be largely ignored for virtual exchange of low energy photon [cf. Eq.~(\ref{SPauli})]. One would then expect the attraction to be spin-irrelevant.

We include only the nearest neighbor hopping since the magnitude of the matrix elements depends on the overlap of intermediate wave functions on  Ba$^{2+}$ ions. Writing them out explicitly, we have
\begin{eqnarray}\label{SHp2c}
\nonumber
\hat{H}_{p}^{(2c)} & = &  -\sum_{\langle ll'\rangle; \langle mm'\rangle;\alpha,\beta=\pm}\theta({\vec{r}}_{ll'}\cdot{\vec{r}}_{m'm}) \times \\
 & & \left[v_{c}(\vec{r}_{l}-\vec{r}_{m'})(\hat{p}^{\dag}_{l\alpha}\hat{p}_{l',\alpha})(\hat{p}^{\dag}_{m,\beta}\hat{p}_{m'\beta})
\right],
\end{eqnarray}
where $\theta(x) = 1\,(0)$ for $x>0$ ($x \leq 0$), and $v_{c}(\vec{\vec{r}}) > 0$ for $\vec{r}/a=j\vec{i}+j'\vec{j}$ ($\vec{r}\neq 0$), i.e. $\vec{r}$ on the regular lattice. We expect $v_{c}(\vec{\vec{r}})$ to be in the order $\sim 10^{-2}$ eV and decay over some characteristic distance $d_{c}\sim 4 a$ as suggested in Sect. \ref{Class_A} of the main work. The exact range depends on the inner shells of the heavy element, i.e.  Ba$^{+2}$ in the case of YBCO. The superscript ``2'' in Eq.~(\ref{SHp2c}) indicates ``two-body'' interaction and the symbol ``c'' reminds its ``current'' nature (Similarly ``s'' below stands for spin). Note that hole operators, as opposed to the electron's,  are used for latter convenience.

We next discuss the case with spin flips. One such set of processes is for a pair of electrons of opposite spins, spatially separated by a Bravais lattice distance to simultaneously flip the spins. The pair has an identical position relative to  each (apical) $Ba^{+2}$ ion nearby. Namely, they either both sit on the $x$ axis or on the $y$ axis. We then have
\begin{equation}\label{SHp2s}
\hat{H}_{p}^{(2s)} =-\sum_{ll';\sigma}\left[v_{s}(\vec{r}_{l}-\vec{r}_{l'})\right](\hat{p}^{\dag}_{l\sigma}\hat{p}_{l-\sigma})(\hat{p}^{\dag}_{l'-\sigma}\hat{p}_{l'\sigma}),
\end{equation}
where $v_{s}(\vec{r}) > 0$ again when $\vec{r}/a=j\vec{i}+j'\vec{j}$ ($\vec{r}\neq 0$) and is zero otherwise.  Spin flips can also be applied to the current-current interaction just introduced above.

However, when applying the spin-clip interaction to SC (cf. next appendix), it would prefer spin-triplet pairing of Cooper pair and would contradict to the evidences on CS. Hence their contribution ought to be insignificant comparing to the one without spin flips. Indeed that is the likely the scenario from the derivation process found in Sect. \ref{TwoP} of the main work. The weakness comes from the step that an initial electron falls into an inner state vacated by virtual exchange. The transition amplitude with different spins should be much smaller compared to that with the same spin. And there are two such steps involved, making the weakness more prominent. We will hereafter ignore the spin-flips interaction.

\section{Off-diagonal Long Range Order on the $p$-band}
\label{SODLRO}


We can look into off-diagonal long range order (ODLRO) which may be induced by the newly identified relativistic two-body interaction. Without further laboring, we will take a point of view that the dominant pairing force is from the \textcolor{blue}{relativistic addition} to the Coulomb potential, mediated by exchange of virtual photons with the inner shell electrons of some large element. Such mechanism is outside the norm of condensed matter physics, as the latter deals predominantly with the low-energy segment of the matter.

Given the ``attractive'' paring Hamiltonian proposed in the current work, we attempt to follow a generic procedure and derive the long-range off-diagonal correlation based on a density matrix approach. It might not be accurate as non-interacting $p$-band is used for simplicity. But certain observations, such as the upper doping limit can serve as a reasonable estimate. We will subsequently move on to the strongly correlated system.

In what follows we take mostly the approach in Sect. 2.4 of  Leggett \cite{book:501605} with regard to the formalism. Consider the two-particle reduced density matrix (as in \cite{RevModPhys.34.694,RENSINK1967105}) for the fermionic $p$-holes,
\begin{eqnarray}\label{SDM2}
  \rho_{2}(\vec{r}_{l\alpha}, \vec{r}_{l'\alpha'} : \vec{r}_{m\beta}, \vec{r}_{m'\beta'} : t) & = &
  \text{Tr}\left\{\hat{p}_{m'\beta'}\hat{p}_{m\beta}\hat{\rho}(t)\hat{p}^{\dag}_{l\alpha}\hat{p}^{\dag}_{l'\alpha'}\right\},
\end{eqnarray}
where $\alpha,\beta = \uparrow,\downarrow$ are the spin ``coordinates'' (an extra set of label $m$'s is also used for the O$^{2-}$ sites). The density matrix satisfies the condition of Hermiticity therefore can be diagonalized. Namely, it can be written in the form
\begin{eqnarray}\label{SDMD}
  \rho_{2}(\vec{r}_{l\alpha}, \vec{r}_{l'\alpha'} : \vec{r}_{m\beta}, \vec{r}_{m'\beta'} : t) & = &
  \sum_{j}n_{j}(t)\,\chi_{j}^{\ast}(\vec{r}_{l\alpha}, \vec{r}_{l'\alpha'}, t)\,
  \chi_{j}(\vec{r}_{m\beta}, \vec{r}_{m'\beta'}, t),
\end{eqnarray}
in which the anti-symmetric pseudo two-particle wavefunctions are mutually orthogonal,
\begin{eqnarray}\label{SDMN}
  \sum_{l\alpha, l'\alpha'}\chi_{j}^{\ast}(\vec{r}_{l\alpha}, \vec{r}_{l'\alpha'}, t)\,
  \chi_{j'}(\vec{r}_{l\alpha}, \vec{r}_{l'\alpha'}, t)
  & = & \delta_{jj'},
\end{eqnarray}
and the eigenvalues satisfy $\sum_{j}n_{j}(t) = N_{p}(N_{p}-1)$ with $N_{p}$ being the total number of holes ($j$'s here are not related to the Cu$^{2+}$ sites).

Condensation occurs when there is one or more eigenvalue of order $N_{p}$, forming a bound state of a macroscopic number of Cooper pairs. This can be typically triggered by having attractive interaction between the particles. Note that the theoretical upper limit on the eigenvalues is $n_{j}\leq N_{p}$, making the contribution from other eigenstates still overwhelming. The number of Cooper pairs $N_{s} \equiv n_{0}$,  is typically a tiny fraction of $N_{p}$. It has been known that a Fermion system favors a single pairing block over multiple ones.

The wavefunction is determined by minimizing the total energy as usual. We will drop the time $t$, the index $j$ for the bound state for convenience. The expectation values from the pairing state on the two-particle interaction can be readily evaluated,
\begin{eqnarray}\label{STPEt}
\nonumber
  E_{p}^{(2c)} & = &
  \text{Tr}\left\{\hat{\rho}(t)\,\hat{H}_{p}^{(2c)} \right\}\\
\nonumber
& = &
  -\sum_{\langle ll'\rangle; \langle mm'\rangle;\alpha}\theta(\tilde{\vec{r}}_{ll'}\cdot\tilde{\vec{r}}_{m'm})
  v^{(\pm)}_{c}(\vec{r}_{l}-\vec{r}_{m'})
  \text{Tr}\left\{\hat{p}_{m'\pm\alpha}\hat{p}_{l'\alpha}\,\hat{\rho}(t)\,\hat{p}^{\dag}_{l\alpha}\hat{p}^{\dag}_{m\pm\alpha}\right\}\\
\nonumber
& = &  -N_{s}\sum_{\langle ll'\rangle; \langle mm'\rangle;\alpha}\theta(\tilde{\vec{r}}_{ll'}\cdot\tilde{\vec{r}}_{m'm})\times \\
&  & \left[v_{c}(\vec{r}_{l}-\vec{r}_{m'})
  \chi^{\ast}(\vec{r}_{l\alpha},\vec{r}_{m\pm\alpha})\,\chi(\vec{r}_{l'\alpha},\vec{r}_{m'\pm\alpha})\right].
\end{eqnarray}
Ignoring the center-of-mass dynamics for simplicity, we can expand
\begin{equation}\label{SChi}
\chi(\vec{r}_{l\alpha},\vec{r}_{m\beta}) =\frac{1}{(2N)^{3/2}}\sum_{\vec{k}\in\text{BZ}_{p}}\chi(\vec{k})\exp[i\vec{k}\cdot(\vec{r}_{l}-\vec{r}_{m})]S_{\alpha\beta},
\end{equation}
where $2N$ is the total number of $p$ sites, $\chi(-\vec{k}) = \chi(\vec{k})\sim O(1)$ and $S_{\alpha\beta} = (\delta_{\alpha\uparrow}\delta_{\beta\downarrow} - \delta_{\alpha\downarrow}\delta_{\beta\uparrow})/\sqrt{2}$ for spin-singlet state (cf. justification below).
The normalization of Eq.~(\ref{SDMN}) requires
\begin{eqnarray}\label{SDMN1}
  \frac{1}{2N}\sum_{\vec{k}\in\text{BZ}_{p}}|\chi(\vec{k})|^{2}
  & = & 1.
\end{eqnarray}
Only parallel bonds moving in opposite directions have non-zero contribution. With Eq.~(\ref{SChi}),  Eq.~(\ref{STPEt}) reduces to
\begin{eqnarray}\label{STPEt1}
  E_{p}^{(2c)} & = & -\frac{N_{s}}{(2N)^{2}}\sum_{\vec{k},\vec{k'}\in\text{BZ}_{p}}v_{c}(\vec{k}-\vec{k}')\,\chi^{\ast}\,(\vec{k})\chi(\vec{k}')f_{c}(\vec{k}+\vec{k'}),
\end{eqnarray}
where $v_{c}(\vec{q})$ is the Fourier transform
\begin{equation}\label{Svtk}
 v_{c}(\vec{q}) = \sum_{j\neq 0}v_{c}(\vec{r}_{j} )\exp[-i\vec{q}\cdot\vec{r}_{j}],
\end{equation}
and $f_{c}(\vec{q})$ is a form factor from nearest-neighbor bonds of a $p$-site,
\begin{eqnarray}\label{Svtfk}
\nonumber
 f_{c}(\vec{q}) & = & \frac{1}{2N}\sum_{\langle ll'\rangle}\exp[-i\vec{q}\cdot\vec{r}_{ll'}] \\
 & = & 4\left[\cos\left(\frac{q_{x}a}{2}\right)\cos\left(\frac{q_{y}a}{2}\right)\right].
\end{eqnarray}

Not that the dominant contribution to $E_{p}^{(2c)}$ comes from $\vec{k}'\approx \vec{k}+\vec{K}$ with $\vec{K}$ being a reciprocal lattice vector,  for $v_{c}(\vec{q}+\vec{K})$ is only significant on a narrow range of $|\vec{q}|d_{c}\leq 1$. This includes $\vec{k}'\approx -\vec{k}$ when $\vec{k}$ is near the four corners of the $p$-band for even orbital symmetry. But it would incur cancellations with $\vec{k}'\approx \vec{k}$ were $\chi(-\vec{k}) = -\chi(\vec{k})$ on odd symmetry, which partially ``justifies'' the choice of spin-singlet pairing in Eq.~(\ref{SChi}).

$E_{p}^{(2c)}$ may be further analyzed if one takes hypothetically the $p$-particles as non-interacting Fermi liquid. In $\text{BZ}_{p}$, the bottom of the $p$-band is located at $\vec{k}_{p} = (\pi/a, \pi/a)$ and $-\vec{k}_{p}$, cf. Fig.~\ref{FigS5}.  We can translate the bottom-left half of BZ$_{p}$ by $2\vec{k}_{p}$ so that the Brillouin zone is centered at $\vec{k}_{p}$ as BZ$'_{p}$. Consider the $p$-band filled up to nominally a Fermi level $\sim \vec{k}_{F}$.  The ``Fermi surface'' is roughly a circle around $\vec{k}_{p}$ but evolves into a square when the lower band is filled. All the terms in our computation are invariant under the translation of a reciprocal lattice distance $\vec{K} = 2\vec{k}_{p}$. Let $\tilde{\vec{k}} = \vec{k} - \vec{k}_{p}$, we have $f_{c}(\vec{k}+\vec{k}') \rightarrow f_{c}(\tilde{\vec{k}}+\tilde{\vec{k}}')$, $v_{c}(\vec{k}-\vec{k}') \rightarrow v_{c}(\tilde{\vec{k}}-\tilde{\vec{k}}')$.  As the ``Fermi sea'' expands, the form factor $f_{c}(\tilde{\vec{k}}+\tilde{\vec{k}}')\approx f_{c}(2\tilde{\vec{k}}_{F})$ decreases rapidly and turns negative.

As the dominant contribution comes from the region $|\tilde{\vec{k}}-\tilde{\vec{k}}'|d_{c}\sim 1$, we can speculate a ball-park lower bound and an upper bound of doping levels beyond which a $d_{x^{2}-y^{2}}$ wave is less likely to sustain. The narrow range of attraction in $\vec{k}$-space favors non-uniform amplitude. We have estimated in Sect. \ref{sect_HTS_C} that $d_{c}\approx 4 a$. Therefore the lower bound corresponds to roughly $|\tilde{\vec{k}}_{F}| \geq 2/d_{c}\sim 1/(2a)$ in order to separate the $d$-wave quadrants. This translates to a doping level $\delta_{h} = 2\pi |\tilde{\vec{k}}_{F}|^{2}/(2\pi/a)^{2} \sim 1/(8\pi)\approx 0.04$.  The upper bound can be limited by the form factor. Since $f_{c}(\tilde{\vec{k}}+\tilde{\vec{k}}')$ ought to remain largely positive we need $|\tilde{\vec{k}}_{F}|\leq \pi/(2a)$, corresponding roughly to $\delta_{h}\approx \pi/8 = 0.39$.

Such over-simplified analysis can nevertheless find support from experiments, for in the over-doped regime the system behaves closer normal Fermi liquid. Half of the upper bound matches nicely to the optimal doping ($\delta_{h} = 0.19$) for condensation energy via specific heat measurement \cite{LORAM2000831}. Furthermore, the upper bound agrees well with the more recent experiment \cite{Li12156} in which the boundary has been pushed beyond $\delta_{h} = 0.34$.

\section{BCS with non-Fermi Distribution}
\label{SBCS}

The last appendix demonstrates that the relativistic two-body Hamiltonian is capable of contributing a negative energy proportional to $N_{s} \sim O(N_{p})$ provided the pairing wavefunction can catch the essential part of the attractive interaction. But to get HTS, it needs to incur as little cost of energy as possible to the normal state(s). The latter has been a known problem for Landau Fermi liquid where there is an abrupt drop of particle density at the Fermi surface.  The SC pairing inevitably introduces re-adjustment on the occupation numbers when it institutes a smooth distribution across the Fermi surface. The process comes at heavy cost of kinetic energy which limits $T_{c}$. Note that the cost vanishes right on the Fermi surface where the pairing amplitude grows to its maximum value.

We now raise a crucial distinction of a strongly correlated electronic system to the weakly interacting Landau Fermi liquid with regard to ODLRO. In the normal state of a cuprate plane, the $p$-holes are bound to the $d$-spins so that their $\vec{k}$-space occupation does not conform to the standard Fermi distribution (refer to the detailed analyses in Appendix \ref{SHub}, and cf. below). How do Cooper pairs and SC condensation take the advantage of the situation and emerge from the normal state? A plausible speculation is presented in this and the following appendices.

\subsection{Condensation without Redistribution}

Let us start with a fictitious scenario in which non-interacting $p$-holes are condensed into a BCS pairing state (of classical SC). Following Chap. 5 and  Eq.~(5.4.9) of Leggett\cite{book:501605}, we write
\begin{equation}\label{SFk}
F_{\vec{k}} = \sqrt{N_{s}/2N}\chi(\vec{k}) = F_{-\vec{k}}.
\end{equation}
And the particle number in the $\vec{k}$-space, $\hat{n}_{\vec{k}\alpha} = \hat{p}^{\dag}_{\vec{k}\alpha}\hat{p}_{\vec{k}\alpha}$, $n_{\vec{k}\alpha} = \langle\hat{n}_{\vec{k}\alpha}\rangle$ is linked to $F_{\vec{k}}$ via
\begin{equation}\label{SdeltaNk}
n_{\vec{k}\alpha} = \frac{1}{2}\left[1+\text{sgn}\left(n_{\vec{k}\alpha}-\frac{1}{2}\right)\sqrt{1-4|F_{\vec{k}}|^{2}}\right].
\end{equation}
The special $n_{\vec{k}\alpha}=1/2$ case corresponds to the Fermi surface where no energy is required to add/remove a particle.  It allows the pairing amplitude to build up to the maximum $F_{\vec{k}_{F}} = 1/2$, smoothing the distribution across the surface.
It is possible to extend the approach to more general spin-dependent $F_{\vec{k}}$.

Now switch to the strongly correlated system. Envision that, to a good approximation, the total energy $E_{N}[\{n_{\vec{k}\alpha}\}]$ of the normal state is a functional of $\{n_{\vec{k}\alpha}\}$, i.e. the set of occupation numbers on the $p$-band alone.  Though such is the foundation of the Landau Fermi liquid, it is by no means self-transparent in the current context. We attempt below to lend some support to the claim. \textcolor{blue}{Moreover, Appendix \ref{SWavepacket} circumvents such assumption}.

Most BC materials are synthesized with incommensurable chemical compositions. The irregularity usually appears in the so-called charge reservoir layers, bringing disorder to the Hamiltonian that links the reservoir to the cuprate layer, $\sum_{j\alpha} (r_{j\alpha} \hat{p}^{\dag}_{j\alpha}  + h.c.)=\sum_{\vec{k}\alpha} (r_{\vec{k}\alpha}\hat{p}^{\dag}_{\vec{k}\sigma}  + h.c.)$ where $\{r_{j\alpha}\}$'s or $\{r_{\vec{k}\alpha}\}$'s are random parameters.  Upon average it contributes $\sum_{\vec{k}\alpha} v_{\vec{k}\alpha} n_{\vec{k}\alpha}$ with $v_{\vec{k}\alpha}\sim\langle |r_{\vec{k}\alpha}|^{2}\rangle$. In other words, it results in a direct coupling to the occupation in $\vec{k}$-space. Thus the ultimate balance between the two systems could lead to $\delta E_{N}[n_{\vec{k}\alpha}]/\delta n_{\vec{k}\alpha} \cong 0$ when $0 < n_{\vec{k}\alpha} < 1$. Namely, the nominal ``Fermi surface'' now is an entire region where the states are neither filled nor empty. We conclude that $E_{N}[\{n_{\vec{k}\alpha}\}]$ is likely  insensitive to the variations in $\{n_{\vec{k}\alpha}\}$ on the region.

How does a normal groundstate of $N$-particle $|\Psi_{N}\rangle$ turn into a $p$-hole SC state with minimal cost of energy? If one switched off the interaction the normal state would be equally well represented by a paired wavefunction (of $N$ particles). One could then adiabatically switch on the interaction but only allow the latter to be within the manifold of paired states. The question is, can we maintain only a small energy difference to the true groundstate by keeping the distribution $ n_{\vec{k}\alpha}$? This appears plausible based on the arguments in the previous paragraph.

Hence to summarize, we hypothesize that it may be possible to replace, with minimal cost of energy, the normal state of $p$-holes by a BCS type of state that largely reproduces the $\vec{k}$-space distribution of the normal state. Dropping the spin dependence with $n_{\vec{k}} \equiv \sum_{\alpha}n_{\vec{k}\alpha} = \sum_{\alpha} \langle\hat{p}^{\dag}_{\vec{k}\alpha}\hat{p}_{\vec{k}\alpha}\rangle$ for simplicity, we then have the ``zeroth order'' solution for the pairing amplitude,
\begin{equation}\label{SdeltaNk1}
2F^{(0)}_{\vec{k}} = \pm\sqrt{1 - (n_{\vec{k}}-1)^{2}}, \;\;\; 0 < n_{\vec{k}} < 2,
\end{equation}
up to certain phase that is insignificant as far as the total energy is concerned. The pairing interaction then aligns the phases and leads to long-range order seen in Appendix \ref{SODLRO}. When the interaction-induced energy per unit cell (i.e. per Cu$^{2+}$)
\begin{equation}\label{SDeltaE}
E_{c}[\{F^{(0)}_{\vec{k}}\}]=  \frac{1}{N}\sum_{\vec{k}'\in \text{BZ}_{p}}V_{\vec{k},\vec{k'}}F^{(0)\ast}_{\vec{k}}F^{(0)}_{\vec{k}'} < 0
\end{equation}
where
\begin{equation}\label{SVkk}
V_{\vec{k},\vec{k'}} =-[v_{c}(\vec{k}-\vec{k}')f_{c}(\vec{k}+\vec{k}')],
\end{equation}
the normal state is ticked to undergo a SC condensation.

\subsection{Optimization of Paring Amplitudes}
\label{SFinite_T}

To find the optimized pairing amplitudes, we can incorporate the cost of re-constructing the normal-state into Cooper pairs. This may be handled by introducing a pseudo kinetic energy $\varepsilon_{\vec{k}}n_{\vec{k}}$ that is proportional to the occupation number $n_{\vec{k}}$ given by Eq.~(\ref{SdeltaNk}) and $\varepsilon_{\vec{k}} \geq 0$ in the entire $\vec{k}$-space. As a result, there is an addition to the ground state energy, equivalent of extra ``kinetic energy'' in BCS. In terms of $F_{\vec{k}}$, it reads
\begin{equation}\label{SDeltaE1}
\Delta K = \sum_{\vec{k}\in \text{BZ}_{p}}\varepsilon_{\vec{k}}\left[1-\sqrt{1-4|F_{\vec{k}}|^{2}}\right]
\end{equation}
Note that the summary is over 1$^{\rm{st}}$ Brillouin zone of the $O^{2-}$ lattice. The expression needs further clarification. The proportion of particle at $\vec{k}$ that is affected by the pairing is taken as $|n_{\vec{k}}-1|$ based on particle-hole duality with respect to the Fermi energy, in consistent with the standard BCS theory. The Fermi energy, in the current context, causes $n_{\vec{k}}=1$ but may or may not set $\varepsilon_{\vec{k}} = 0$. In the limit of $n_{\vec{k}} = 0$ or 2, no room is left for pairing re-arrangement.

Next we consider partial conversion of the normal state particle at given $\vec{k}$ into Cooper pairs,  i.e. allow $F_{\vec{k}}$ to vary but under a constraint of  upper limit for complete conversion, $|F_{\vec{k}}| \leq |F^{(0)}_{\vec{k}}|$.  Eq.~(\ref{SDeltaE1}) can be optimized in the same as for example,  Eq.(5.4.17) in Chap. 5.4 of \cite{book:501605}. The procedure will lead to the celebrated BCS gap equation, with more details postponed to the next Appendix for better presentation.

\subsection{Finite Temperature Consideration}

One can follow the same strategy as in Eq.(5.4.17), Chap. 5.5 of \cite{book:501605} to generalize the result in the last Subsection to finite temperature. First of all, $\varepsilon_{\vec{k}}$ should be replaced by the loss of Helmholtz free energy due to the Cooper-pair conversion. Namely, we also need to take into account the loss in the entropy of the normal particles upon being ''frozen'' into Cooper pairs. Hence  $\varepsilon_{\vec{k}} = \varepsilon_{\vec{k}}(T)$ increases with temperature. On the other hand, the conversion constraint on the magnitude of amplitude is largely irrelevant when it gets close to the transition temperature. Note that the concept of partial conversion of Cooper pairs has already been applied in the classical BCS theory. Eventually the same gap equation as Eq. (5.5.16) of  \cite{book:501605} can be used to estimate $T_{c}$, more to come next.


\section{Wave packet-based Cooper Pairs}
\label{SWavepacket}

We have argued in the last appendix that a strongly correlated system where the occupation distribution in $\vec{k}$-space is non-Fermi could undergo SC condensation that maintain the distribution, thus reducing the cost of kinetic energy in stark contrast to what conventional SC does. It is the nature of $\varepsilon_{\vec{k}}$ entering a BCS equation that sets apart HTS from classical SC. In the latter case, $|\varepsilon_{\vec{k}}|$'s remain small only at the vicinity of the Fermi surface, whereas higher $T_{c}$ may be achieved in the former provided that $\varepsilon_{\vec{k}}(T)$'s stay small over a range of $\vec{k}$-space and temperature.

But the argument is primarily built on the hypothesis that the total energy of the normal state is a functional of $\{n_{\vec{k}}\}$. This can be problematic in practice as the independence of $\vec{k}$-states is a carried-over concept from the weak coupling Landau Fermi liquid. In this appendix, we will show that the analysis from Appendix \ref{SHub} on the coherent binding of $p^{\text{(s)}}$-$d$ pairs and its companion wave packets in the itinerant $p^{\text{(a+b)}}$-branch lend more convincing support for the hypothesis. Most importantly, the independent picture and functional dependence are no longer needed.

Recall that the proposed Cooper pairs only form in part of the system, among holes in the $p$-band. There is another part, namely the spin liquid of RVBs from the $d$-band that is not involved in superconductivity. But RVBs can be broken up and a lonely $d$-spin can bind to a hole from the symmetric $p^{\text{(s)}}$-branch. The binding energy gets lowered with inclusion of the itinerant $p^{\text{(a+b)}}$-states. It results in bound state below the continuum and manifests as the pseudo gap observed in the normal phase.

We next show how Cooper pairs may be formed with small $\varepsilon_{\vec{k}}$. Assuming that every doped $p$-hole binds to a $d$-spin to become $\hat{h}^{\dag}$-particle as
\begin{equation}
\nonumber
\hat{h}^{\dag}_{j}  = \sum_{j',\sigma'=\pm} \left\{\hat{d}^{\dag}_{j\sigma'}[\sigma'A_{j,j'}\,\hat{p}_{j'-\sigma'}^{\text{(s)}\dag}
+ B_{j,j'}\, \hat{p}_{j'-\sigma'}^{\text{(a+b)}\dag}].
\right\}/\sqrt{2}
\end{equation}
which is a replicated from Eq.~(\ref{SHse1}) in Appendix \ref{SHub} for convenience of presentation.  Putting aside the RVB background,  a normal ground state of $N_{p}$  particles looks like
\begin{equation}
\label{SNGS}
|\Phi_{N}(\{j_{1},j_{2},\cdots, j_{N_{p}}\})\rangle = \hat{h}^{\dag}_{j_{1}}
\hat{h}^{\dag}_{j_{1}}\hat{h}^{\dag}_{j_{2}}\cdots\hat{h}^{\dag}_{j_{N_{p}}}|0\rangle.
\end{equation}
Evidently $|\Phi_{N}\rangle$ is quasi-degenerate as hopping of $h$'s is not considered. Counting the degrees of degeneracy in the dilute gas limit, the per-particle entropy reads
\begin{equation}
\label{SEntropy}
s_{0}(N_{p}) = S/N_{p}=k_{B}[1+\ln(N/N_{p})],
\end{equation}
with the Boltzmann constant $k_{B}$. Clearly neither the $d$- nor the $p$-particle or the combined follows the usual Fermi distribution in $\vec{k}$-space.

A bound $p$-hole can be released from the compound to become an itinerant wave packet. We further assume that the latter retains largely the profile of $B_{j,j'}$ centered $j$, while the $d$-spin re-joins the RVB pool. Under the attractive interaction, the wave packets can form Copper pairs. In real-space representation, we have the pair operator
\begin{equation}
\label{SCooper}
\hat{c}^{\dag}_{i,j}  = \sum_{i',j'} \left\{C_{i, j}[B_{i,i'}\, \hat{p}_{i'\uparrow}^{\text{(a+b)}\dag}][\,B^{\ast}_{j,j'}\,\hat{p}_{j'\downarrow}^{\text{(a+b)}\dag}]\right\},
\end{equation}
with $C_{i,j}$ being variational for the pairing amplitudes. For the condensation of $N_{c}/2$ Cooper pairs, the total wavefunction becomes,
\begin{equation}
\label{SCooper1}
|\psi_{S}({N_{c}})\rangle = {\cal N}^{-1}\left\{\sum_{i, j} \hat{c}^{\dag}_{i,j}\right\}^{N_{c}/2} |\tilde{0}\rangle,
\end{equation}
with the ``vacuum'' state $|\tilde{0}\rangle \equiv |\text{RVB}\rangle$ being a sea of $d$-spin RVBs. We will not address further the complication of mutual containment and entanglement between $p$- and $d$-particles. In terms of the Bloch states from Eq.~(\ref{SBloch1}),
\begin{equation}
\label{SCooper2}
|\psi_{S}({N_{c}})\rangle = {\cal N}^{-1}\left\{\sum_{\vec{k}\in \text{BZ}_{d}} (C_{\vec{k}} N^{\text{(a)}}_{\vec{k}}|B_{\vec{k}}|^{2})\,[\hat{p}^{\text{(a+b)}\dag}_{\vec{k}\uparrow}\hat{p}^{\text{(a+b)}\dag}_{-\vec{k}\downarrow}]\right\}^{N_{c}/2} |\tilde{0}\rangle,
\end{equation}
where $N^{\text{(a)}}_{\vec{k}}$ is given by Eq.~(\ref{SBloch2}), and $\{C_{\vec{k}},B_{\vec{k}}\}$ are respectively the Fourier transforms of $\{C_{i, j}, B_{i,j}\}$ on the relative coordinate (with implicit translational invariance).

Introduce $c_{\vec{k}} = C_{\vec{k}} N^{\text{(a)}}_{\vec{k}}|B_{\vec{k}}|^{2}$. Following Appendix 5C of Leggett \cite{book:501605},  we get
\begin{equation}
\label{Snk}
n_{\vec{k}} = \langle \hat{p}^{\text{(a+b)}\dag}_{\vec{k}\uparrow}\hat{p}^{\text{(a+b)}}_{\vec{k}\uparrow}\rangle
= \hat{p}^{\text{(a+b)}\dag}_{\vec{k}\downarrow}\hat{p}^{\text{(a+b)}}_{\vec{k}\downarrow}\rangle
=|c_{\vec{k}}|^2/[1+|c_{\vec{k}}|^2],
\end{equation}
\begin{equation}
\label{SFk}
\hat{b}^{\dag}_{\vec{k}}\equiv  \hat{p}^{\text{(a+b)}\dag}_{\vec{k}\uparrow}\hat{p}^{\text{(a+b)}\dag}_{-\vec{k}\downarrow} \;\;\;
F_{\vec{k}} = c_{\vec{k}}/[1+|c_{\vec{k}}|^2]\;\;\;
\langle\hat{b}_{\vec{k}}\hat{b}^{\dag}_{\vec{k}'}\rangle
= F_{\vec{k}}F^{\ast}_{\vec{k}'}.
\end{equation}
As the result,
\begin{equation}\label{SdeltaNk1}
n_{\vec{k}} = \left[1+\text{sgn}\left(n_{\vec{k}}-1\right)\sqrt{1-4|F_{\vec{k}}|^{2}}\right]
\end{equation}
reproducing Eq.~(\ref{SdeltaNk}). Finally, the wave packet in the ${p}^{\text{(a+b)}}$-branch is under the profile of $B_{j,j'}$'s, which limits the pairing amplitudes via the occupation number constraint
\begin{eqnarray}
\label{SFkLimit}
n_{\vec{k}} & \leq &  \frac{N_{p}N_{\vec{k}}|B_{\vec{k}}|^2}{\sum_{\vec{k}\in \text{BZ}_{d}}N_{\vec{k}}|B_{\vec{k}}|^2}.
\end{eqnarray}

The number of particles (holes) that participate in the condensation can be obtained from
\begin{equation}
\label{SNc}
N_{c} = \sum_{\vec{k}\in \text{BZ}_{d}} n^{\text{(a+b)}}_{\vec{k}}.
\end{equation}
This allows us compute roughly the cost of free energy on a hole to join the SC condensate at finite temperature. Besides the energy barrier $\varepsilon_{0} (N_{p}/N)$ (i.e. the pseudo-gap) to overcome, there is also reduction in entropy to consider. From Eq.~(\ref{SEntropy}) we have,
\begin{equation}
\label{SEntropy1}
\Delta s(N_{p},N_{c}) = k_{B}\left[1+\ln\left(\frac{N}{N_{p}-N_{c}}\right) - \frac{N_{p}}{N_{c}}\ln\left(\frac{N_{p}}{N_{p}-N_{c}}\right)\right].
\end{equation}
Therefore, the cost of conversion (per particle) becomes
\begin{equation}
\label{SepsilonT}
\varepsilon_{\vec{k}} \equiv \varepsilon_{\vec{k}}(N_{p}, N_{c}, T) \approx \varepsilon_{0}(N_{p}/N) +[\Delta s(N_{p},N_{c})]\, T.
\end{equation}

Next, we compute the matrix elements for the pairing interaction involve the $p^{\text{(a+b)}}$-branch to replace Eq.~(\ref{SVkk}).  We need to consider whether $\vec{k}$ and $\vec{k}'$ are from the same or different branches. Let us allow $\vec{k}$ to be in either ``(a)'' or ``(b)'' while fix $\vec{k}'$ to ``(a)'' branch. From Eqs.~(\ref{SBloch1}), (\ref{SHp2s}), and (\ref{SHp2c}), we get
\begin{eqnarray}\label{SVkk1}
\nonumber
{V}^{\text{(a,b;\,a)}}_{\vec{k},\vec{k'}} & = & \langle\tilde{0}|\,\left\{\hat{b}^{\text{(a,b)}}_{\vec{k}}\,\hat{H}_{p}^{(2)}\, \hat{b}^{\text{(a)}\dag}_{\vec{k}'}\right\}\,|\tilde{0}\rangle \\
& = & \frac{1}{N^{2}}
\sum_{j_1,j_2,j_3,j_4}\frac{e^{i\vec{k}\cdot(\vec{r}_{j_1}-\vec{r}_{j_2})}}{N^{\text{(a)}}_{\vec{k}}}
\,{\cal F}^{\text{(a,b;a)}}_{j_1 j_2, j_3, j_4} \,\frac{e^{i\vec{k}'\cdot(\vec{r}_{j_3}-\vec{r}_{j_4})}}{N^{\text{(a)}}_{\vec{k}'}},
\end{eqnarray}
where the middle $\cal{F}$ factor in the summary takes the form
\begin{eqnarray}\label{SVkks2}
\nonumber
{\cal F}^{\text{(a,b;\,a)}}_{j_1 j_2, j_3, j_4} & \equiv &
\langle\tilde{0}|\,\hat{p}^{\text{(a,b)}}_{j_1\downarrow}\hat{p}^{\text{(a,b)}}_{j_2\uparrow} \,\hat{H}_{p}^{(2)}
\,\hat{p}^{\text{(a)}\dag}_{j_3\uparrow}\hat{p}^{\text{(a)\dag}}_{j_4\downarrow} \,|\tilde{0}\rangle \\
\nonumber
& = &
\sum_{\langle ll'\rangle,\langle mm'\rangle; \langle l'j_3\rangle,\langle m'j_4\rangle;}
[-\theta({\vec{r}}_{ll'}\cdot{\vec{r}}_{m'm})\,v(\vec{r}_{l}-\vec{r}_{m'})]
 \\
& \times & \left\{\langle\tilde{0}|\,\hat{p}^{\text{(a,b)}}_{j_1\downarrow}\hat{p}^{\text{(a,b)}}_{j_2\uparrow} \,
[(\hat{p}^{\dag}_{l\uparrow}\hat{p}_{l'\uparrow})\hat{p}^{\text{(a)}\dag}_{j_3\uparrow}]\, [(\hat{p}^{\dag}_{m\downarrow}\hat{p}_{m'\downarrow})\hat{p}^{\text{(a)\dag}}_{j_4\downarrow}]
\,|\tilde{0}\rangle\right\},
\end{eqnarray}
with $l$'s, $m$'s on the $p$-sites, $j$'s on $d$-sites. Note that with the step function $\theta({\vec{r}}_{ll'}\cdot{\vec{r}}_{m'm})$, $v(\vec{r}_{l}-\vec{r}_{m'})$ connects only $p$'s between sites on either $x$-$x$  or $y$-$y$ axes. Therefore $v(\vec{r}_{j})$ lives on the regular lattice of $d$-sites with $\vec{r}_{j}\neq 0$.

There are quite a lot of counting to do so that a full evaluation is fairly messy. For instance, there can be overlap between $p$'s of $j_3$ and $j_4$ (same of $j_1$ and $j_2$). And it would incur double occupancy with on-site Coulomb repulsion. Nevertheless, we can focus on the terms that move within the four constituents of a ${p}^{\text{(a)}}$-particle only.  In that case the signs remain consistent: 4 pairs of movement by $[(\hat{p}^{\dag}_{l\uparrow}\hat{p}_{l'\uparrow})\hat{p}^{\text{(a)}\dag}_{j_3\uparrow}]$ do not alter the distance $\vec{r}_{l}-\vec{r}_{m'} = \vec{r}_{j_3}-\vec{r}_{j_4}$. A negative sign arises for $\vec{k}\in$ quadrant II or IV where $\hat{p}^{\text{(b)}}_{j_1}\hat{p}^{\text{(b)}}_{j_2}$ must be used. It is due to the sign change in $\hat{p}^{\text{(b)}}$ in its components on the $\pm y$-axes, cf. Eq.~(\ref{SPs1}).  Ignoring other contributions, we have
\begin{equation}
\label{SVkk1}
V_{\vec{k},\vec{k'}}\cong -\frac{\text{sgn}(k_{x}k_{y})\,\text{sgn}(k'_{x}k'_{y})}{N^{\text{(a)}}_{\vec{k}}N^{\text{(a)}}_{\vec{k'}}}\sum_{j\neq 0} v(\vec{r}_{j})\,e^{-i(\vec{k}-\vec{k}')\cdot\vec{r}_{j}},
\end{equation}
with the summation over the regular lattice (of Cu$^{2+}$ sites).

At this stage, we have gathered all the necessary information to write down total energy difference between the SC and the normal state
\begin{equation}\label{SDeltaE2}
\Delta E = \sum_{\vec{k}\in \text{BZ}_{d}}\varepsilon_{\vec{k}}\left[1-\sqrt{1-4|F_{\vec{k}}|^{2}}\right] + \frac{1}{N} \sum_{\vec{k},\vec{k}'\in \text{BZ}_{d}}V_{\vec{k},\vec{k'}}F^{\ast}_{\vec{k}}F_{\vec{k}'},
\end{equation}
where the summary for $\vec{k}$'s are limited to \textcolor{blue}{regular Brillouin zone $\text{BZ}_{d}$}. We can rewrite $F_{\vec{k}} \equiv  \Delta_{\vec{k}}/2E_{\vec{k}}$ with  $E_{\vec{k}}\equiv \sqrt{\varepsilon_{\vec{k}}^{2} + |\Delta_{\vec{k}}|^{2}}$. At finite temperature, $E_{\vec{k}}$ plays the role of excitation energy for quasi-particles, from which we can derive the temperature dependent BCS gap equation
\begin{equation}\label{STc1}
\Delta_{\vec{k}} = -\frac{1}{N}\sum_{\vec{k}'\in \text{BZ}_{d}}V_{\vec{k},\vec{k'}}\frac{\Delta_{\vec{k}'}}{2E_{\vec{k}'}}\tanh \frac{\beta E_{\vec{k}'}}{2}.
\end{equation}
The solution of the equation, \textcolor{blue}{subject to the constraint Eq.~(\ref{SFkLimit})}, characterizes much of the SC properties, such as $T_{c}$. Algebraic details can be found in Chap. 5.5 of \cite{book:501605}.

Some gross features on the dependence of $T_{c}$ vs the doping level $\delta_h\equiv N_{p}/N$ may be readily drawn. As the doping rises from the small end, both the measured pseudo gap and the cost of entropy are reduced, which helps push up the $T_c$ as expected. The role of entropy can further explain the occurrence of pre-$T_{c}$ formation of Cooper pairs. The entropy deficit to convert just two holes into a Cooper pair is smaller than that of turning all $N_{p}$'s by $1\times k_{B}$ per particle. Hence it is thermodynamically favored to turn just a few pairs or local fragments into SC states prior to the global $T_{c}$ realization. On the other hand, continuous lowering of the pseudo gap helps increase the zero-temperature condensation energy, which is not affected by the entropy. Experimentally \cite{LORAM2000831} the doping for the optimal condensation energy lies to the right of the optimal doping ($\delta \cong 0.16$) for $T_{c}$. But the reason for $T_c$ to drop passing the optimal doping appears out of the scope of our simplified analysis, as by then the overlap between the wave packets will step in. Other factors might also play roles in the over-doped regime.

Finally, we can take a look at the order of magnitude on the condensation energy, in case the second term in Eq.~(\ref{SDeltaE2}) dominates. The peak value of $V_{\vec{k},\vec{k'}}$ is in the order $\sim 10^{-1}$ eV. But the $\vec{k}$-space may be limited to small areas of the lower branch of a fraction $10^{-1}$ of $N$  [cf. Fig.~\ref{FigS5} (b) or Fig.~\ref{FigS2} (b)]. If the rest of the factors add up to a couple percents, the magnitude of $\Delta E/N$ can achieve $10^{-4}$ eV, a correct order found in experiment ($\sim 2 \times 10^{-4}$ eV at $\delta_{h} \cong 0.19$, cf. Chap. 7.6.1 in \cite{book:501605}).


%

\end{document}